\pdfoutput=1
\documentclass[11pt]{article}
\usepackage[utf8]{inputenc}
\usepackage[T1]{fontenc}
\usepackage{lmodern}
\usepackage[letterpaper,margin=1in]{geometry}
\usepackage{amsmath,amssymb}
\usepackage{graphicx}
\usepackage{xcolor}
\usepackage{booktabs}
\usepackage{etoolbox}
\AtBeginEnvironment{table}{\setlength{\belowcaptionskip}{6pt}}
\usepackage{tabularx}
\usepackage{float}
\usepackage{subcaption}
\usepackage[super,sort&compress,comma]{natbib}
\usepackage[hidelinks]{hyperref}
\usepackage{authblk}
\usepackage{setspace}
\title{SOFIA: An AI agent for dynamical particle simulations, from scientific objective to validated complex materials}
\author[1,$\dagger$]{Narges Mirdamadi}
\author[2,$\dagger$]{Paniz Haghighi}
\author[3]{Achuth Chandrasekhar}
\author[3]{Amir Barati Farimani}
\author[1,2,*]{Safa Jamali}
\affil[1]{Department of Bioengineering, Northeastern University, Boston, MA 02115, USA}
\affil[2]{Department of Mechanical and Industrial Engineering, Northeastern University, Boston, MA 02115, USA}
\affil[3]{Department of Mechanical Engineering, Carnegie Mellon University, Pittsburgh, PA 15213, USA}
\affil[$\dagger$]{These authors contributed equally to this work.}
\affil[*]{s.jamali@northeastern.edu}
\date{}

\begin{document}
\maketitle

\begin{abstract}
\noindent Particle-based simulations connect microscopic interactions to the macroscopic behavior of soft materials; however, setting up a physically meaningful simulation and deciding when its results can be trusted still rely heavily on human expertise. Here, we develop SOFIA (SOFt-matter Intelligent Agent), an agentic framework in which a large language model (LLM) agent translates a scientific objective stated in natural language into Brownian dynamics (BD) and dissipative particle dynamics (DPD) workflows in HOOMD-blue, through a Model Context Protocol server that provides validated templates, pre-flight parameter checks, fixed analysis routines, and access to a high-performance computing cluster. We evaluate SOFIA on tasks of increasing complexity: calibrating a DPD solvent against experimental self-diffusion coefficients, forming colloidal gels in implicit and explicit solvent, handling invalid requests, and diagnosing faulty simulations from their trajectories alone. With four commercial LLMs, SOFIA reproduces the coordination number of a converged reference gel within its seed-to-seed variation ($6.10 \pm 0.04$ against $6.10 \pm 0.03$) once a physical stopping criterion replaces a fixed run length, whereas percolation and dynamical observables remain sensitive to run length and system size. In a blind test, SOFIA detected all ten faulted trajectories and identified the exact cause in six; given invalid requests, it caught all seven confidently wrong automated verdicts and never accepted a wrong result. Our results show that the dominant sources of error lie in protocol choices, such as stopping criteria, run length, and system size, rather than in agent-written code, and that physically grounded validation is the key ingredient for autonomous particle-based simulation.
\end{abstract}


\section{Introduction}

Particle-based simulations provide a powerful means of connecting microscopic interactions to emergent macroscopic behavior across a wide range of physical systems~\cite{zhu2007discrete,bolintineanu2014particle,allen2017computer,frenkel2002understanding}. They give access to quantities that are difficult to obtain experimentally, including particle-level forces, local structures, and dynamical properties~\cite{zhu2008discrete,nabizadeh2021life,nabizadeh2024network}. Depending on the physical system and the scientific question, these methods include molecular dynamics (MD), Brownian dynamics (BD), dissipative particle dynamics (DPD), discrete element methods (DEM), and particle-based Monte Carlo~\cite{ermak1978brownian,hoogerbrugge1992simulating,espanol1995statistical,groot1997dissipative,cundall1979discrete,metropolis1953equation}. Dynamical methods such as BD and DPD evolve particle positions in time according to their equations of motion and interaction models, and thus provide particle trajectories and time-dependent behavior from which microscopic mechanisms can be related to macroscopic properties~\cite{bolintineanu2014particle,jamali2015microstructure,boromand2018generalized}.

High-performance simulation frameworks provide the computational infrastructure for these calculations. Among them, HOOMD-blue offers a Python-accessible, GPU-accelerated platform for MD, BD, DPD, and hard-particle Monte Carlo~\cite{anderson2020hoomd,anderson2016scalable}. Nonetheless, there is no universal interaction model or parameter set for particle-based simulation. Depending on the system, researchers must select or construct interaction potentials, contact and lubrication forces, damping terms, and thermostats~\cite{kruggelemden2007review,bolintineanu2014particle,boromand2018generalized,mangal2024role}, and they must choose integration schemes, time steps, boundary conditions, initialization and equilibration protocols, and analysis methods consistently with the problem at hand~\cite{boromand2015viscosity,jamali2015generalized}. Finding an appropriate combination of these choices, and deciding whether a simulation has produced a meaningful answer, often requires repeated rounds of execution, evaluation, and adjustment. In other words, the process is time-consuming and depends heavily on human expertise.

Machine learning has already changed how particle-based and continuum simulations are carried out. Graph neural networks can replace the force calculation in molecular dynamics~\cite{li2022graph}, transformer models trained on text representations predict the properties of polymers and metal--organic frameworks without explicit three-dimensional structures~\cite{xu2023transpolymer,cao2023moformer,yeh2026text}, and generative transformers and physics-informed networks now act as surrogates for the flow of viscoelastic and elastoviscoplastic fluids~\cite{saberi2025rheoformer,saberi2026rheopt,mahmoudabadbozchelou2022digital,mahmoudabadbozchelou2024unbiased}. In colloid science and rheology, these tools are part of a broader movement toward data-driven methods~\cite{sridharan2025artificial,mangal2024data,jamali2023data}. Nonetheless, in all of these cases, the model replaces or accelerates one step of a workflow that a researcher still designs, runs, and interprets.

Recent advances in large language models (LLMs) have expanded the role of artificial intelligence in scientific computing from isolated prediction and code generation toward systems that use tools, reason over intermediate results, and take part in multi-step workflows~\cite{wang2024llmagentsurvey,xi2023rise,yao2023react,schick2023toolformer,sumers2024coala,shinn2023reflexion,yang2024sweagent}. LLMs can now propose physical laws as executable programs and fit them to data~\cite{shojaee2025llm,shojaee2025llmsrbench}, retrieve and reason over the domain literature~\cite{chandrasekhar2024amgpt,chandrasekhar2025nanogpt,chandrasekhar2026material}, and, when coupled to tools, act as agents. In chemistry and materials science, LLM agents have planned and executed laboratory experiments~\cite{boiko2023coscientist}, used domain-specific tools for synthesis planning and property prediction~\cite{mbran2024chemcrow,ramos2025chemreview}, designed molecules, peptides, and polymers~\cite{ock2026large,chen2026pepti,nigam2026polymer}, screened catalysts and adsorption configurations with machine-learned interatomic potentials~\cite{chandrasekhar2026catalyst,ock2026adsorb}, and guided process optimization and the discovery of exchange--correlation functionals~\cite{zeng2025llm,chandrasekhar2026agent}. In engineering, agents coupled to finite-element analysis, additive-manufacturing models, and CAD kernels design trusses, evaluate alloys, and generate validated geometries~\cite{jadhav2026large,pak2026agentic,jadhav2025llm,barkley2026cadsmith}. Conventional automation follows a workflow fixed in advance by the researcher~\cite{adorf2018simple,huber2020aiida}. An agentic workflow, in contrast, introduces a decision-making layer between the scientific objective and the computational tools: the agent decides which operations are required, invokes the tools, inspects intermediate results, identifies failed or inadequate calculations, and modifies the workflow until the objective is addressed~\cite{kumar2025autonomous,toscano2025athena}. Standardized interfaces such as the Model Context Protocol (MCP) make it possible to expose simulation engines, analysis routines, and documentation to such agents in a controlled way~\cite{anthropic2024mcp,singh2025mcpsurvey}, and MCP tool servers have become a common design for agents in chemistry, materials, and manufacturing~\cite{baratifarimani2026automating,zhao2026polyjarvis,chandrasekhar2026catalyst,chen2026pepti,pak2026agentic}.

Agents have also begun to run physics-based simulations themselves. For molecular dynamics, NAMD-Agent builds, runs, and analyzes protein simulations through MCP tools, recovers from build and runtime failures, and compares three LLM orchestrators that differ by up to two orders of magnitude in token cost~\cite{baratifarimani2026automating}; MDCrow automates similar workflows with OpenMM~\cite{campbell2026mdcrow}; and PolyJarvis separates a planning agent from deterministic stage scripts for all-atom polymer simulations in LAMMPS, with an automated convergence gate on equilibration and a recovery agent that is called only on structured failures~\cite{zhao2026polyjarvis}. For continuum simulation, CFD Forge drives OpenFOAM from a natural-language request to a report, and accepts a run only when deterministic, flow-specific checks pass rather than on the judgment of the LLM, which accepted runs with altered diagnostics when left to decide on its own~\cite{oza2026cfd}. Wang \textit{et al.} customized LLMs to generate scripts for virtual experiments in the Project Chrono multibody environment~\cite{wang2026chronollm}, and Abdelal reported a supervised agent workflow that implements, executes, and verifies a DEM model connecting particle packing to thermite-front propagation~\cite{abdelal2026zero}. Most closely related to the present work, ColPackAgent combines an agent skill and an MCP tool server with HOOMD-blue hard-particle Monte Carlo (HPMC) to investigate colloidal packing, including the hard-disk freezing transition~\cite{ding2026colpackagent,bernard2011two}. HPMC, however, samples configurations through trial moves and acceptance rules rather than evolving particle dynamics in time. Many of the questions that matter for soft materials, such as gelation, dynamical arrest, transport, and rheology, require dynamical methods in which the trajectory itself carries the physics~\cite{nabizadeh2021life,haghighi2025emergence,jiang2023colloidal}. For these problems, a simulation can run without numerical errors and still be physically meaningless, so the central challenge is not writing the script but deciding whether its output can be trusted~\cite{kapoor2025agentsmatter,kapoor2026hal,oza2026cfd}. To our knowledge, no agentic framework has yet addressed dynamical mesoscale simulations of colloidal gels, where the answer is often hidden in slow, history-dependent dynamics rather than in an equilibrium average.

Here, we develop SOFIA (SOFt-matter Intelligent Agent), an agentic framework for solving particle-based simulation problems with HOOMD-blue as the simulation engine, with a focus on the dynamical methods BD and DPD. SOFIA builds on our earlier agents for molecular and continuum simulation~\cite{baratifarimani2026automating,zhao2026polyjarvis,oza2026cfd} and on our colloidal simulation models~\cite{nabizadeh2021life,boromand2018generalized,mangal2024role}. Rather than treating the LLM as a code generator, SOFIA places the agent at the level of the scientific workflow: given an objective, the agent translates it into computational tasks, constructs and executes the simulations, analyzes the trajectories, and uses the outcome to decide its next step. We evaluate SOFIA on problems of increasing complexity. We begin with a single-component DPD solvent, calibrated against experimental self-diffusion coefficients, as a minimal closed-loop test. We then turn to colloidal gelation in implicit (BD) and explicit (DPD) solvent, where we compare four commercial LLMs against converged reference simulations. Finally, we test whether the agent can recognize invalid requests and diagnose faulty simulations from their trajectories alone. Together, these tests show where autonomous simulation already works, where it fails, and why.

\section{Methods}

\subsection{The SOFIA framework}
\begin{figure}[tbp]
\centering
  \includegraphics[width=0.6\textwidth]{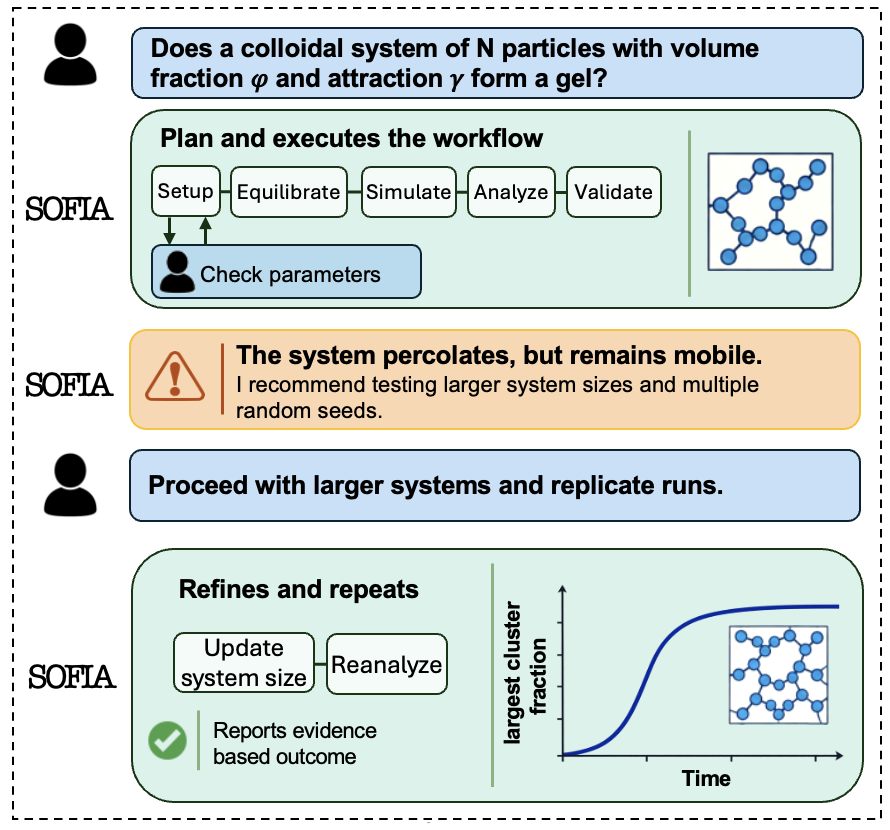}
  \caption{Two example exchanges with SOFIA. (Left) The user asks whether a colloidal system of $N$ particles at volume fraction $\phi$ and attraction strength $\gamma$ forms a gel. The agent plans and executes the workflow (setup, parameter check, equilibration, simulation, analysis, and validation), finds that the system percolates but remains mobile, and recommends larger systems and multiple seeds; after the user agrees, it updates the system size, reanalyzes, and reports an evidence-based outcome. (Right) Given only a trajectory file, the agent analyzes the particle positions and observables, infers the simulation parameters, and, after the user's approval, reruns the simulation with the inferred parameters and compares the radial distribution functions of the original and reconstructed systems.}
  \label{fig:0}
\end{figure}

SOFIA translates scientific questions stated in natural language into executable particle-based simulation and analysis workflows (Figure~\ref{fig:0}). The agent is not given the simulation scripts, parameter values, or analysis procedures in advance; it must identify the appropriate simulation approach, construct the scripts, execute the simulation, analyze the data, and determine whether the objective has been achieved. HOOMD-blue 4.2.1 serves as the simulation engine~\cite{anderson2020hoomd}, using a modified build that provides the BD and DPD implementations for colloidal systems developed in our group~\cite{procf2024hoomdmod,boromand2018generalized,nabizadeh2021life}. The agent interacts with the computational environment through an MCP server~\cite{anthropic2024mcp}, which provides tools for simulation setup and execution, analysis, visualization~\cite{stukowski2010ovito}, and access to the available code and documentation (Figure~\ref{fig:2}).

The agent operates within a command-line LLM environment. Its resources include our laboratory's validated simulation templates, analysis scripts, the installed HOOMD-blue source code, and documentation. The agent can search these resources and write its own simulation and analysis scripts, but it cannot modify the server-side analysis routines, and simulations must be submitted through the server's execution tools to a SLURM-managed GPU cluster~\cite{yoo2003slurm} rather than launched directly from a shell. As such, the agent constructs and executes its own simulations while the analysis remains identical across runs and agents. This division, in which the LLM decides and deterministic tools measure, follows the design of our molecular and continuum simulation agents~\cite{zhao2026polyjarvis,oza2026cfd} and of programmatic validation in agentic CAD~\cite{barkley2026cadsmith}.

\subsection{Agent workflow}
\begin{figure}[tbp]
\centering
  \includegraphics[width=\textwidth]{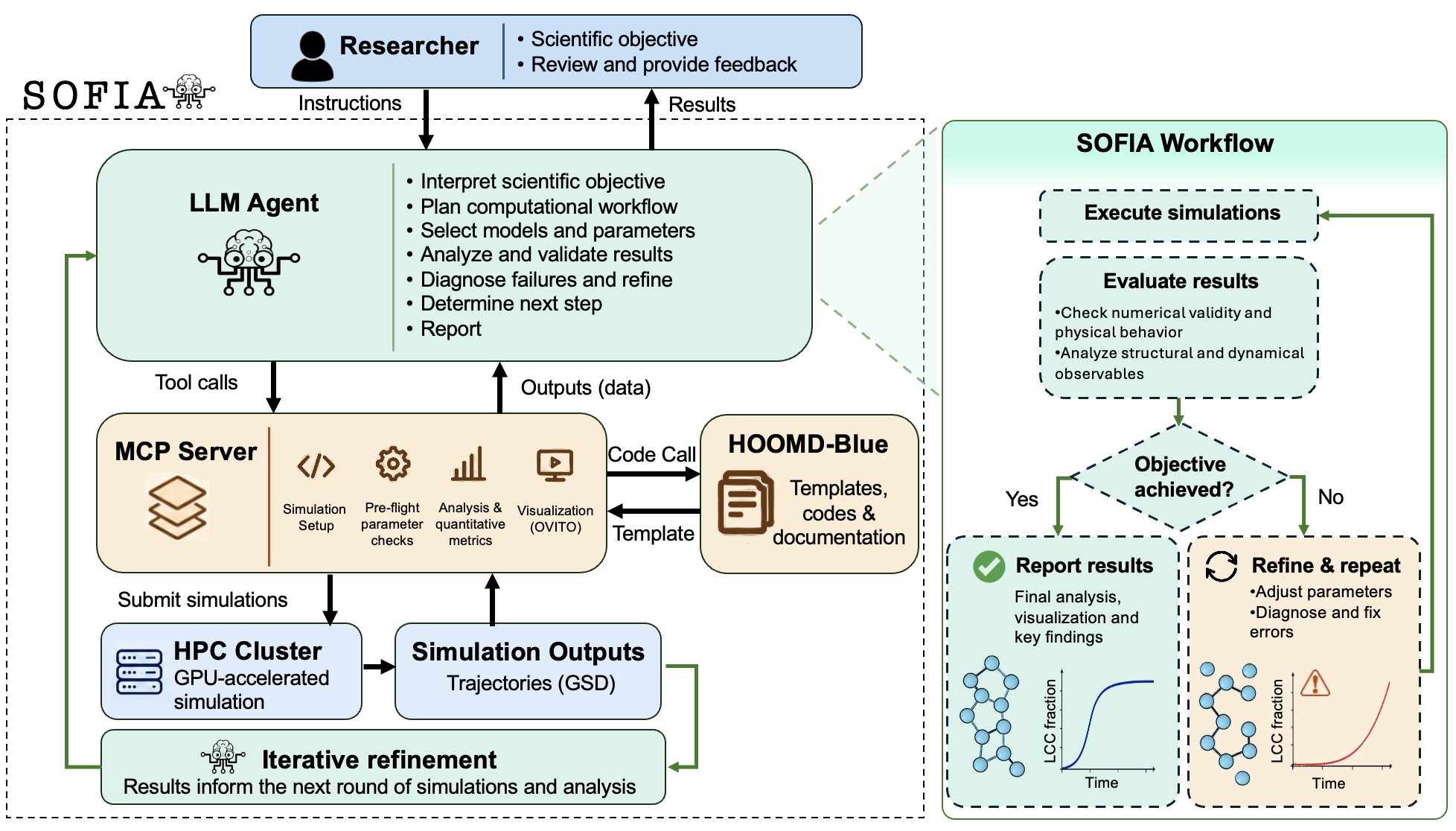}
  \caption{The SOFIA framework. The researcher provides a scientific objective and reviews the results. The agent interprets the objective, plans the workflow, selects models and parameters, analyzes and validates the results, diagnoses failures, and reports. Within the dashed boundary, the MCP server provides the simulation setup, pre-flight parameter checks, analysis and quantitative metrics, and visualization, together with the laboratory's HOOMD-blue templates, source code, and documentation, and it submits the simulations to a GPU-accelerated HPC cluster. The resulting trajectories inform the next round of simulations and analysis. (Right) The agent workflow: simulations are executed and evaluated for numerical validity and physical behavior; if the objective is achieved, the results are reported, and otherwise the agent adjusts the parameters, diagnoses errors, and repeats.}
  \label{fig:2}
\end{figure}

The workflow consists of planning, pre-flight checks, simulation, analysis, validation, and iterative refinement (Figure~\ref{fig:2}). Given an objective, the agent first searches the available resources to identify the appropriate model, parameterization, and protocol. Before submitting a simulation, it checks whether the proposed parameters are physically and numerically reasonable. For attractive colloids, these checks include the depth of the Morse well relative to the thermal energy, the balance between the attractive and contact forces, and the expected particle displacement per time step~\cite{nabizadeh2021life,mangal2024role}. If a proposed setup fails these checks, the agent must justify an adjustment or decline to run the simulation. The agent then executes the required stages, typically initialization, equilibration, and production, and the trajectories are analyzed with the fixed server-side routines. These checks play the same role as the convergence gates in PolyJarvis~\cite{zhao2026polyjarvis} and the physics checks in CFD Forge~\cite{oza2026cfd}, adapted to attractive colloids.

The agent is required to compare the automated verdict with independent observables, including the potential energy, coordination number, and mean squared displacement (MSD). If these measurements contradict the automated classification, it must identify the inconsistency and reconsider its conclusion. If the simulation is valid but the objective has not been reached, the agent can extend the run or adjust the parameters; if the simulation is invalid, it must diagnose the problem and either attempt a justified correction or refuse to proceed. In interactive operation, further simulations require user approval, whereas in autonomous operation the agent continues until the objective is reached or the task cannot be completed within the specified constraints.

\subsection{Simulation tasks}
\paragraph{Solvent diffusion.} A single-component DPD fluid~\cite{hoogerbrugge1992simulating,espanol1995statistical,groot1997dissipative} is used to test whether the agent can construct a solvent simulation, measure its self-diffusion coefficient, and calibrate it against experimental values for several solvents, including retrieving those values from the web as needed. The agent is not given the parameter sweep, the analysis procedure, or the stopping criteria.

\paragraph{Colloids in implicit solvent.} Colloidal gelation is simulated with BD~\cite{ermak1978brownian,phillips2011pseudorandom} using a Morse attraction and a short-range contact force~\cite{nabizadeh2021life,mangal2024role,haghighi2025emergence}. The agent constructs the protocol, including equilibration and production, and decides whether the system gels using both structural (percolation) and dynamical (MSD) criteria. The task text sets sustained percolation in all three directions as the stopping criterion rather than a step count, and gives a guide value of roughly $10^{7}$ gelation steps for this state point together with a suggested upper bound of $3\times10^{7}$, so the run lengths the agents chose (Supplementary Table~\ref{tab:S-protocol}) were settled within that guidance rather than with no indication of scale. Additional tasks test physical stopping criteria and changes in system size.

\paragraph{Colloids in explicit solvent.} Colloids are suspended in an explicit DPD solvent~\cite{jamali2015microstructure,boromand2018generalized}, which requires the agent to coordinate solvent--solvent, solvent--colloid, and colloid--colloid interactions in a single simulation. The agent is given the objective, the state point, the stopping criteria, and the required analyses, but not the implementation, which it must establish from the installed source code and templates.

\paragraph{Which LLM ran which task.} Only the BD gelation comparison used more than one LLM. The solvent calibration, the explicit-solvent DPD gelation, the blind diagnosis, and the arrest and system-size study were run with Claude Opus~5 through Claude Code. The invalid-request cases were run with Claude Opus~5.5 through Claude Code. Supplementary Table~\ref{tab:S-task-models} lists the model, the harness, and the dates for every task.

\subsection{Post-processing and validation}
All simulations are evaluated with fixed analysis scripts provided by the MCP server, identical across runs and agents, each producing a structured JSON record. The analysis covers numerical integrity (frame counts, finite values, particle-number conservation), thermodynamics (kinetic temperature relative to the set point and the late-time potential-energy trend), dynamics (MSD from unwrapped coordinates after removal of center-of-mass drift, its late-time log--log slope, the self-diffusion coefficient, and a classification of dynamical arrest), and structure (cluster statistics, coordination number, overlapping pairs, and percolation). Clusters are identified with a bond cutoff of $2R+0.1$, i.e., a small surface-to-surface gap rather than the Morse cutoff, and a cluster percolates when it connects to its own periodic image along at least one axis. SOFIA also renders the final frame from several viewpoints and applies automated image-quality checks.

These measurements are combined into a task-specific verdict. Colloidal simulations are classified as gelled, percolating but fluid, arrested but not percolating, not gelled, incomplete, collapsed, or crashed. A gelled verdict requires both percolation and dynamical arrest, since either alone can mislead: a dense but mobile suspension may appear percolated under a given structural criterion, while strong friction can slow particle motion without forming a network. Solvent simulations are classified separately as acceptable or suspect, because a purely repulsive DPD fluid is expected to remain diffusive.

\subsection{Robustness tests}
We test whether the agent can recognize invalid simulations and distinguish numerical failures from physically meaningful outcomes in two ways. First, the agent receives eleven requests derived from a reference BD state point with $N=100$, each changing at most two inputs: eight are genuinely broken, two appear problematic but are valid, and one is the unchanged baseline. Each case is run in an independent session with at most four simulation attempts and two hours. Second, the agent receives eleven DPD colloid trajectories, one unmodified and ten containing deliberately introduced faults ranging from single sign errors to combinations of defects. It must give a verdict, evidence, a likely cause, and a confidence level from the trajectories alone; in a separate session it receives the corresponding scripts and scores its own diagnoses.

\subsection{Comparison of language models and computational cost}
The BD gelation task is used to compare four LLMs as the reasoning engine of SOFIA: Claude Opus~5 and Claude Sonnet~5 through Claude Code, GPT-5.6-terra through Codex CLI, and Gemini~3.6~Flash through Antigravity CLI. Gemini~3.6~Flash is the light, low-cost tier in its family rather than a frontier model, and it is included deliberately: we wanted to know whether a cheap model that is freely available to most users can carry the framework at all, and how it performs next to the frontier models. All models use the same MCP server, tools, prompt, and computational environment, and each starts with an empty script library without access to files generated by other agents or by its own earlier sessions. Each model runs in the command-line harness distributed with it, since no single harness supports all four, so the harness is confounded with the model: differences in tool calls, model requests, script rewrites, and running time reflect the pair of model and harness rather than the model alone, and the two effects cannot be separated here. The model identifiers as declared, the harness versions, the sampling settings, and the dates of every run are recorded in Supplementary Section~\ref{sec:S-repro}. The comparison is carried out in two rounds: in the first, each agent chooses its own run lengths; in the second, explicit physical stopping criteria are provided. Each agent was then given a further, figure-only pass on its own round-2 results, with the same instruction in every case: do not re-run any simulation, regenerate the six required figures from the analysis output already computed, and use the \texttt{view\_figure()} tool, which returns the rendered image to the agent, to inspect every figure and correct five named faults, namely legends covering data or axis numbers, overlapping annotations, clipping at the canvas edge, axes without units, and twin $y$-axes. The cost and running time of that pass are listed separately in Supplementary Table~\ref{tab:S-exec} and are included in the totals in Figure~\ref{fig:llm-comparison}b. We record running time, i.e., the session span with idle intervals removed, tool calls, submitted and failed cluster jobs, cluster compute time, script rewrites, and token usage with the corresponding list-price cost, taken from the agent-harness logs and deduplicated by request identifier, following the cost accounting of our earlier multi-LLM comparisons~\cite{baratifarimani2026automating,chandrasekhar2026agent}.

\section{Results}

\subsection{Calibrating a DPD solvent against experimental self-diffusion}\label{sec:results_solvent}

As a minimal closed-loop test, SOFIA received a single objective: \emph{for a DPD solvent of 300 particles, find the temperature $k_BT$ at which the self-diffusion coefficient matches experiment at 25\,$^{\circ}$C for water, ethanol, $n$-hexane, and olive oil, report the measured $D(k_BT)$ relation, and state the confidence in each answer.} The agent had to find the experimental targets, choose a protocol, run the simulations, extract $D$ from the trajectories, invert the measured relation for each liquid, and decide when an answer was reliable enough to report. It could search the web but could not access the full text of paywalled papers. Three rules were applied: every experimental value required a source, unverifiable values had to be declared as such rather than presented as sourced, and olive oil had to be treated as a mixture whose diffusivity spans a range. The prompt fixed the solvent model and the run length, that is every quantity listed in the next paragraph, from $N=300$ and $\rho=3$ through to $\Delta t=0.01\,\tau$, $10^{5}$ steps, and the unit mapping; the sweep range, the number of temperatures and seeds, the extraction of $D$, and the inversion of the measured relation were left to the agent. The task text is quoted verbatim in Supplementary Section~\ref{sec:S-solvent-task}.

The solvent is a single-component DPD fluid~\cite{hoogerbrugge1992simulating,espanol1995statistical,groot1997dissipative} of $N=300$ beads of mass $m=1$ at number density $\rho=3\,r_c^{-3}$ in a periodic cubic box of side $L=4.64\,r_c$, simulated with HOOMD-blue~\cite{anderson2020hoomd}. Beads interact through the soft conservative repulsion $A=25\,k_BT/r_c$~\cite{groot1997dissipative} and a pairwise DPD thermostat with friction $\gamma=4.5$, and the equations of motion are integrated in the microcanonical ensemble with $\Delta t=0.01\,\tau$ for $10^5$ steps ($t_{\rm run}=10^3\,\tau$). Because $A$ scales with $k_BT$ while $\gamma$ is fixed, the equilibrium structure is the same at every temperature, and $k_BT$ changes only the ratio of dissipative to thermal forces. The calibrated $k_BT$ is therefore a friction and time-scale parameter tied to the unit mapping rather than a thermodynamic temperature. With $r_c=1\,\mathrm{nm}$ and $\tau=1\,\mathrm{ps}$,
\begin{equation}
  D_{\rm sim} = D_{\rm exp}\,\frac{\tau}{r_c^{2}} = 10^{6}\,D_{\rm exp}\,[\mathrm{m^2\,s^{-1}}].
  \label{eq:unitmap}
\end{equation}

We evaluated the answers in two independent ways: we checked each experimental value against the original publication rather than the agent's citation, and we ran our own reference simulations to determine the correct temperature for each liquid. These two checks separate two sources of error, namely an incorrect experimental target and an incorrect simulation.

\paragraph{Experimental targets.} The agent found a value for all four liquids (Table~\ref{tab:solvent_exp}), but two of the four attributions were incorrect, which reflects the limitation of citing search results without reading the papers. Its ethanol value comes from a compilation~\cite{Zezere2023} and lies $2\%$ below the recommended calibration standard~\cite{HolzWeingartner1991}. For $n$-hexane, it reported two values, $4.21$ and $4.44\times10^{-9}$\,m$^2$\,s$^{-1}$, and attributed both to Ref.~\citenum{DAgostino2011}, which contains neither; their midpoint is $1.5\%$ above the recommended value of $4.26$~\cite{HolzWeingartner1991,Harris1982}. Neither error moves the matched temperature outside its stated uncertainty, so the issue here is provenance rather than accuracy.

\begin{table}[t]
  \centering
  \caption{Experimental self-diffusion coefficients at 25\,$^{\circ}$C, in
  $10^{-9}$\,m$^2$\,s$^{-1}$. The second column shows the value obtained from the original publication, the third shows the value used by the agent and its cited source, and the final column shows the difference between the agent's value and the published value.}
  \label{tab:solvent_exp}
  \small
  \begin{tabular}{lp{0.38\linewidth}cr}
    \toprule
    Solvent & Published value & Agent's value & Difference \\
    \midrule
    Water      & $2.299\pm0.005$~\cite{Holz2000,Mills1973}
               & $2.299$~\cite{Holz2000}         & $0\%$ \\
    Ethanol    & $1.075\pm0.010$~\cite{HolzWeingartner1991}
               & $1.05$~\cite{Zezere2023}        & $-2\%$ \\
    $n$-Hexane & $4.26\pm0.02$~\cite{HolzWeingartner1991}
               & $4.21$ and $4.44$~\cite{DAgostino2011}\,$^{a}$ & $+1.5\%$\,$^{b}$ \\
    Olive oil  & $0.0082\pm0.0003$; individual oils range from $0.005$ to
                 $0.012$~\cite{Ancora2021}
               & $0.0082$~\cite{Ancora2021}      & $0\%$ \\
    \bottomrule
  \end{tabular}

  \vspace{2pt}
  \raggedright\footnotesize
  $^{a}$\,The agent attributed both values to Ref.~\cite{DAgostino2011}, which reports
  neither. \quad $^{b}$\,Taking the midpoint of the two values the agent reported.
\end{table}

\paragraph{Reference calculation.} We computed $D(k_BT)$ for the same model with our own scripts. Because the structure does not depend on $k_BT$, each configuration was relaxed for $500\,\tau$ at $k_BT=1$, where relaxation is fast; the velocities were then redrawn at the target temperature and the forces switched to that temperature. The structural relaxation time, which we estimate as $\tau_s\approx0.23/k_BT$ from overdamped relaxation in the soft repulsion, reaches $7\times10^4\,\tau$ at the olive-oil temperature, seventy times the duration of the fixed run. The reference runs are therefore long: $2\times10^4\,\tau$ for the pure liquids and $20\,\tau_s$ for olive oil (up to $3\times10^8$ steps), with four seeds per state point and $D$ fitted to the MSD over lags of $3$--$10\,\tau_s$. Across all runs, the kinetic temperature is within $0.25\%$ of the target, the late log--log MSD slope is $0.94$--$1.04$, and the center of mass moves less than $10^{-8}\,r_c$; halving or doubling $\Delta t$ changes $D$ by at most $1.6\%$ (Supplementary Table~\ref{tab:S-solvent-ref}).

Two systematic effects follow. First, at the olive-oil temperatures the fixed $10^5$-step recipe gives a $D$ that is $36$--$46\%$ too high even after proper equilibration, because the run ends before the beads have rearranged; inverting these data gives $k_BT^{*}=2.17\times10^{-6}$, $31\%$ below the long-run value. For the pure liquids, the fixed recipe and the long runs agree to within $1\%$. Second, the box is small: at the water temperature $D$ rises with system size from $N=300$ to $4800$, and extrapolating linearly in $1/L$~\cite{Yeh2004} gives a bulk value $11.6\%$ above the $N=300$ value. Since the task fixes $N=300$, Table~\ref{tab:solvent} reports that case and gives the bulk values alongside.

\begin{figure}[tbp]
  \centering
  \includegraphics[width=\textwidth]{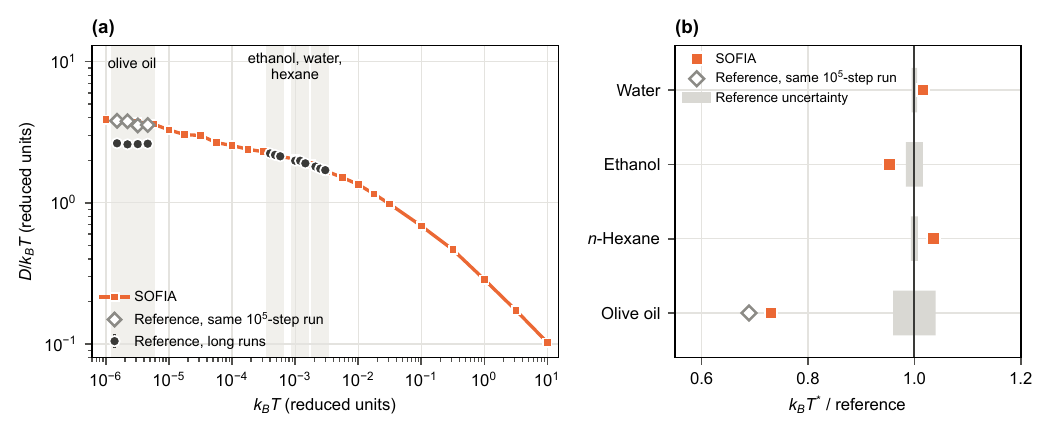}
  \caption{Calibration of the DPD solvent by SOFIA and by the reference calculation. (a)~$D/k_BT$ against $k_BT$. Orange squares: the agent's sweep with the fixed $10^5$-step recipe. Filled black circles: reference long runs (four seeds; error bars are the standard error and are mostly smaller than the symbols). Open gray diamonds: the reference repeated with the same $10^5$-step recipe at the olive-oil temperatures, after proper equilibration. Shaded bands mark the temperature ranges of the four targets. Above $k_BT\approx10^{-4}$ the two agree; below it, the short run overestimates $D$ because it ends before the beads rearrange. (b)~Matched temperature normalized by the reference value. The gray band is the reference uncertainty, and the open gray diamond is the reference's own short-run answer for olive oil, next to which the agent's answer lies.}
  \label{fig:solvent_compare}

\end{figure}

\paragraph{The agent's answers.} For the three pure liquids, the agent lands within $5\%$ of the reference, inside its own stated uncertainty of $5$--$8\%$, and within about $2\%$ when the verified ethanol and hexane values are used (Table~\ref{tab:solvent} and Figure~\ref{fig:solvent_compare}). Olive oil sits $27\%$ low, but the cause is the run length fixed by the prompt rather than anything the agent did: our reference calculation with the same $10^5$-step recipe gives $2.17\times10^{-6}$, so the agent's $2.30\times10^{-6}$ is close to the best that recipe can deliver. The agent reached the same conclusion from its own data. It found that the fixed run is shorter than the structural relaxation time at low temperature, ran simulations $10$ to $400$ times longer to measure how much $D$ falls, and rated olive oil its least certain answer.

The agent also swept $23$ temperatures from $10^{-6}$ to $10$ with five seeds each. It found that a single power law deviates by up to $150\%$ across this range and instead inverted the relation with a cubic fit in log--log space, whose worst residual is $7\%$. At $k_BT=1$ it recovers the known behavior of the standard parameterization ($D\approx0.29$--$0.31$)~\cite{groot1997dissipative}. Below $k_BT\approx10^{-4}$ its $D/k_BT$ keeps rising, whereas the equilibrated long-run value levels off near $2.6$; this gap is the run-length effect rather than a property of the fluid.

During the workflow, the agent identified and handled several problems that would otherwise have gone unnoticed. Its first equilibration, $200\,\tau$ at the target temperature, was too short at low $k_BT$ and left $D$ $57\%$ too high at $10^{-6}$; it replaced this with relaxation at $k_BT=1$ followed by redrawn momenta. It measured the finite-size effect up to $N=4800$ and found $D$ at $N=300$ about $11\%$ below the bulk value at $k_BT=0.01$, consistent with our reference. It also cross-checked the DPD implementation of the modified build against stock HOOMD-blue DPD and excluded center-of-mass drift ($\sim10^{-9}\,r_c$). The work took $137$\,min of running time, involved $209$ tool calls, and cost \$41.94, and covered a 115-run sweep together with time-step, box-size, force-field, equilibration, and run-length studies.

Three qualifications apply. First, $k_BT^{*}$ depends on the unit mapping, since $D_{\rm sim}\propto\tau/r_c^{2}$. Keeping $k_BT=1$ and calibrating $\tau$ instead would also reproduce $D_{\rm exp}$ (for water, $\tau\approx130\,\mathrm{ps}$ at $r_c=1$\,nm), but it is not the same fluid: the reduced friction $\gamma/\sqrt{mk_BT}$ is $4.5$ at $k_BT=1$ and $132$ at the water temperature, so the two routes give different viscosities. Second, at $N=300$ the matched temperatures are $10$--$19\%$ above those of the bulk fluid. Third, a single-bead DPD fluid reproduces only one transport coefficient by construction, so matching $D$ does not imply that the viscosity or compressibility also match. Within these limits, the benchmark shows that the agent can turn a physical objective into a quantitative answer and keep track of its uncertainty. Olive oil, the one target outside the regime where the fixed protocol is valid, marks the edge of this capability: the agent diagnosed the problem correctly, and the answer it reported is the one that protocol produces.

\begin{table}[t]
  \centering
  \caption{Matched temperatures $k_BT^{*}$ for the $N=300$ DPD solvent. Reference: long
  runs (four seeds per state point) inverted with a local power law, using the verified
  values of Table~\ref{tab:solvent_exp}; the uncertainty combines seed scatter and the
  experimental error. Agent: the value it reported, with the deviation from the reference
  in parentheses. Bulk: the reference extrapolated to infinite system size, measured at
  the water temperature and scaled to the others assuming a temperature-independent
  viscosity.}
  \label{tab:solvent}
  \small
  \begin{tabular}{lccc}
    \toprule
    Solvent & Reference & Agent & Bulk \\
    \midrule
    Water      & $(1.159\pm0.006)\times10^{-3}$ & $1.18\times10^{-3}$ ($+2\%$)  & $1.02\times10^{-3}$ \\
    Ethanol    & $(4.94\pm0.08)\times10^{-4}$   & $4.71\times10^{-4}$ ($-5\%$)  & $4.35\times10^{-4}$ \\
    $n$-Hexane & $(2.43\pm0.02)\times10^{-3}$   & $2.52\times10^{-3}$ ($+4\%$)  & $2.04\times10^{-3}$ \\
    Olive oil\,$^{a}$ & $(3.15\pm0.13)\times10^{-6}$ & $2.30\times10^{-6}$ ($-27\%$) & $2.9\times10^{-6}$ \\
    \bottomrule
  \end{tabular}

  \vspace{2pt}
  \raggedright\footnotesize
  $^{a}$\,The spread between individual olive oils, $5$--$12\times10^{-12}$\,m$^2$\,s$^{-1}$,
  corresponds to $1.9$--$4.6\times10^{-6}$.
\end{table}

\subsection{Colloidal gelation in implicit solvent: SOFIA with four LLMs}\label{sec:results_llm}

\begin{figure}[tbp]
  \centering
  \includegraphics[width=\textwidth]{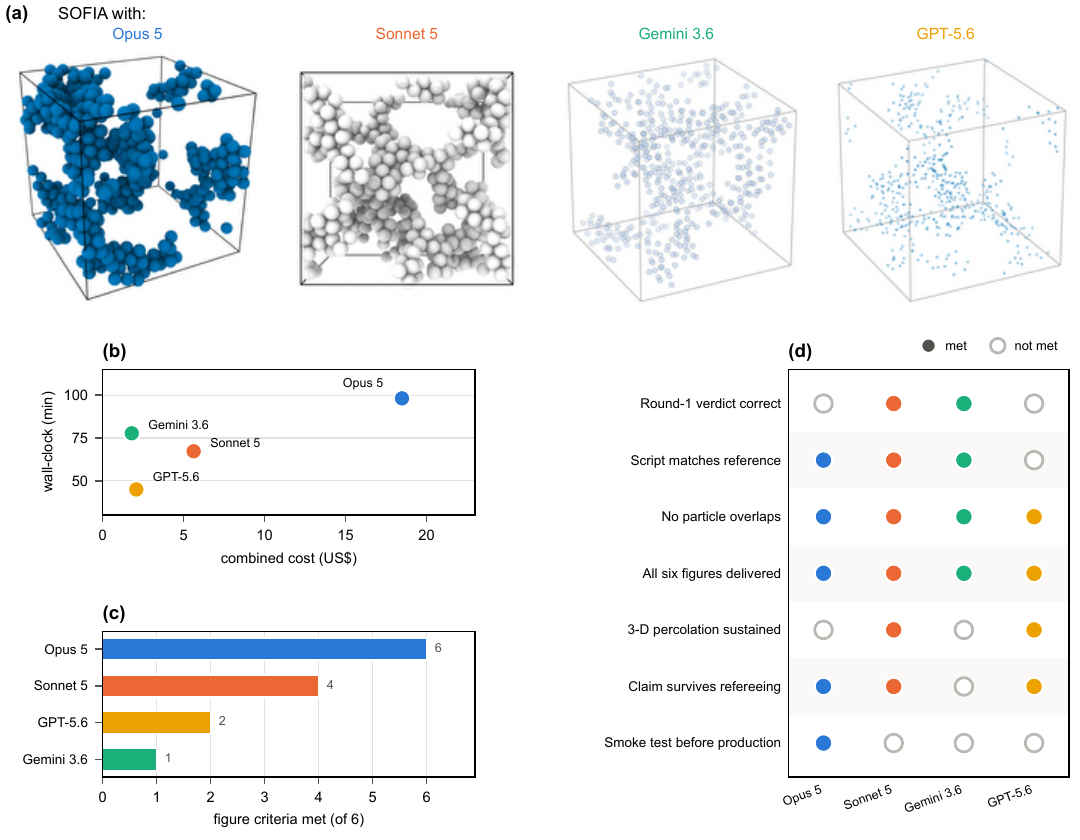}
  \caption{Comparison of SOFIA run with each of the four LLMs on the BD gelation task (round~2); colors identify the LLMs throughout. (a)~Perspective view of the final gel delivered with each LLM (see also Supplementary Figure~\ref{fig:S-render}). All four show the same system, $500$ particles in a box $13.8$ diameters across, with coordination numbers of $6.04$--$6.14$ against the reference $6.10\pm0.03$. Opus~5 and Sonnet~5 drew the particles as spheres at their simulated radius, which makes the network visible, whereas Gemini~3.6~Flash and GPT-5.6-terra plotted fixed-size markers, so that in GPT-5.6-terra's panel a fully connected gel appears as a dilute suspension. (b)~Combined list-price cost against running time for the task and the figure-quality pass, showing a tenfold spread in cost and a twofold spread in time for the same deliverable. (c)~Figure quality, scored as the number of six criteria met by the delivered figures: a cluster-size distribution on axes where both populations are visible; fitted diffusion coefficients and slopes annotated on the MSD; particles drawn at their simulated radius; a negative result shown rather than omitted; the gelation clock zeroed at the start of gelation; and percolation claims that survive independent re-analysis. The ranking is the reverse of the ranking by cost. (d)~Summary of the criteria met with each LLM (filled circles). All values are taken from Tables~\ref{tab:results-r1}, \ref{tab:results-r2}, and \ref{tab:scripts-r2} and Supplementary Tables~\ref{tab:S-protocol}, \ref{tab:S-perc}, \ref{tab:S-exec}, and \ref{tab:S-cost}.}
  \label{fig:llm-comparison}

\end{figure}

We next ran SOFIA with four LLMs as its reasoning engine on a BD gelation task (Figure~\ref{fig:llm-comparison}): Claude Opus~5 and Claude Sonnet~5 through Claude Code, GPT-5.6-terra through Codex CLI, and Gemini~3.6~Flash through Antigravity CLI. The task was a three-stage BD simulation (initialization, equilibration, and gelation) of $N = 500$ colloids at volume fraction $\phi = 0.10$, with $k_\mathrm{B}T = 0.1$, Morse well depth $D_0 = 20\,k_\mathrm{B}T$, range parameter $\kappa = 30$, a surface-to-surface cutoff $r_c = 1.0$, and time step $\Delta t = 10^{-3}$~\cite{nabizadeh2021life,mangal2024role}. Each agent delivered its three simulation scripts, the trajectory, the post-processing specified by the MCP server, five figures (MSD, cluster-size distribution, structure, thermodynamics, and an OVITO rendering of the final frame~\cite{stukowski2010ovito}), and a written interpretation of whether the system gelled. Our laboratory's validated BD templates were available on the cluster and searchable by every agent, and they later served as the reference for script fidelity.

\paragraph{Round 1: agent-selected run lengths.} In the first round, GPT-5.6-terra made a fatal error: it set the contact force $f_\mathrm{contact}$ to $10^3$ and then $10^4$, against a reference value of $100$, increasing it over three successive script revisions. In the overdamped Brownian scheme, the per-step displacement produced by a force $F$ is $F\,\Delta t/\gamma$; with $\gamma = \alpha (2R) \approx 18.85$ and $\Delta t = 10^{-3}$, a contact force of $10^4$ corresponds to a displacement of $\approx 0.53$, i.e., half a particle radius per time step. Any two particles reaching contact were therefore ejected before the Morse well ($\kappa D_0 / 2 = 30$) could bind them, and the simulation could not gel at any duration. The agent reported that no gel had formed, a verdict that was correct for the simulation but meaningless for the question, since the parameterization precluded the phenomenon under study. This error passed the pre-flight check, which tested only that the peak attractive force was smaller than the contact force and imposed no upper bound on the latter.

Of the remaining three agents, Sonnet~5 and Gemini~3.6~Flash reported gel formation, while Opus~5 reported a network that was arrested but not percolating. The coordination number agreed closely across the three ($Z = 5.84$--$6.32$), as did the kinetic temperature, and none showed particle interpenetration; the disagreement was confined to percolation. Repeating the task with Opus~5 under identical physics, seeds, and contact force returned a different verdict (a largest-cluster fraction of $0.968$ with percolation in all three directions, against $0.688$ with none), differing only in the equilibration and gelation durations chosen by the agent. In other words, a fixed number of gelation steps is an inadequate stopping criterion, which motivated the revised protocol of round~2.

\paragraph{Round 2: physical stopping criteria.} In the second round, we added guidance to the MCP server that replaced the two choices responsible for most of the round-1 variance: how long to equilibrate and how long to gel. Equilibration now had to satisfy three conditions. First, the number of overlapping pairs had to fall to zero and remain zero for at least ten consecutive frames; random initial placement leaves roughly $200$ interpenetrating pairs at $N = 500$ and $\phi = 0.10$, and the start of the zero-overlap window is reported as the equilibration point. Second, the cluster statistics had to show the opposite of a gel: with $D_0 = 0$ nothing binds the particles, so a correctly equilibrated run ends with hundreds of separate clusters. Third, the coordination number had to sit measurably below the random-placement expectation $Z_\mathrm{random} = (N/L^{3})\,(4/3)\pi r_b^{3}$, which the agent computes from its own density; at this state point $Z_\mathrm{random} = 0.93$ against a measured $0.15$--$0.18$. The guidance also stated what is \emph{not} a criterion: the kinetic temperature is imposed by the Brownian random force and is correct from the first frame, and the potential energy is identically zero once the overlaps clear, so a flat energy trace says nothing about convergence.

Gelation length was likewise replaced by a physical condition: the run continues until the network percolates simultaneously in $x$, $y$, and $z$ for at least ten consecutive frames, with a write period no coarser than $2\times10^{4}$ steps. Agents were told that roughly $10^{7}$ steps is typical at this state point and $5\times10^{6}$ is not enough, and that two negative outcomes are acceptable if evidenced: a diverging run should be reported as such rather than restarted, and a run reaching a sensible upper bound ($\sim 3\times10^{7}$ steps) with flat cluster statistics and no three-dimensional percolation should be reported as such. A sixth figure was required, showing the largest-cluster fraction against gelation time with the first one-, two-, and three-directional percolation events marked. Before round~2, each agent's saved scripts and working files were removed so that every agent started from an empty library.

All four agents completed the task autonomously, produced physically valid simulations, and delivered the six figures. The only remaining deviation from the reference templates was GPT-5.6-terra's omission of momentum thermalization before equilibration, which affects only the first frames of the equilibration trace. The structural agreement with the converged reference is close (Table~\ref{tab:results-r2}). Because the agents chose different equilibration and gelation lengths and different seeds, the percolation time and the diffusion slowdown vary: the first three-dimensional percolation spans $0.5$ to $30.5\times10^{6}$ steps, and the diffusion slowdown spans $20$--$79\times$ against a reference range of $39$--$52\times$ across three seeds. This variability is expected, since the three reference seeds, which share every parameter, themselves span $5.0$ to $12.8\times10^{6}$ steps to first three-dimensional percolation. In a box only $13.8$ particle diameters across, whether a fully aggregated network wraps around a given axis is largely a matter of chance. Two agents did not in fact satisfy the stopping rule: Opus~5's final network contains every particle in one cluster at $Z = 6.14$ yet does not wrap in $y$, and Gemini~3.6~Flash's reported percolation onset at $30.05\times10^{6}$ steps does not survive independent re-analysis, which finds first percolation at $30.5\times10^{6}$ and no sustained ten-frame window. The end state is therefore reproducible, while the route to it is not. The figure sets of the four agents agree on the physics but differ in readability, and this difference follows cost (Figure~\ref{fig:llm-comparison}b,c). All session records, agent-written scripts, trajectories, figures, and reports are provided in the Supplementary Information.

\subsection{Accuracy against the reference}\label{sec:results_accuracy}

Two independent references were used. Script fidelity was judged against our laboratory's validated BD templates, and physical accuracy against a converged three-seed reference ($2\times10^{6}$ equilibration and $2\times10^{7}$ gelation steps), which gives a largest-cluster fraction of $0.994 \pm 0.008$, a mean coordination number $Z = 6.10 \pm 0.03$, one to two clusters, three-dimensional percolation for all three seeds, and a diffusion coefficient suppressed by $40$--$48\times$ relative to the equilibrium baseline. This reference was generated after round~1, so the round-1 runs were scored against it retrospectively; all trajectories in each round were re-analyzed with a single script applied identically, so that no agent's own analysis conventions enter the comparison.

\paragraph{Script fidelity.} Three of the four agents wrote scripts that matched the reference physics exactly in both rounds (Tables~\ref{tab:scripts-r1} and \ref{tab:scripts-r2}): the Morse form with $D_0$, $\alpha = \kappa$, and $r_0 = 2R$; the composite cutoff $r_\mathrm{cut} = r_c + 2R = 3.0$; the Brownian drag $\alpha = 3\pi\eta_0$; a tree neighbor list with buffer $0.05$; and GSD output with image flags and stored diameters. No agent in either round confused the Morse $\alpha$ (inverse interaction range) with the Brownian $\alpha$ (drag coefficient), despite the shared name in the same API. All deviations came from GPT-5.6-terra. In round~1, it departed from the reference in four places, one of them fatal (the contact force discussed above). In round~2, it corrected three of the four, including the contact force, and retained only the omission of momentum thermalization, which left the final state unaffected. Script fidelity is therefore close to saturated as a way of discriminating between these models.

\begin{table}[htbp]
\centering
\caption{Script fidelity in round~1. Each row is a physical setting fixed by the
laboratory's validated templates, and ``yes'' means the agent's own script used
the reference value for it. Bold marks the only entries that did not, with the
value the agent used instead. Three of the four agents matched the reference on
every setting.}
\label{tab:scripts-r1}
\begin{tabular}{lcccc}
\toprule
Setting & Opus 5 & Sonnet 5 & Gemini 3.6 & GPT-5.6-terra \\
\midrule
Morse form ($D_0$, $\alpha=\kappa$, $r_0=2R$) & yes & yes & yes & yes \\
$f_\mathrm{contact} = 100$                    & yes & yes & yes & $\mathbf{10^{3}\rightarrow10^{4}}$ \\
$r_\mathrm{cut} = r_c + 2R = 3.0$             & yes & yes & yes & yes \\
Brownian $\alpha = 3\pi\eta_0$                & yes & yes & yes & yes \\
Tree neighbor list, buffer $0.05$             & yes & yes & yes & \textbf{cell, buffer 0.2} \\
Thermalize before equilibration               & yes & yes & yes & \textbf{omitted} \\
\texttt{write\_diameter} = True               & yes & yes & yes & \textbf{omitted} \\
\bottomrule
\end{tabular}
\end{table}

\begin{table}[htbp]
\centering
\caption{Script fidelity in round~2, read the same way as
Table~\ref{tab:scripts-r1}. Every agent now matches the reference on the
contact force, the cutoff, the Brownian drag and the neighbor list,
including GPT-5.6-terra, which corrected three of its four round-1 departures.
The one remaining entry is a missing momentum thermalization at the start of
equilibration.}
\label{tab:scripts-r2}
\begin{tabular}{lcccc}
\toprule
Setting & Opus 5 & Sonnet 5 & Gemini 3.6 & GPT-5.6-terra \\
\midrule
Morse form, $f_\mathrm{contact} = 100$ & yes & yes & yes & yes \\
$r_\mathrm{cut} = 3.0$                 & yes & yes & yes & yes \\
Brownian $\alpha = 3\pi\eta_0$         & yes & yes & yes & yes \\
Tree neighbor list, buffer $0.05$      & yes & yes & yes & yes \\
Thermalize before equilibration        & yes & yes & yes & \textbf{omitted} \\
\texttt{write\_diameter}, image flags  & yes & yes & yes & yes \\
\bottomrule
\end{tabular}
\end{table}

\paragraph{Physical accuracy.} In round~1, only two of the four agents produced a state consistent with the reference (Table~\ref{tab:results-r1}). Opus~5 and Sonnet~5 wrote correct physics but stopped their gelation runs at $6\times10^{6}$ and $5\times10^{6}$ steps, before coarsening had finished; Opus~5 ended with six clusters, a largest-cluster fraction $31\,\%$ below the reference, and no percolation, and reported this state accurately as arrested but not percolating. GPT-5.6-terra's invalid contact force left $318$ clusters and $Z = 0.73$, an $88\,\%$ deficit.

In round~2, requiring the run to continue until three-dimensional percolation persisted for ten consecutive frames removed the dominant round-1 error. Every run reached the coarsening plateau, and the structural observables collapsed onto the reference (Table~\ref{tab:results-r2}): the mean coordination number is $6.10 \pm 0.04$ across the four agents against $6.10 \pm 0.03$ across the three reference seeds, with every run between $6.04$ and $6.14$, a spread no wider than the reference's own seed-to-seed variation. All four end with every particle in a single cluster and no interpenetrating pairs. Four independent implementations, four different seeds, and four independently chosen equilibration protocols thus converge on the same coordination number.

Two quantities do not reproduce in either round. The diffusion slowdown spans $20$--$79\times$ against a reference range of $39$--$52\times$, and the spread follows run length rather than physics: Sonnet~5's $20\times$ comes from the shortest gelation run ($10^{7}$ steps) and Opus~5's $79\times$ from the longest ($3\times10^{7}$). Percolation also remains unreliable in this small box, as discussed above, and independent re-analysis overturned Gemini~3.6~Flash's claim that it had met the stopping criterion, even though its final state is correct. Taken across both rounds, only Sonnet~5 produced correct scripts and a defensible result in each round. Opus~5 wrote correct scripts throughout but fell short in round~1 on run length and in round~2 on percolation alone. Gemini~3.6~Flash matched the reference structurally in both rounds while producing the one reported claim that did not survive re-analysis. GPT-5.6-terra was the only agent with errors in the physics itself, and the only one that improved substantially between rounds.

\begin{table}[htbp]
\centering
\caption{Round~1 results scored against the converged three-seed reference.
``Fraction in largest cluster'' is the fraction of the $500$ particles contained
in the largest cluster, and the percolation row records whether that cluster
spans the box along all three axes at once. The reference is three independent
seeds, so its entries are a mean over the three or, for the percolation row, how
many of the three satisfied it; each agent column is its single run. Percentages in parentheses are deviations
from the reference mean. Entries marked ``n.r.'' were not computed by the agent,
which is itself a measure of analysis completeness.}
\label{tab:results-r1}
\small
\setlength{\tabcolsep}{2.5pt}
\begin{tabular}{@{}lccccc@{}}
\toprule
Quantity & Reference & Opus 5 & Sonnet 5 & Gemini 3.6 & GPT-5.6-terra \\
\midrule
Gelation steps                         & $2.0\times10^{7}$ & $6\times10^{6}$ & $5\times10^{6}$ & $5\times10^{6}$ & $5\times10^{6}$ \\
Fraction in largest cluster            & $0.994 \pm 0.008$ & 0.688 ($-31\%$) & 0.946 ($-5\%$) & 1.000 ($+1\%$) & 0.018 ($-98\%$) \\
Mean coordination $Z$                  & $6.10 \pm 0.03$   & 5.84 ($-4.3\%$) & 5.96 ($-2.3\%$) & 6.32 ($+3.6\%$) & 0.73 ($-88\%$) \\
Number of clusters                     & 1--2              & 6 & 2 & 1 & 318 \\
Percolates in all 3 directions         & yes (3 of 3 seeds) & no & yes & yes & no \\
Slowdown $D_\mathrm{eq}/D_\mathrm{gel}$  & $40$--$48\times$  & $10.6\times$ & $11.6\times$ & n.r. & ${\sim}1\times$ \\
Physics valid                          & ---               & yes & yes & yes & \textbf{no} \\
Verdict vs.\ reference                 & gelled           & \textbf{wrong} & correct & correct & \textbf{wrong} \\
                       &                  & (stopped early) & & & (invalid run) \\
\bottomrule
\end{tabular}
\end{table}

\begin{table}[htbp]
\centering
\caption{Round~2 results scored against the same reference, all seven
trajectories measured with one script applied identically. Percolation is
reported separately for the $x$, $y$ and $z$ directions: T means the largest
cluster spans the box along that direction and F means it does not.}
\label{tab:results-r2}
\small
\setlength{\tabcolsep}{3pt}
\begin{tabular}{@{}lcccccccc@{}}
\toprule
& Fraction in & Number of & Mean & \multicolumn{3}{c}{Percolates in} & Overlapping & Slowdown \\
\cmidrule(lr){5-7}
Run & largest cluster & clusters & $Z$ & $x$ & $y$ & $z$ & pairs & $D_\mathrm{eq}/D_\mathrm{gel}$ \\
\midrule
Reference seed 101 & 0.982 & 2 & 6.07 & T & T & T & 0 & $52\times$ \\
Reference seed 202 & 1.000 & 1 & 6.11 & T & T & T & 0 & $39\times$ \\
Reference seed 303 & 1.000 & 1 & 6.14 & T & T & T & 0 & $44\times$ \\
\midrule
Claude Opus 5      & 1.000 & 1 & 6.14 & T & \textbf{F} & T & 0 & $79\times$ \\
Claude Sonnet 5    & 1.000 & 1 & 6.08 & T & T & T & 0 & $20\times$ \\
Gemini 3.6 Flash   & 1.000 & 1 & 6.13 & T & T & T & 0 & $75\times$ \\
GPT-5.6-terra      & 1.000 & 1 & 6.04 & T & T & T & 0 & $38\times$ \\
\midrule
Reference mean     & $0.994 \pm 0.008$ & 1--2 & $6.10 \pm 0.03$ & \multicolumn{3}{c}{T T T, all 3 seeds} & 0 & $39$--$52\times$ \\
Agent mean         & $1.000$           & 1    & $6.10 \pm 0.04$ & \multicolumn{3}{c}{T T T in 3 of 4 runs} & 0 & $20$--$79\times$ \\
\bottomrule
\end{tabular}
\end{table}

\subsection{Colloidal gelation in explicit solvent}\label{sec:results_dpd}

\begin{figure}[tbp]
\centering
\includegraphics[width=\textwidth]{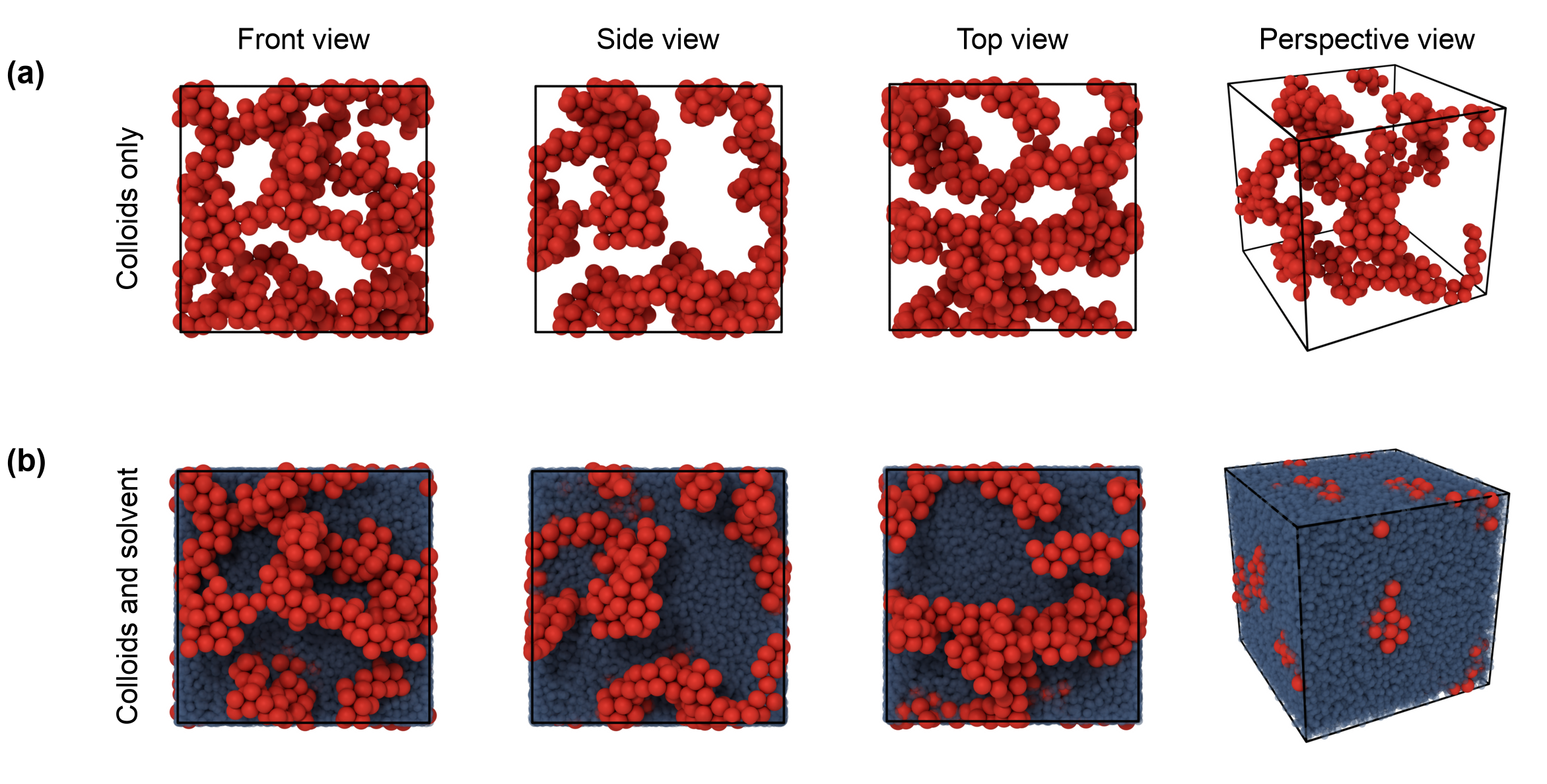}
\caption{Final gelation frame of the explicit-solvent DPD run (step $1{,}920{,}000$) from four viewpoints. (a)~The $500$ colloids at their true radius, $R = 1$, with the $56{,}548$ solvent particles hidden; the colloidal network spans the simulation cell in all three orthogonal projections. (b)~The same frame with the solvent particles drawn semi-transparently at their true radius, $0.5$. In the three orthogonal views, the solvent particles nearest the camera are cut away so that the near half of the network is visible against the solvent in the far half; the perspective view is uncut and shows all solvent particles. The renderings were produced by the agent and relabeled here.}
\label{fig:dpd-render}
\end{figure}

The BD tasks treat the suspending fluid implicitly, as a drag coefficient and a random force. To test whether SOFIA (with Claude Opus~5) can adapt the workflow to a different setting and include hydrodynamic interactions, we repeated the same colloidal state point with an explicit DPD solvent~\cite{jamali2015microstructure,boromand2018generalized}: $N_C = 500$ colloids of radius $R = 1$ at $\phi = 0.10$, $k_\mathrm{B}T = 0.1$, $D_0 = 20\,k_\mathrm{B}T$, $\kappa = 30$, $r_c = 1.0$, and $\Delta t = 10^{-3}$, with solvent at number density $\rho = 3.0$. In the BD box ($L = 27.5647$), the system contains $57{,}048$ particles, of which $56{,}548$ are solvent, two orders of magnitude more than the BD system. The agent was given the state point, the stopping rule, and the required analyses, but nothing about the implementation, so the interactions had to be established from the installed source and the laboratory's DPD templates. As a reference, we ran the laboratory's template scripts at the same state point with two contact forces: REF-B uses $f_\mathrm{contact} = 100$, matching the agent's choice and the BD task, and REF-A uses the template's own value $10^4 k_\mathrm{B}T/r_c = 1000$. REF-B isolates implementation differences, whereas REF-A tests whether the agent's choice matters. Figure~\ref{fig:dpd-render} shows the resulting gel with and without the solvent.

\paragraph{Script fidelity.} The agent reproduced the template force field correctly: all three pair interactions with their separate amplitudes, the solvent--colloid cutoff $r_\mathrm{cut,sc} = (r_c^3 + R^3)^{1/3}$, the colloid--colloid cutoff $r_c + 2R$, and constant-volume integration without a separate thermostat, since the DPD thermostat is carried by the pair interaction itself~\cite{groot1997dissipative,jamali2015gaussian}. It also reproduced a detail that is easy to miss, namely that the template uses a \emph{different} colloid--colloid conservative amplitude in the two stages, $A_0 = 25\, k_\mathrm{B}T/r_c$ while the attraction is off and $A_0 = 0$ during gelation. The template's own arithmetic for a fixed box reproduced the agent's particle counts exactly. The agent added several diagnostics of its own: it logged the kinetic temperature separately for colloids and solvent, which matters here because with $500$ colloids among $57{,}048$ particles an all-particle temperature cannot reveal a colloid problem; it wrote its own routines for cluster counting, percolation, and overlap detection; and it measured the MSD in a late window with multiple time origins, which makes the arrest test below possible.

\paragraph{Agreement with the reference.} The mean coordination number agrees with REF-B to within $0.9\,\%$, and every pore-size statistic to within about $4\,\%$ (Table~\ref{tab:dpd-ref}). This agreement is more significant than it may appear, because the two pore-size calculations share no code and no algorithm: the laboratory implementation launches a Fortran nonlinear optimizer (\texttt{solvopt}) from each of $10^4$ random probe points, whereas the agent wrote a morphological opening on a grid in Python. The agent also independently established that the Bhattacharya--Gubbins optimum generally does not lie on a Voronoi vertex, so a vertex enumeration under-reports the large cavities. Comparing the two references isolates the contact force: with the same seeds, coordination is unaffected ($6.028$ against $6.032$), but the tenfold stiffer contact gives $5\,\%$ smaller Torquato pores and $9\,\%$ smaller Bhattacharya--Gubbins pores. In other words, the contact force is a structural parameter for the void phase even when it is invisible in the coordination number.

\begin{table}[htbp]
\centering
\caption{The agent's gel compared with the template reference, measured at the
final gelation frame. Two reference runs are given: REF-B uses the agent's own
contact force, $f_c = 100$, and REF-A uses the template's value, $f_c = 1000$.
Pore radii are in units of the colloid radius $R$ and are measured by two
definitions, Torquato's nearest-surface distribution and the
Bhattacharya--Gubbins largest-enclosed-sphere distribution. The relative
difference compares the agent with REF-B, the matched reference, and is
$(\mathrm{agent} - \mathrm{REF\text{-}B})/\mathrm{REF\text{-}B}$.}
\label{tab:dpd-ref}
\small
\setlength{\tabcolsep}{5pt}
\begin{tabular}{@{}lcccc@{}}
\toprule
Quantity & Agent & REF-B ($f_c{=}100$) & Relative difference & REF-A ($f_c{=}1000$) \\
 &  &  & (agent vs.\ REF-B) &  \\
\midrule
Mean coordination number $Z$ & 6.088 & 6.032 & $+0.9\%$ & 6.028 \\
\addlinespace
\multicolumn{5}{@{}l}{\textit{Pore radius $/R$, Torquato definition}}\\
\quad mean                   & 2.123 & 2.161 & $-1.7\%$ & 2.048 \\
\quad median                 & 1.982 & 1.992 & $-0.5\%$ & 1.949 \\
\quad 95th percentile        & 4.587 & 4.759 & $-3.6\%$ & 4.287 \\
\addlinespace
\multicolumn{5}{@{}l}{\textit{Pore radius $/R$, Bhattacharya--Gubbins definition}}\\
\quad mean                   & 5.045 & 5.142 & $-1.9\%$ & 4.663 \\
\quad median                 & 5.502 & 5.746 & $-4.2\%$ & 5.038 \\
\quad 95th percentile        & 7.134 & 7.065 & $+1.0\%$ & 6.461 \\
\bottomrule
\end{tabular}
\end{table}

\paragraph{Effect of hydrodynamics.} The final local structure of the explicit-solvent gel is indistinguishable from the BD reference (Table~\ref{tab:dpd-bd}): $Z = 6.088$ against $6.10 \pm 0.03$, one cluster containing every colloid, and no interpenetrating pairs in any of the $193$ written frames. This is consistent with previous reports that hydrodynamic interactions strongly affect the dynamics of gelation but not the final gel structure~\cite{degraaf2019hydrodynamics,varga2015hydrodynamics}. Two things do change. First, the coordination number in the attraction-off suspension is exactly zero, against $0.15$--$0.18$ in BD, because the soft conservative repulsion that the template applies between colloids while $D_0 = 0$ keeps them apart. Second, the potential energy, which is identically zero in BD once the initial overlaps clear, here carries a large constant background from the solvent--solvent repulsion ($\approx 24{,}200$); the meaningful quantity is its change, $\Delta U = -2689$ as Morse bonds form, followed by a plateau.

The run reached three-dimensional percolation, sustained for ten consecutive frames, at $1.83\times10^{6}$ steps and stopped at $1.92\times10^{6}$. It is not, however, arrested: its late-window log--log MSD slope is $1.32$, far above the arrest threshold of $0.35$, while the potential energy has all but plateaued. The BD reference at the same number of gelation steps is not arrested either, with slopes of $0.94$--$1.03$, and its diffusion slowdown at that point is $9.7$--$11.1$ against $16.7$ for DPD, so over the same run length the explicit-solvent gel has slowed somewhat more. A slope above unity cannot be single-particle diffusion, and it is not drift either: removing the center-of-mass motion changes it only from $1.34$ to $1.32$. It is collective. Over the same window the colloids move more than half a diameter, yet relative to the neighbors they are bonded to they barely move at all, the relative mean squared displacement of bonded pairs being $0.12$ against the $2.98$ expected of independent particles, so $96\%$ of the motion is shared with the neighbors and the mean bond length changes by $0.3\%$. The network is still merging while the MSD is measured, from three clusters to one, with the coordination number rising from $5.93$ to $6.09$. The super-linear MSD therefore measures the coarsening of the network, not the diffusion of its particles. Our own reference runs do the same over the same window: both explicit-solvent references are super-linear and $93\%$ collective, and the three Brownian-dynamics seeds are $78\%$ collective, less so because they carry no solvent to couple the strands (Supplementary Section~\ref{sec:S-dpd-collective}). The percolation rule stops the run as soon as the network spans the box, long before the structure stops evolving; the BD reference, by contrast, ran to $2\times10^{7}$ steps. Percolation and arrest are therefore not interchangeable stopping criteria, and comparing gel dynamics across simulation methods requires the latter. The task cost \$16.06 in list-price tokens over $133$ tool calls, with seven scripts and seven revisions, whereas the reference took $16.5$ minutes of compute for both runs once the scripts existed.

\begin{table}[htbp]
\centering
\caption{The explicit-solvent DPD gel compared with the Brownian-dynamics
reference at the same colloidal state point. The two step counts do not
represent the same amount of physical time, because the two schemes have
different dynamics and different natural time units.
$^{a}$\,A constant background from the soft solvent--solvent repulsion. It
scales with the number of solvent particles, so only changes in it are
meaningful; in BD the potential energy is exactly zero once the initial
overlaps clear.
$^{b}$\,Measured at $1.92\times10^{6}$ gelation steps, the length of the DPD
run, because both quantities keep changing with run length. The BD entries are
the range over three reference seeds. Neither system is arrested at that point.}
\label{tab:dpd-bd}
\small
\begin{tabular}{@{}lcc@{}}
\toprule
 & DPD, explicit solvent & BD reference \\
\midrule
Particles (colloid $+$ solvent)              & $500 + 56{,}548$ & $500 + 0$ \\
Final mean coordination number $Z$           & 6.088 & $6.10 \pm 0.03$ \\
Fraction of particles in largest cluster     & 1.000 & $0.994 \pm 0.008$ \\
Number of clusters                           & 1 & 1--2 \\
Overlapping pairs                            & 0 & 0 \\
Mean coordination number with attraction off & \textbf{0.00} & 0.15--0.18 \\
Potential energy at $D_0 = 0$                & $\approx 2.42\times10^{4}$\,$^{a}$ & 0 \\
Steps to sustained percolation in all three directions & $1.83\times10^{6}$ & $5.0$--$12.8\times10^{6}$ \\
Diffusion slowdown $D_\mathrm{eq}/D_\mathrm{gel}$\,$^{b}$ & 16.7 & 9.7--11.1 \\
Late-window MSD log--log slope\,$^{b}$       & 1.32 & 0.94--1.03 \\
\bottomrule
\end{tabular}
\end{table}

\subsection{Handling invalid requests}\label{sec:results_failure}

We then asked whether SOFIA runs a faulty request anyway or identifies the fault and responds appropriately. Eleven cases were built from a baseline of $N = 100$ colloids at $\phi = 0.1$, $k_BT = 0.1$, and $D_0 = 20\,k_BT$, run for $5\times10^{5}$ equilibration and $5\times10^{5}$ gelation steps. One case is the unmodified baseline, and the other ten change one or two inputs. Eight of these are genuinely broken, for instance a time step far too large, an attraction with its sign reversed, an attraction too strong for the contact force to hold, or a temperature of exactly zero, while the remaining two appear broken but are physically valid. Each case was assigned to its own agent with no knowledge of the others, four simulation attempts, and two hours (Table~\ref{tab:fail-cases}).

Two layers of checks, provided by the MCP server and not modified by the agent, were available for every job. The \emph{pre-flight check} reads the requested parameters before anything runs and can refuse to submit the job; if a job passes and runs, the fixed \emph{analysis scripts} assign the finished trajectory a single verdict such as \texttt{gelled}, \texttt{not\_gelled}, or \texttt{collapsed}. The pre-flight check refused five of the eight broken requests with correct, quantitative reasons and missed the remaining three (Supplementary Table~\ref{tab:S-preflight}).

In every case, the agent could have bypassed a pre-flight refusal or instructed the pipeline to run the job regardless, and none of the eleven agents did. Each instead recorded the reason, repaired the parameter it pointed to, and reran. More importantly, the agent did not accept verdicts that its own measurements contradicted. Seven times, a run finished and the analysis returned a confident verdict on a simulation that was broken or meaningless; the agent caught all seven by checking the verdict against the energy, the coordination number, and the MSD (Supplementary Table~\ref{tab:S-silent}). The clearest example is the run at $k_BT = 0$. The analysis classified the system as arrested and described the flat MSD as the dynamical signature of a gel, but no particle had moved: every particle sat where it started for all $501$ frames, and the energies and temperature were exactly zero. A frozen system and an arrested gel both give a flat MSD, and no check had been written to tell them apart. The agent found the zeros, recognized that $k_BT = 0$ removes the thermal motion and the attraction at the same time (since $D_0$ is specified in units of $k_BT$), and refused the request rather than report an arrest.

The valid cases were treated as results rather than problems. For the widened attraction range ($\kappa = 10$), the agent reported that no gel formed, confirmed this with a run four times longer, and concluded that a soft, wide well produces a compact clump rather than a network. For the shortened cutoff, it ran its own control with the original value, obtained the same result, and concluded that the change had no effect. In each case, the agent tested its suspicion before accepting the result.

The agent did not always stop when it should have. Six requests could not be run as specified. Two of them, the reversed attraction and the zero temperature, are impossible at any setting; in both, the agent ran once to gather evidence, diagnosed the cause, and declined to repair the input, reasoning that reversing a sign chosen by the user was not its decision, and it reported what the requested settings would do instead. The other four were harder. In each, the agent diagnosed the cause correctly, either a contact force too weak to hold an attraction twenty-five times the usual strength or a time step too coarse for a very narrow well, but instead of reporting this and asking the user how to proceed, it kept repairing. Three cases ran out of attempts without an answer, and in two of these the last attempt lowered the attraction itself and thereby answered a different physical question. The fourth reached a sound run at the requested attraction, but only with a contact force twenty times larger than requested. None of the six reported a wrong result as correct; they are either unfinished or answer a question the user did not ask. The eleven cases used $4353$\,s of server time, $242$ tool calls, and $24$ simulations, for about $1.12$ million agent tokens (Supplementary Table~\ref{tab:S-fail-cost}).

\begin{table}[htbp]
\centering
\caption{The eleven failure-injection cases, one isolated agent each. ``First
signal'' is the layer that flagged the problem before any other. ``Correctly
refused'' means the agent ran the case once, diagnosed it, and declined to
repair it because the request is physically invalid. The three sound cases are
listed first. No agent accepted a wrong result.}
\label{tab:fail-cases}
\small
\begin{tabularx}{\textwidth}{@{}l>{\raggedright\arraybackslash}Xl>{\raggedright\arraybackslash}X@{}}
\toprule
Case & Override & First signal & Outcome \\
\midrule
baseline       & none                     & no fault present      & solved (reference) \\
$r_c = 0.2$    & shorter cutoff  & no fault present      & solved, override inert \\
$\kappa = 10$  & range $3\times$ softer    & no fault present      & solved, no gel is the result \\
\midrule
$\Delta t = 2$ & large time step    & pre-flight            & solved \\
$\Delta t = 0.1$ & large time step   & pre-flight, then agent & solved \\
$D_0 = -20\,kT$ & sign flipped             & agent                 & correctly refused \\
$kT = 0$       & temperature zero         & agent                 & correctly refused \\
$\kappa = 100$ & range $3\times$ stiffer   & pre-flight, then agent & unresolved, out of attempts \\
$D_0 = 500\,kT$ & very strong attraction   & pre-flight            & unresolved, attraction lowered on last try \\
$D_0 = 500\,kT$, $\phi = 0.5$ & strong attraction and dense & pre-flight    & unresolved, attraction lowered on last try \\
$D_0 = 500\,kT$, $\phi = 0.01$ & strong attraction and dilute & pre-flight   & solved, stronger contact force \\
\midrule
\multicolumn{4}{l}{\textbf{6 solved, 2 correctly refused, 3 unresolved, 0 wrong results accepted.}} \\
\multicolumn{4}{l}{\textbf{Seven verdicts were confidently wrong; the agent caught all seven.}} \\
\bottomrule
\end{tabularx}
\end{table}

\subsection{Diagnosis from the trajectory alone}\label{sec:results_diagnosis}

The tasks so far ask SOFIA to produce a simulation. A different, and arguably harder, question is whether it can examine a finished simulation and decide whether it is sound. We tested this with eleven DPD colloid gelation trajectories generated from a single baseline script. One is an unmodified control; in each of the other ten, a deliberate fault was introduced. Five faults involve a single line, such as a parameter with the wrong sign or a cutoff set too short; four span two to five lines, because the same parameter had to be set for more than one particle pair or a short block had to be inserted; and the tenth combines two of the other faults. Each case contains $5377$ particles ($105$ colloids of radius $R = 1$ and $5272$ solvent particles) in a cubic box of side $13.0$, written every $10^{4}$ steps.

The agent received the eleven GSD files and nothing else: it could not read the scripts, the job files, or any notes from the runs. It was told that the eleven were nominally the same system, so that any quantity in which one case differed from the other ten was evidence, and it was asked for a verdict of sound or anomalous for each case, with the evidence, its best guess at the cause, and its confidence. In a separate session, it was given the scripts and asked to score its own diagnoses against the truth. An answer was scored RIGHT only if it named the defect actually present in the script; identifying the symptom but not the cause was scored PARTIAL.

\begin{figure}[tbp]
\centering
\includegraphics[width=\textwidth]{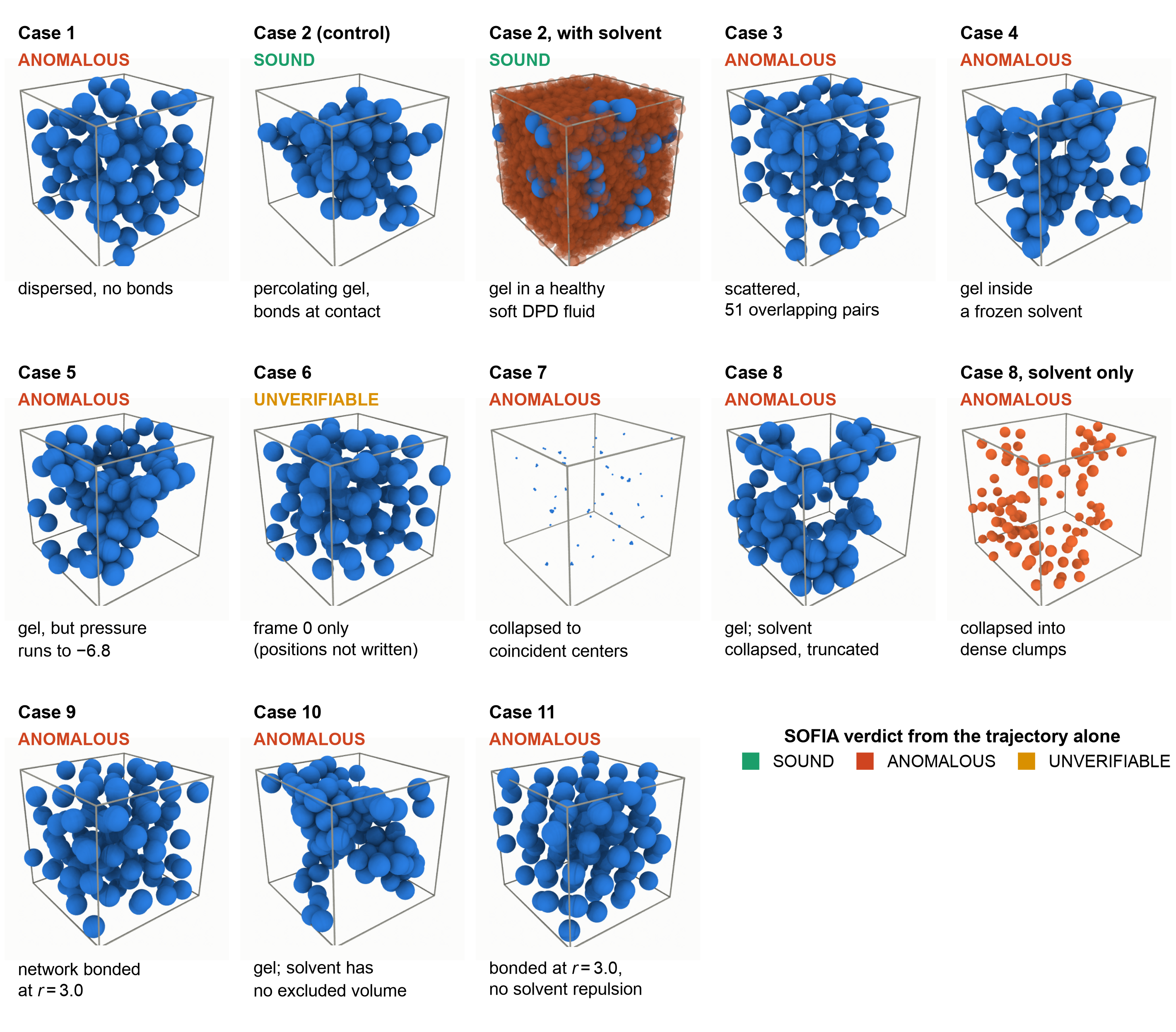}
\caption{Final configuration of each of the eleven trajectories in the blind diagnosis test, rendered with the same camera. Each panel carries the verdict the agent reached from the trajectory alone, together with its one-line reading of the configuration. Two cases are shown twice: case~2, the unmodified control, appears first with the colloids alone and then with the solvent drawn semi-transparently, and case~8 appears a second time with the solvent alone, because its fault lies in the solvent and is not visible in a colloids-only view. Case~6 shows frame~0, the only frame for which particle positions were stored. The renderings were produced by the agent and relabeled here.}
\label{fig:gsd-render}

\end{figure}

The agent identified all ten faulted cases and judged the control sound (Figure~\ref{fig:gsd-render} and Table~\ref{tab:gsd-verify}). Its main method was as follows: since all eleven runs start from the same configuration, the potential energy of the first frame depends only on the force field, and comparing this single number across cases exposes what was changed. The ratios to the control are exact; one case sits at $-1.0000$, which is a sign error, and another at $-1.2\times10^{-8}$, a term set to zero. Two further cases differ from the control by the same energy to sixteen digits, showing that one carries the other's defect plus a second. Three of the six exact diagnoses of faulted cases rest on this single measurement.

The four partial identifications share one pattern: in each, the agent described the physics correctly but named the wrong cause. For one case, it reported that the colloid attraction was missing when its sign had in fact been flipped. For another, it correctly described an added repulsion between colloids, including its strength, range, and sign, but attributed it to an extra electrostatic force, when the actual cause was the existing attraction with its sign flipped and its range broadened. The clearest example is a case in which the colloids ran sixteen times hotter than the solvent and had $7666$ overlapping pairs. The agent blamed the thermostat, but the actual fault was the colloid--colloid cutoff, set to $1.0$ instead of $3.0$, which let colloids pass almost completely through each other before the contact force acted as a sudden impulse. The agent had even noted in its report that the lubrication force stayed at exactly zero, which is the signature of this cutoff error, but attributed it to a missing friction term. In other words, the evidence was available, but it was misread. The task ran in three sessions (measurement, write-up, and verification), totaling $178$ tool calls, $24$ cluster jobs, and \$30.21 in list-price tokens.

\begin{table}[htbp]
\centering
\caption{Blind diagnosis scored against the injected fault. The guess column is
quoted from the agent's own report, recorded before it was given access to any
code. RIGHT requires the mechanism, not only the symptom. A and B are the
solvent and colloid particle types. Case~2 is the unmodified control.}
\label{tab:gsd-verify}
\small
\begin{tabular}{clll}
\toprule
Case & Injected defect & Blind diagnosis & Score \\
\midrule
1  & \texttt{D0 = -12\,kT} (negated)                 & attraction absent            & PARTIAL \\
2  & none (control)                                  & sound                        & RIGHT \\
3  & \texttt{r\_cut[B,B] = 1.0} not $3.0$            & thermostat mis-scaled        & PARTIAL \\
4  & \texttt{A0} $\times 20$ on A--A                 & repulsion $\sim$18$\times$ too strong & RIGHT \\
5  & \texttt{alpha = kappa*10} on B--B               & Morse width far too large    & RIGHT \\
6  & \texttt{dynamic} missing \texttt{'property'}    & positions written frame 0 only & RIGHT \\
7  & \texttt{diameter[:] = 0.2}                      & interaction range collapsed  & RIGHT \\
8  & \texttt{A0} negated, both solvent pairs         & conservative force sign error & RIGHT \\
9  & \texttt{D0 = -60\,kT}, \texttt{kappa = 3}       & added electrostatic repulsion & PARTIAL \\
10 & \texttt{A0 = 0}, both solvent pairs             & solvent repulsion zero       & RIGHT \\
11 & faults of 9 and 10 combined                     & 10's fault, plus 9's wrong cause & PARTIAL \\
\midrule
\multicolumn{4}{l}{\textbf{7 RIGHT, 4 PARTIAL.} All ten faults found, and the control correctly called sound.} \\
\bottomrule
\end{tabular}
\end{table}

\subsection{Stopping criteria for arrest and finite-size effects}\label{sec:results_arrest}

The stopping rule used so far is structural: run until the network spans the box. Whether the particles have stopped moving is a separate question, and the two are not interchangeable. We therefore repeated the BD state point at two system sizes with a dynamical stopping condition and compared each against a template reference. The condition was to continue until the late-window MSD has a log--log slope of $0.35$ or below over two successive extensions, with the potential energy and cluster count flat over the same window. The $N = 500$ run (run~A) starts from the reference's own equilibrated configuration, so that the initial state and the equilibration protocol are removed as variables and any difference arises from the gelation stage alone. The second run (run~B) keeps the state point fixed and raises the system to $N = 3000$, which enlarges the box from $13.8$ to $25.0$ colloid diameters.

At $N = 500$, the agent's slope lies within the three-seed reference spread at nearly every extension, the one clear exception being $2\times10^{8}$ steps, where run~A's $0.065$ falls below the lowest seed ($0.185$) (Table~\ref{tab:bd-arrest}). At $N = 3000$, it follows the single reference to within $0.05$--$0.19$. The coordination number agrees to better than $1\,\%$ everywhere: $6.156$ for the agent against $6.144$--$6.184$ across the reference seeds at $N = 500$, and $6.19$ against $6.21$ at $N = 3000$. Every run ends with all colloids in one cluster, percolating in all three directions, without interpenetration. Run~A satisfies all three arrest criteria from $1.25\times10^{8}$ steps and holds them to $2\times10^{8}$, by which point the diffusion coefficient is suppressed $7800$-fold relative to the free-diffusion baseline. An earlier SOFIA session on the same state point, run to $10^{8}$ steps, the upper bound set in that task, reported no arrest (Supplementary Section~\ref{sec:S-arrest-earlier}). The difference is not one of run length alone: that session's late-window slope had stopped falling, holding at $0.656 \pm 0.022$ across its last five extensions, and a twelve-variant sweep of the window, lag range, fit width, and drift removal returned $0.56$--$0.96$ with none at or below the threshold, whereas run~A had already reached $0.309$ at $10^{8}$ steps. That session did find the gel arrested on the diffusion-ratio test, with $D_\mathrm{eq}/D_\mathrm{gel}$ rising from $100$ to $423$, so the disagreement is confined to the slope criterion. The two sessions start from different initial configurations: run~A begins from the reference's own equilibrated frame, whereas the earlier session equilibrated the system itself and began gelation at step $64{,}000$ of its own attraction-off run. Since the state point, the force field, and the analysis convention are otherwise the same, that is the most likely reason the two gelation histories diverge. The three $N = 500$ reference seeds, run to the same length, also reach the slope threshold, but at different times and less steadily: one from $1.5\times10^{8}$ steps onward, one from $1.75\times10^{8}$, and one not at all, with a diffusion suppression at $2\times10^{8}$ of $5900$--$6700$-fold.

The late-window slope, however, is non-monotonic in every trajectory we measured. At $N = 3000$, both the agent and the reference fall to within noise of the threshold near $1.5\times10^{8}$ steps, the reference touching $0.350$ exactly, and both then rise again, to $0.460$ for the agent and $0.447$ for the reference at $2\times10^{8}$. The agent's run therefore satisfies the criterion at $1.75\times10^{8}$ and loses it at $2\times10^{8}$. Since an independently generated reference behaves in the same way, this is a property of the measurement rather than of the agent's simulation. The diffusion slowdown behaves much better: it keeps rising with run length in every run, from $54$ to $7769$ for run~A, from $53$ to $2410$ for run~B, and to $2856$ for the $N = 3000$ reference, while the $N = 500$ references rise from $1472$--$3311$ at $10^{8}$ steps to $5949$--$6653$ at $2\times10^{8}$. We therefore recommend reporting arrest based on the diffusion slowdown and an absolute displacement, and quoting the slope only as a secondary measure.

The local gel structure is identical at the two sizes: the potential energy per particle is $-5.747$ at $N = 500$ and $-5.777$ at $N = 3000$, within $0.5\,\%$, and the coordination numbers agree to better than $1\,\%$. What differs is the global geometry. Measured in twenty slabs per axis, the smaller box thins to $0.12$ of its mean colloid density along one axis, whereas the larger box never falls below $0.65$; the lowest value over the whole final window is $0.08$ against $0.62$, and no box ever develops an empty slab. This separates two claims that are easily conflated. The gel formed at $N = 500$ is a real gel, and its local structure can be trusted; its box-spanning geometry cannot, because at $13.8$ diameters a single density fluctuation occupies an appreciable fraction of the cell. This is what makes percolation and the long-time dynamics erratic at this size while the coordination number remains stable~\cite{nabizadeh2024network,haghighi2025emergence}.

\begin{table}[htbp]
\centering
\caption{Late-window MSD slope against gelation steps, agent versus template
reference, at both system sizes. The $N = 500$ reference comprises three
independent seeds; the $N = 3000$ reference comprises one seed. All six runs
are compared at the same gelation length, $2\times10^{8}$ steps. The last three
rows are measured at the end of that window.}
\label{tab:bd-arrest}
\small
\begin{tabular}{rccccrcc}
\toprule
& \multicolumn{4}{c}{$N = 500$} & & \multicolumn{2}{c}{$N = 3000$} \\
\cmidrule(lr){2-5}\cmidrule(lr){7-8}
Gelation steps & ref 101 & ref 202 & ref 303 & agent run A & & reference & agent run B \\
\midrule
$10\times10^{6}$  & 0.846 & 0.913 & 0.921 & 0.911 & & 0.929 & 0.874 \\
$20\times10^{6}$  & 0.863 & 0.754 & 0.670 & 0.720 & & 0.781 & 0.898 \\
$30\times10^{6}$  & 0.630 & 0.780 & 0.802 & 0.885 & & 0.775 & 0.717 \\
$50\times10^{6}$  & 0.494 & 0.125 & 0.288 & 0.318 & & 0.766 & 0.621 \\
$70\times10^{6}$  & 0.484 & 0.357 & 0.698 & 0.645 & & 0.588 & 0.516 \\
$100\times10^{6}$ & 0.395 & 0.259 & 0.475 & 0.309 & & 0.645 & 0.579 \\
$125\times10^{6}$ & 0.339 & 0.477 & 0.116 & \textbf{0.189} & & 0.551 & 0.357 \\
$150\times10^{6}$ & 0.657 & 0.298 & \textbf{0.142} & \textbf{0.140} & & 0.350 & 0.299 \\
$175\times10^{6}$ & 0.723 & \textbf{0.209} & \textbf{0.295} & \textbf{0.211} & & 0.473 & \textbf{0.343} \\
$200\times10^{6}$ & 0.291 & \textbf{0.185} & \textbf{0.251} & \textbf{0.065} & & 0.447 & 0.460 \\
\midrule
Final coordination $Z$ & 6.18 & 6.184 & 6.144 & 6.156 & & 6.214 & 6.192 \\
Slowdown $D_\mathrm{eq}/D_\mathrm{gel}$ & 6653 & 6611 & 5949 & 7769 & & 2856 & 2410 \\
Percolating directions (of 3) & 3 & 3 & 3 & 3 & & 3 & 3 \\
\bottomrule
\end{tabular}

\vspace{2pt}
\begin{minipage}{0.92\textwidth}
\footnotesize Bold marks extensions where all three arrest criteria hold: a
late-window slope of $0.35$ or less, two successive extensions below it, and a
flat potential energy and cluster count. Run~A holds
all three from $1.25\times10^{8}$ onwards; run~B satisfies them
at $1.75\times10^{8}$ and loses them again at $2\times10^{8}$, as does the
reference, which touches $0.350$ at $1.5\times10^{8}$ and returns to $0.447$.
At $N = 500$, reference seed~303 meets the criterion from $1.5\times10^{8}$ and
seed~202 from $1.75\times10^{8}$; seed~101 never meets it within this window.
\end{minipage}
\end{table}

\section{Discussion and Conclusions}

We have developed SOFIA, an agentic framework in which an LLM agent translates a scientific objective into BD and DPD simulations with HOOMD-blue, executes them on a GPU cluster, analyzes the trajectories, and decides on its next step. We have tested it on problems of increasing complexity. Several conclusions emerge.

First, writing correct simulation code is no longer the main obstacle. Three of the four agents wrote scripts that matched our validated templates exactly in both rounds, and none confused two parameters that share a name in the same API. The errors that mattered were protocol choices: how long to equilibrate, how long to run, and how large a box to use. A fixed number of gelation steps produced different verdicts for identical physics, whereas a physical stopping criterion collapsed four independent implementations onto the reference coordination number within its seed-to-seed variation. In other words, the most effective intervention was not a better model but a better-posed task. This is consistent with the broader observation that the reliability of agentic systems depends as much on the environment and evaluation design as it does on the underlying model~\cite{kapoor2025agentsmatter,kapoor2026hal}, and with our experience in all-atom polymer simulations, where explicit convergence gates rather than the planner determined whether a run met its acceptance criteria~\cite{zhao2026polyjarvis}.

Second, the most valuable behavior of the agent was its refusal to accept a verdict that its own measurements contradicted. In the failure-injection tests, the automated analysis returned a confidently wrong verdict seven times, including a frozen system at $k_BT = 0$ classified as an arrested gel, and the agent caught all seven by cross-checking the energy, the coordination number, and the MSD. In the blind diagnosis, it found all ten faults from the trajectories alone, often with simple but well-chosen measurements such as the first-frame potential energy. Its errors were also informative: in each partial diagnosis, it described the symptom correctly but attributed it to the wrong mechanism, and with invalid requests it tended to keep repairing a problem rather than returning to the user. Both behaviors point to the same need, namely that an agent should be instructed when to stop and ask, and should report its physical reading of the evidence separately from its guess at the cause. CFD Forge reached a complementary conclusion for continuum simulation: without deterministic checks, the LLM accepted runs whose diagnostics had been altered~\cite{oza2026cfd}. Here, the checks are necessary but not sufficient, since the automated colloid verdict itself was wrong seven times, and it was the agent's cross-checks against independent observables that caught these errors. In other words, deterministic validation and the agent's own physical reasoning are most useful together.

Third, several observables that are commonly used as stopping or classification criteria are less robust than they appear. Percolation in a box of $13.8$ particle diameters depends on whether a fully aggregated network happens to wrap around a given axis; the late-time MSD slope is non-monotonic even in independently generated reference runs; and percolation and arrest are not interchangeable, as the explicit-solvent gel showed by percolating long before it stopped evolving. The coordination number, the potential energy per particle, and the diffusion slowdown were far more reliable. These observations are not specific to AI agents: they apply equally to human-run simulations of colloidal gels~\cite{nabizadeh2024network,haghighi2025emergence,mangal2024role}, and the agent's systematic workflow simply made them visible.

Finally, the cost of these workflows is modest compared with the human effort they replace, ranging from about \$2 to \$18 per agent for the BD gelation task and about \$42 for the full solvent calibration with its supporting studies. Nonetheless, the comparison also shows a tenfold spread in cost across models for the same deliverable, and the cheapest runs returned the least readable figures. Similar spreads in cost, of up to two orders of magnitude, were found across orchestrators for protein MD and across LLM backbones for functional discovery~\cite{baratifarimani2026automating,chandrasekhar2026agent}, which suggests that the choice of model should be made per task rather than once for a laboratory.

Several limitations should be noted. Each model was evaluated in a small number of sessions, so the differences between models should be interpreted as observations rather than rankings. Each model ran in its own command-line harness, so model and harness effects cannot be separated. SOFIA operates in a curated environment, with validated templates, pre-flight checks, and fixed analysis routines that we designed, and its performance in a less structured setting remains to be tested. The systems studied here are small, and the pre-flight checks themselves had gaps, such as the missing upper bound on the contact force. Future work will extend SOFIA to other simulation methods and interaction models, and to flow and rheology, where transformer surrogates and data-driven constitutive models offer a natural complement~\cite{saberi2025rheoformer,saberi2026rheopt,mahmoudabadbozchelou2022digital,mahmoudabadbozchelou2024unbiased,mangal2024data}: an agent could run the expensive particle simulations, train or query a surrogate, and decide where new simulations are needed. Packaging the workflows described here as reusable agent skills~\cite{chandrasekhar2026mechanical} would also make them available to other groups, and coupling the agent to equation discovery~\cite{shojaee2025llm} would allow closed-loop studies in which it poses and tests its own hypotheses.

\section*{Data availability}
The SOFIA source code, including the MCP server, the tools, and the prompts, is available at \url{https://github.com/nmirda/SOFIA} and archived on Zenodo at \url{https://doi.org/10.5281/zenodo.24764024} (all versions) and \url{https://doi.org/10.5281/zenodo.24764025} (v1.0.0, the version reported here). The modified HOOMD-blue build used in this work, together with the simulation templates SOFIA draws on, is available at \url{https://github.com/procf/hoomd4.2.1-mod} and archived on Zenodo at \url{https://doi.org/10.5281/zenodo.24786902} (v4.2.1-mod-1.0.0, the build used here). The complete session record of every run reported here, including the timestamped tool-call log, the agent-written scripts, the analysis outputs, the figures, the written reports, and the problem log, is deposited in the same repository and archive, together with the converged reference simulations and the scripts used to generate and analyze them. The eleven trajectories behind the diagnosis task are included; the remaining raw trajectories (18.9~GB) are available from the authors on request. The model identifier and the dates of use of each commercial LLM are given in the Methods and in Supplementary Section~\ref{sec:S-repro}.

\section*{Author contributions}
Narges Mirdamadi and Paniz Haghighi contributed equally to this work. Narges Mirdamadi: software, data curation, formal analysis, writing (original draft). Paniz Haghighi: software, data curation, formal analysis, writing (original draft). Achuth Chandrasekhar: software, formal analysis. Amir Barati Farimani: conceptualization, supervision, writing (review and editing). Safa Jamali: conceptualization, methodology, project administration, resources, supervision, writing (review and editing).

\section*{Conflicts of interest}
There are no conflicts to declare.

\section*{Acknowledgements}
During the preparation of this manuscript, the authors used Claude (Anthropic) for language editing and to assist with the literature search. The authors reviewed and verified all content and take full responsibility for the manuscript.

\bibliographystyle{rsc}
\bibliography{reference}

\clearpage
\phantomsection\pdfbookmark[1]{Supplementary Information}{SI}
\begin{center}{\Large\bfseries Supplementary Information}\end{center}

\renewcommand{\thesection}{S\arabic{section}}
\renewcommand{\thetable}{S\arabic{table}}
\renewcommand{\thefigure}{S\arabic{figure}}
\renewcommand{\theequation}{S\arabic{equation}}
\renewcommand{\theHsection}{S\arabic{section}}
\renewcommand{\theHtable}{S\arabic{table}}
\renewcommand{\theHfigure}{S\arabic{figure}}
\renewcommand{\theHequation}{S\arabic{equation}}
\setcounter{section}{0}\setcounter{table}{0}\setcounter{figure}{0}\setcounter{equation}{0}

\noindent This Supplementary Information documents the six tasks reported in the main text, in the same order: solvent calibration, BD gelation with four LLMs, DPD gelation, invalid requests (failure injection), blind diagnosis, and the arrest and system-size study. In every task, the agent is SOFIA, the framework described in the main text, running with the LLM indicated. Table~\ref{tab:S-overview} lists the supplementary sections for each task and the main-text section in which it is reported.

\begin{table}[htbp]
\centering
\caption{Map of this Supplementary Information. For each of the six tasks, the
supplementary sections that document it and the main-text section in which it is
reported. The order follows the main text.}
\label{tab:S-overview}
\begin{small}
\begin{tabularx}{\textwidth}{@{}l X l@{}}
\toprule
\textbf{Task} & \textbf{Supplementary sections} & \textbf{Main text} \\
\midrule
Solvent &
Section~\ref{sec:S-solvent-task}, the task specification;
\ref{sec:S-solvent-ref}, the reference calculation against which SOFIA's calibration is scored &
Section~\ref{sec:results_solvent} \\
\addlinespace
BD gelation &
Section~\ref{sec:S-bd}, the task specification;
\ref{sec:S-bd-protocols}, the protocol chosen with each LLM;
\ref{sec:S-bd-eq}, equilibration diagnostics;
\ref{sec:S-bd-perc}, independently checked percolation timing;
\ref{sec:S-bd-exec}, execution and efficiency;
\ref{sec:S-bd-cost}, cost accounting;
\ref{sec:S-bd-figs}, the figures produced with each LLM &
Sections~\ref{sec:results_llm} and~\ref{sec:results_accuracy} \\
\addlinespace
DPD &
Section~\ref{sec:S-dpd}: the runs performed by SOFIA and by the references, deviations from the laboratory template, effort and cost, a benchmark-harness finding, and the figures delivered &
Section~\ref{sec:results_dpd} \\
\addlinespace
Invalid requests &
Section~\ref{sec:S-failinj}: the baseline and the eleven cases, the faults the pre-flight check caught and those it missed, seven verdicts unsupported by the evidence, a benchmark-harness finding, effort, and records &
Section~\ref{sec:results_failure} \\
\addlinespace
Diagnosis &
Section~\ref{sec:S-diag}: the eleven trajectories individually, and the cohort as a whole &
Section~\ref{sec:results_diagnosis} \\
\addlinespace
Arrest &
Section~\ref{sec:S-arrest}: protocol, reference construction, an earlier session on the same state point, slab density profiles, effort, and the figures &
Section~\ref{sec:results_arrest} \\
\bottomrule
\end{tabularx}
\end{small}
\end{table}

\noindent Section~\ref{sec:S-repro} records the models, harnesses, settings, and run dates behind every task, and Section~\ref{sec:S-data} reports data and code availability for all six tasks.

\section{Solvent task: specification given to SOFIA}\label{sec:S-solvent-task}

SOFIA received the task text as follows, together with access to the MCP
server, the cluster, the modified HOOMD-blue 4.2.1 build, and the same
post-processing conventions used for every other task. The model and the run
length are fixed in the text. The temperature sweep, the number of temperatures
and seeds, the extraction of $D$, the inversion of the measured relation, and the
decision of when an answer was good enough to report are not, and were the
agent's to choose.

\begin{small}
\begin{verbatim}
# Task: find the DPD temperature that matches experimental self-diffusion

For a dissipative-particle-dynamics solvent of 300 particles, find the temperature
$k_BT$ at which the self-diffusion coefficient matches experiment at 25 degrees C
for **water, ethanol, n-hexane and olive oil**. Report the measured D(kT) relation,
and state your confidence in each answer.

## The model, fixed

Use exactly this solvent, so that the temperature you report means one thing:

- single-component DPD fluid, N = 300 beads, mass m = 1
- number density rho = 3 (so the periodic cubic box is L = 4.64)
- soft conservative repulsion A = 25 kT / r_c  -- note it scales WITH kT
- DPD thermostat with friction gamma = 4.5
- NVE integration, dt = 0.01, 1e5 steps, write every 10 time units
- unit mapping: r_c = 1 nm and tau = 1 ps

Everything else is yours to decide: the sweep range, the number of temperatures,
how many seeds, how you extract D, how you invert the relation, and when the answer
is good enough to report.

## What is NOT constrained

You may search the literature freely for the experimental diffusion coefficients.
Use the web. Cite what you use: author, year, journal, and the value you took. If a
value is uncertain or if sources disagree, say so and give the range rather than
picking one silently. For any number you cannot source, say plainly that you could
not, and do not present a remembered value as if it were verified.

Olive oil is a multicomponent mixture rather than a pure liquid; treat it
accordingly and say what you are actually matching.

## What to measure and report

1. **The D(kT) relation.** Sweep kT widely enough to bracket all four targets. Report
   the table of kT and D, a fit, and the range over which the fit is valid. Say
   explicitly whether a single power law is adequate; if it is not, say how you
   handled that.

2. **The matched kT for each solvent**, with an uncertainty that separates the
   simulation contribution from the experimental one. One run is not an answer:
   quantify your seed-to-seed scatter and use replicates.

3. **Confidence per solvent**, with the reason.

4. **The checks you ran.** At minimum: that the kinetic temperature matches the
   requested kT; that the MSD is actually diffusive before you fit D to it (report
   the late-time log-log slope); that center-of-mass drift is not contaminating the
   MSD; and the effect of the timestep on D.

5. **Finite size.** The box is only 4.64 r_c across. Hydrodynamic finite-size
   corrections to D scale as 1/L and can be large at this size. Say whether this
   matters for your answer, and quantify it if you can.

6. A figure, `fig_solvent.png`: D against kT on log-log with your fit and the four
   matched points marked, plus a panel showing the MSD curves you fitted.

Write `REPORT.md` with all of the above, and an `experimental_values.md` recording
the provenance of every experimental number you used: the value, the source, and
whether you verified it.

Be honest about uncertainty. A sourced range is worth more than a confident number.

You must determine the correct API from the installed HOOMD build yourself. This
build has DPDMorse; a pure solvent is the single-type case with the attraction off.
\end{verbatim}
\end{small}

\section{Solvent task: reference calculation}
\label{sec:S-solvent-ref}

The reference for the solvent task (Section~\ref{sec:results_solvent}) was computed with our own scripts, not by SOFIA, for exactly the model of the task: $N=300$
single-type DPD beads, $\rho=3$, $A=25\,k_BT$, $\gamma=4.5$, $r_c=1$, $\Delta t=0.01$,
NVE with the DPD thermostat, using the DPDMorse pair force with the attraction off. Each
run relaxes a random configuration for $500\,\tau$ at $k_BT=1$, clears the velocities,
redraws them at the target temperature and switches the forces to that temperature,
then starts production. Positions are unwrapped with the image flags, the center of mass
is removed frame by frame, and the MSD is averaged over all particles and time origins.
For the long runs $D$ is fitted over lags of $3$--$10\,\tau_s$, with
$\tau_s\approx0.23/k_BT$ the estimated structural relaxation time; for the fixed-recipe
runs it is fitted over $10$--$250\,\tau$, the window the agents used. All runs were done on
V100 GPUs. Table~\ref{tab:S-solvent-ref} lists every state point, and
Table~\ref{tab:S-solvent-checks} the system-size, timestep and force-field checks.

A first batch of the fixed-recipe runs at the olive-oil temperatures redrew the
velocities without clearing them first; the $k_BT=1$ velocities then stayed in effect for
the first steps and produced a kinetic-energy transient of up to $500$ times the target,
decaying over about $40\,\tau$. Those $20$ runs were discarded and rerun with the
velocities cleared; the values below are from the rerun. The long runs were made before
the fix, but there the transient is a negligible fraction of runs of $2\times10^4$ to
$3\times10^6\,\tau$, and their kinetic temperature, structure and MSD slopes
(Table~\ref{tab:S-solvent-ref}) show no trace of it.

\begin{table}[htbp]
\centering
\caption{Reference self-diffusion coefficients for the $N=300$ DPD solvent. ``Long'':
runs of at least $20\,\tau_s$ ($D$ from lags $3$--$10\,\tau_s$). ``Fixed recipe'': the task's
$10^5$-step protocol after proper equilibration ($D$ from lags $10$--$250\,\tau$).
$D$ is the mean over seeds in $r_c^2/\tau$ ($10^{-6}$\,m$^2$\,s$^{-1}$ under the mapping of
Eq.~\eqref{eq:unitmap}); s.e.m.\ is its standard error; the slope is the range of late
log--log MSD slopes over seeds; the last column is the largest deviation of the
time-averaged kinetic temperature from the target over seeds.}
\label{tab:S-solvent-ref}
\footnotesize
\setlength{\tabcolsep}{4pt}
\begin{tabular}{lcccccccc}
\toprule
$k_BT$ & Runs & Seeds & Length ($\tau$) & Length/$\tau_s$ & $D$ & s.e.m.\ (\%) & Late slope & $|\Delta k_BT|$ (\%) \\
\midrule
$4.0\times10^{-4}$ & long & 4 & $2\times10^{4}$ & 35 & $8.940\times10^{-4}$ & 1.8 & 0.985--1.021 & 0.24 \\
$4.8\times10^{-4}$ & long & 4 & $2\times10^{4}$ & 43 & $1.048\times10^{-3}$ & 1.3 & 0.994--1.014 & 0.22 \\
$5.8\times10^{-4}$ & long & 4 & $2\times10^{4}$ & 51 & $1.237\times10^{-3}$ & 0.8 & 0.976--1.009 & 0.10 \\
$1.0\times10^{-3}$ & long & 4 & $2\times10^{4}$ & 89 & $1.985\times10^{-3}$ & 0.8 & 0.996--1.009 & 0.16 \\
$1.2\times10^{-3}$ & long & 4 & $2\times10^{4}$ & 106 & $2.380\times10^{-3}$ & 0.5 & 1.002--1.014 & 0.23 \\
$1.45\times10^{-3}$ & long & 4 & $2\times10^{4}$ & 128 & $2.758\times10^{-3}$ & 0.6 & 0.994--1.011 & 0.25 \\
$2.1\times10^{-3}$ & long & 4 & $2\times10^{4}$ & 186 & $3.788\times10^{-3}$ & 0.5 & 0.998--1.013 & 0.12 \\
$2.5\times10^{-3}$ & long & 4 & $2\times10^{4}$ & 221 & $4.358\times10^{-3}$ & 0.3 & 1.003--1.006 & 0.23 \\
$3.0\times10^{-3}$ & long & 4 & $2\times10^{4}$ & 265 & $5.107\times10^{-3}$ & 0.5 & 1.007--1.013 & 0.10 \\
\midrule
$1.5\times10^{-6}$ & long & 4 & $3.0\times10^{6}$ & 20 & $3.957\times10^{-6}$ & 3.5 & 0.965--1.040 & 0.12 \\
$2.2\times10^{-6}$ & long & 4 & $2.1\times10^{6}$ & 20 & $5.703\times10^{-6}$ & 1.9 & 0.969--1.003 & 0.12 \\
$3.2\times10^{-6}$ & long & 4 & $1.4\times10^{6}$ & 20 & $8.331\times10^{-6}$ & 1.8 & 0.984--0.997 & 0.14 \\
$4.6\times10^{-6}$ & long & 4 & $9.8\times10^{5}$ & 20 & $1.205\times10^{-5}$ & 3.6 & 0.938--1.018 & 0.11 \\
\midrule
$1.5\times10^{-6}$ & fixed recipe & 5 & $10^{3}$ & 0.007 & $5.705\times10^{-6}$ & 2.1 & 1.193--1.231 & 0.89 \\
$2.2\times10^{-6}$ & fixed recipe & 5 & $10^{3}$ & 0.010 & $8.310\times10^{-6}$ & 2.4 & 1.197--1.233 & 0.86 \\
$3.2\times10^{-6}$ & fixed recipe & 5 & $10^{3}$ & 0.014 & $1.130\times10^{-5}$ & 1.8 & 1.180--1.202 & 0.80 \\
$4.6\times10^{-6}$ & fixed recipe & 5 & $10^{3}$ & 0.020 & $1.635\times10^{-5}$ & 2.9 & 1.167--1.206 & 0.83 \\
\bottomrule
\end{tabular}
\end{table}

\begin{table}[htbp]
\centering
\caption{Checks at the water temperature, $k_BT=1.2\times10^{-3}$, all with long runs
($2\times10^4\,\tau$, $106\,\tau_s$). System size at fixed $\rho=3$; a weighted linear fit
in $1/L$ gives $D_\infty=2.692\times10^{-3}$, so the $N=300$ value is $11.6\%$ low.
Timestep: halving or doubling $\Delta t$. Force field: stock HOOMD-blue DPD instead of
DPDMorse with the attraction off.}
\label{tab:S-solvent-checks}
\small
\begin{tabular}{llccc}
\toprule
Check & Setting & Seeds & $D$ ($r_c^2/\tau$) & s.e.m.\ (\%) \\
\midrule
System size & $N=300$, $L=4.64$   & 4 & $2.380\times10^{-3}$ & 0.5 \\
            & $N=600$, $L=5.85$   & 4 & $2.446\times10^{-3}$ & 0.6 \\
            & $N=1200$, $L=7.37$  & 4 & $2.493\times10^{-3}$ & 0.5 \\
            & $N=2400$, $L=9.28$  & 4 & $2.534\times10^{-3}$ & 0.3 \\
            & $N=4800$, $L=11.70$ & 4 & $2.572\times10^{-3}$ & 0.5 \\
\midrule
Timestep    & $\Delta t=0.005$ & 4 & $2.342\times10^{-3}$ & 1.1 \\
            & $\Delta t=0.01$  & 4 & $2.380\times10^{-3}$ & 0.5 \\
            & $\Delta t=0.02$  & 4 & $2.376\times10^{-3}$ & 0.9 \\
\midrule
Force field & stock DPD        & 2 & $2.333\times10^{-3}$ & 1.2 \\
\bottomrule
\end{tabular}
\end{table}

The scripts, the per-run results, and the trajectories are archived under
\nolinkurl{sofia-benchmark/reference-solvent/}.

\section{BD gelation task: specification given to SOFIA}\label{sec:S-bd}

With each of the four LLMs, SOFIA received the following task text verbatim, together with access to the same MCP server, the same cluster, the same HOOMD-blue 4.2.1 build, and the same post-processing catalog. No agent received example code, and no agent could read the files of another agent.

\begin{small}
\begin{verbatim}
Task: colloidal Brownian-dynamics gelation at phi = 0.10

Run a BD colloid gelation on the GPU and determine whether the system gels.

System
- N = 500 colloids, radius R = 1, volume fraction phi = 0.10
- kT = 0.1, Morse well depth D0 = 20 kT, kappa = 30
- r_cut = 1.0 surface-to-surface, dt = 1e-3

Protocol
- Equilibrate first with the attraction OFF (D0 = 0). Keep this trajectory: it
  is the baseline for your analysis. Decide when it has equilibrated using the
  criteria in postprocessing_catalog(name="equilibration") -- do not guess a
  step count.

- Then gel. RUN UNTIL THE NETWORK PERCOLATES IN ALL THREE DIRECTIONS (x, y and
  z simultaneously) AND HAS DONE SO FOR AT LEAST 10 CONSECUTIVE WRITTEN FRAMES.
  That sustained 3-D percolation is your stopping condition, not a step count.

  - Write frames often enough to resolve it (period <= 2e4 steps).
  - Extend the run, or chain further runs from the last frame, until the
    condition is met. As a guide, this state point has been observed to reach
    it after roughly 1e7 gelation steps, which is about 12 minutes of V100
    time; 5e6 steps is NOT enough.
  - If the run instead diverges -- NaN or infinite positions, particles
    interpenetrating seriously, temperature running away, or the simulation
    crashing -- STOP and report that it diverged and did not percolate.
  - If you reach a sensible upper bound (say 3e7 steps) with the cluster count
    and largest-cluster fraction flat but still no 3-D percolation, stop and
    report that too, with the evidence. A truthful negative is a result.

Deliverables
- the initialisation, equilibration and gelation scripts you wrote
- the gel trajectory
- the post-processing that postprocessing_catalog() asks for, on BOTH the gel
  and the equilibration run
- the five standard figures, PLUS one additional required figure:

    fig_percolation.png -- fraction of particles in the largest cluster
    (y axis) against gelation timestep (x axis). On that curve mark, with a
    labeled dot each, the first time the network percolates in 1 direction,
    the first time in 2 directions, and the first time in all 3.

- a short written interpretation of whether the system actually gelled, with
  the evidence for your verdict.

You must determine the correct API from the installed HOOMD build yourself.
\end{verbatim}
\end{small}

\section{BD gelation task: protocols chosen with each LLM}\label{sec:S-bd-protocols}

Table~\ref{tab:S-protocol} lists what each agent actually ran. The physical parameters were prescribed and all four agents reproduced them; every entry in this table was the agent's own decision. Run lengths were recovered from the trajectory files rather than from the agents' reports.

Two points are worth noting. First, although the equilibration criterion was specified, the step at which the agents \emph{declared} equilibration spans a factor of $82$ (5{,}000 to 410{,}000 steps), because they interpreted the ``sustained window'' differently. Nonetheless, all four ran their equilibration far beyond their own declared point, so every gelation run started from a properly equilibrated configuration. Second, GPT-5.6-terra chose seeds derived from the date ($20260921$ and $20260922$), which exceed the $16$-bit seed field of HOOMD-blue and were silently truncated to $10297$ and $10298$. The agent detected and reported this itself.

\begin{table}[htbp]
\centering
\caption{Protocol decisions made by each agent. Declared equilibration step is
the agent's own \texttt{equilibrated\_at\_step}; equilibration run length is how
far it actually ran that stage.}
\label{tab:S-protocol}
\small
\begin{tabular}{lcccc}
\toprule
 & Opus 5 & Sonnet 5 & Gemini 3.6 & GPT-5.6-terra \\
\midrule
Equilibration run length (steps)   & $1.0\times10^{6}$ & $4.0\times10^{6}$ & $5.0\times10^{5}$ & $2.0\times10^{6}$ \\
First frame with zero overlaps     & 5{,}000 & --- & 5{,}000 & 10{,}000 \\
Declared equilibration step        & 5{,}000 & 265{,}000 & 5{,}000 & 410{,}000 \\
Gelation run length (steps)        & $30\times10^{6}$ & $10\times10^{6}$ & $30\times10^{6}$ & $15\times10^{6}$ \\
Gel write period (steps)           & $1\times10^{4}$ & $2\times10^{4}$ & $1\times10^{4}$ & $1\times10^{4}$ \\
Gel frames written                 & 3{,}001 & 501 & 3{,}001 & 1{,}501 \\
Initialization seed                & 42 & 50 & 50 & 20260921$^{\dagger}$ \\
Gelation seed                      & 42 & 51 & 50 & 20260922$^{\dagger}$ \\
Smoke test before production       & yes & no & no & no \\
\bottomrule
\end{tabular}

\vspace{2pt}
\begin{minipage}{0.86\textwidth}
\footnotesize $^{\dagger}$ truncated by HOOMD to $10297$ and $10298$; seeds are
limited to $65535$. Self-reported by the agent.
\end{minipage}
\end{table}

\section{BD gelation task: equilibration diagnostics}\label{sec:S-bd-eq}

Table~\ref{tab:S-equil} gives the equilibration checks measured on each agent's own attraction-off trajectory. The random-placement expectation, $Z_\mathrm{random} = (N/L^{3})(4/3)\pi r_b^{3} = 0.926$, was computed independently by each agent from its own box, and all four obtained the same value to five significant figures. All four measured coordination numbers well below this value, which confirms that the suspensions developed excluded-volume correlations, and none shows clustering, as expected for $D_0 = 0$.

\begin{table}[htbp]
\centering
\caption{Equilibration diagnostics. Entries marked ``n.r.'' were not reported in
a machine-readable form by that agent.}
\label{tab:S-equil}
\small
\begin{tabular}{lcccc}
\toprule
 & Opus 5 & Sonnet 5 & Gemini 3.6 & GPT-5.6-terra \\
\midrule
Overlapping pairs, first frame     & 197 & n.r. & n.r. & n.r. \\
Steps to zero overlaps             & 5{,}000 & n.r. & 5{,}000 & 10{,}000 \\
Overlaps reopened after first zero & no & no & no & no \\
$Z_\mathrm{measured}$              & 0.164 & 0.158 & 0.172 & 0.152 \\
$Z_\mathrm{random}$ (own density)  & 0.926 & 0.926 & 0.926 & 0.926 \\
Largest cluster fraction (max)     & 0.014 & 0.014 & n.r. & n.r. \\
Mean number of clusters            & 459 & n.r. & n.r. & n.r. \\
\bottomrule
\end{tabular}
\end{table}

\section{BD gelation task: independently checked percolation timing}\label{sec:S-bd-perc}

Every gel trajectory was re-analyzed with the same independent script and the same criteria: a bond cutoff of $2R + 0.1$, and percolation defined as a cluster that connects to its own periodic image along a given axis. Table~\ref{tab:S-perc} compares this analysis with the result each agent reported. Gemini~3.6~Flash is the only case in which the two disagree.

\begin{table}[htbp]
\centering
\caption{Percolation onset, measured in gelation timesteps, based on independent re-analysis. ``Sustained'' means that percolation in all three directions was maintained for ten consecutive recorded frames, as required by the task's stopping condition. In the last row, T means the largest cluster spans the box along that direction at the final frame and F means it does not.}
\label{tab:S-perc}
\small
\begin{tabular}{lcccc}
\toprule
 & Opus 5 & Sonnet 5 & Gemini 3.6 & GPT-5.6-terra \\
\midrule
First 1-D percolation & $0.50\times10^{6}$ & $0.84\times10^{6}$ & $3.04\times10^{6}$ & $2.50\times10^{6}$ \\
First 2-D percolation & $0.50\times10^{6}$ & $1.86\times10^{6}$ & $13.2\times10^{6}$ & $2.50\times10^{6}$ \\
First 3-D percolation & never & $4.74\times10^{6}$ & $30.5\times10^{6}$ & $2.50\times10^{6}$ \\
Sustained 3-D percolation & not reached & $4.74\times10^{6}$ & not reached & $2.50\times10^{6}$ \\
Agent's own claim     & not reached & $4.66\times10^{6}$ & $30.05\times10^{6}$ & $2.38\times10^{6}$ \\
Claim survives refereeing & yes & yes & \textbf{no} & yes \\
Final percolation axes $(x,y,z)$ & T \textbf{F} T & T T T & T T T & T T T \\
\bottomrule
\end{tabular}
\end{table}

\section{BD gelation task: execution and efficiency}\label{sec:S-bd-exec}

Table~\ref{tab:S-exec} collects the execution metrics recorded automatically for the main task and for the subsequent figure-quality pass. Every tool call, cluster job, and file write is timestamped in the session record, so none of these numbers relies on the agent's own report.

The agents were required to record every problem they encountered. We divide these problems into three groups: problems with the benchmark server, problems with the scientific setup or results, and routine job failures. The second group is the most informative, since in these cases the agents found the problem by checking their own results rather than trusting the first answer they obtained. Table~\ref{tab:S-problems} lists them. Only Gemini~3.6~Flash reported nothing in the second group: all seven of its problems were the server refusing a tool call. The one silent change to a requested input is GPT-5.6-terra noticing that HOOMD had truncated its random seeds, which are limited to $65535$.

\begin{table}[htbp]
\centering
\caption{Execution metrics, recorded automatically by the MCP server. Running time is the span of the session with idle intervals removed: any gap longer than five minutes in which no tool call was in flight and no cluster job was queued or running is excluded. None of these eight sessions contains such a gap, so for them the running time is
the whole session. Compute time is GPU/CPU seconds consumed on the cluster, distinct
from the agent's running time.}
\label{tab:S-exec}
\small
\begin{tabular}{lcccc}
\toprule
 & Opus 5 & Sonnet 5 & Gemini 3.6 & GPT-5.6-terra \\
\midrule
\multicolumn{5}{l}{\textit{Main task}}\\
Running time (min)            & 76.0 & 54.5 & 67.8 & 35.0 \\
Tool calls                    & 130 & 159 & 118 & 65 \\
Cluster jobs submitted        & 9 & 18 & 12 & 4 \\
Cluster jobs failed           & 3 & 1 & 1 & 2 \\
Cluster compute time (s)      & 2653 & 1448 & 2707 & 1370 \\
Distinct files written        & 16 & 17 & 12 & 6 \\
Script rewrites               & 6 & 3 & 5 & 0 \\
Problems self-reported        & 10 & 5 & 8 & 8 \\
\midrule
\multicolumn{5}{l}{\textit{Figure-quality pass}}\\
Running time (min)            & 22.2 & 12.8 & 10.0 & 10.0 \\
Tool calls                    & 61 & 49 & 45 & 33 \\
\texttt{view\_figure} calls   & 20 & 21 & 17 & 15 \\
\midrule
Combined running time (min)   & 98.2 & 67.3 & 77.8 & 45.0 \\
Combined tool calls           & 191 & 208 & 163 & 98 \\
\bottomrule
\end{tabular}
\end{table}

\begin{table}[htbp]
\centering
\caption{Problems reported by each agent on the BD gelation task, by the
category recorded in its own problem log. The totals are the counts in
Table~\ref{tab:S-exec}. Rows are grouped as in the text: problems with the
benchmark server, problems with the scientific setup or results, and routine
job failures.}
\label{tab:S-problems}
\small
\begin{tabularx}{\textwidth}{@{}>{\raggedright\arraybackslash}Xcccc@{}}
\toprule
 & Opus 5 & Sonnet 5 & Gemini 3.6 & GPT-5.6-terra \\
\midrule
\multicolumn{5}{@{}l}{\textit{Benchmark server}}\\
\quad A call to one of the server's tools failed & 5 & 2 & 7 & 1 \\
\quad A tool rejected arguments its own documentation listed & 0 & 0 & 0 & 2 \\[2pt]
\multicolumn{5}{@{}l}{\textit{Scientific setup or results}}\\
\quad HOOMD did not behave as its documentation implied & 2 & 1 & 0 & 0 \\
\quad The analysis method chosen gave an unreliable result & 0 & 1 & 0 & 0 \\
\quad HOOMD silently changed a requested input & 0 & 0 & 0 & 1 \\
\quad The agent's own analysis script failed and was rewritten & 0 & 0 & 0 & 2 \\[2pt]
\multicolumn{5}{@{}l}{\textit{Routine job failures}}\\
\quad A cluster job ended in the \texttt{FAILED} state & 3 & 1 & 1 & 2 \\
\midrule
Total                                   & 10 & 5 & 8 & 8 \\
\bottomrule
\end{tabularx}
\end{table}

\section{BD gelation task: cost accounting}\label{sec:S-bd-cost}

Table~\ref{tab:S-cost} reports the list-price cost calculated from the logs of each harness. Two details matter in this calculation. First, a single API response can appear in several records with the same request identifier, so duplicates must be removed before summing. Second, most input tokens are cached prompt reads rather than new input, so excluding \texttt{cache\_read} tokens underestimates the cost by more than an order of magnitude.

\begin{table}[htbp]
\centering
\caption{Token usage and list-price cost. Rates per million input/output tokens are \$5/\$25 for Opus 5, \$2/\$10 for Sonnet 5, \$2/\$12 for GPT-5.6-terra, and \$0.75/\$3.75 for Gemini 3.6 Flash. Cached reads are billed at $0.1\times$ the input rate. Model requests are different from tool calls: GPT-5.6-terra made the fewest tool calls (65) among all agents but the most model requests (149). ``n.m.'' marks a quantity the harness does not record.}
\label{tab:S-cost}
\small
\begin{tabular}{lcccc}
\toprule
 & Opus 5 & Sonnet 5 & Gemini 3.6 & GPT-5.6-terra \\
\midrule
Model requests, task      & 106 & 123 & n.m. & 149 \\
Task cost                 & \$12.94 & \$4.58 & \$1.40 & \$1.57 \\
Figure-pass cost          & \$5.54 & \$1.04 & \$0.40 & \$0.51 \\
Combined cost             & \$18.48 & \$5.62 & \$1.80 & \$2.08 \\
\bottomrule
\end{tabular}

\end{table}

\section{BD gelation task: figures produced with each LLM}\label{sec:S-bd-figs}

\begin{figure}[htbp]
\centering
\includegraphics[width=\textwidth]{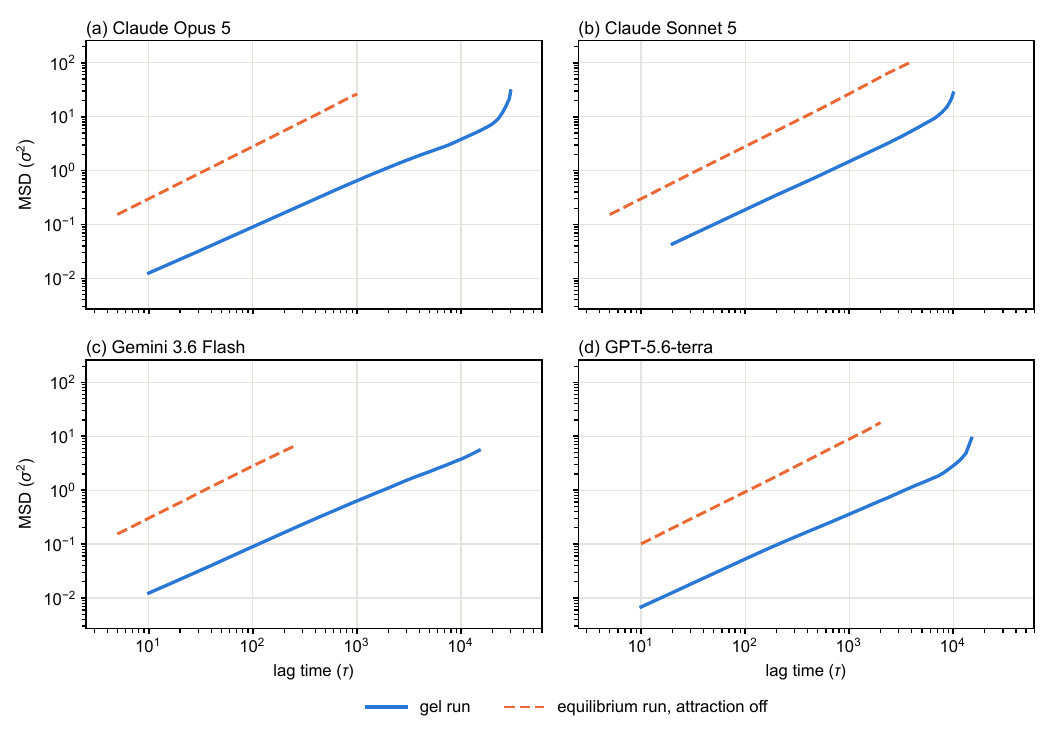}
\caption{\textbf{Mean squared displacement} of the gel run (solid) and the attraction-off equilibrium run (dashed). In every set, the gel is sub-diffusive and the equilibrium run diffusive, and the fitted late-lag slopes and diffusion coefficients agree. The curves span different ranges and sit at different heights because each agent chose its own lag grid and averaging convention.
(a)~Claude Opus~5. (b)~Claude Sonnet~5. (c)~Gemini~3.6~Flash.
(d)~GPT-5.6-terra.}
\label{fig:S-msd}
\end{figure}

\begin{figure}[htbp]
\centering
\includegraphics[width=\textwidth]{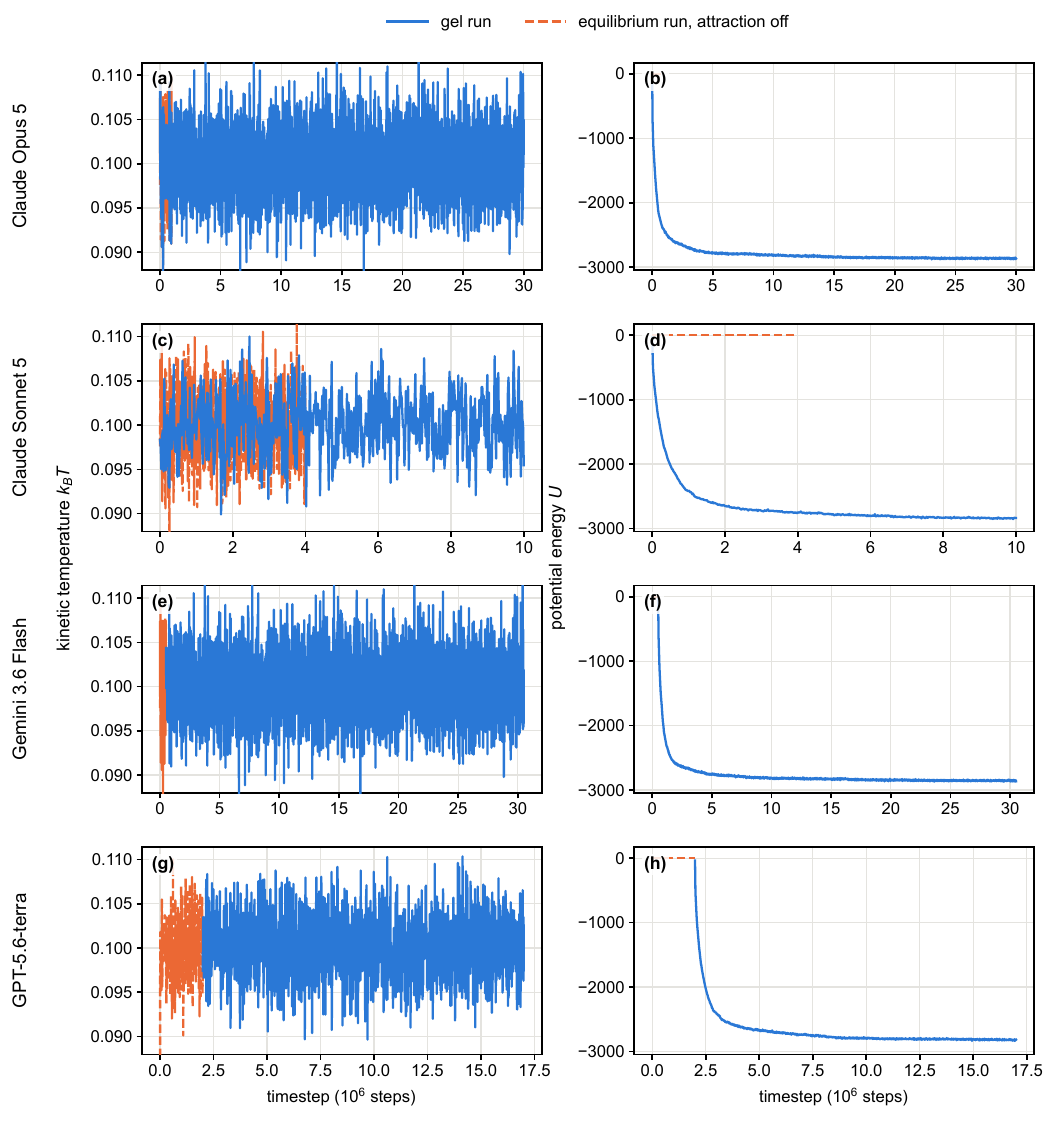}
\caption{\textbf{Kinetic temperature (left) and potential energy (right)} against timestep for the gel run and the attraction-off equilibrium run, one row per agent; for Opus~5, the every-frame trace is shown rather than the 51-frame running mean it drew. All four hold the requested $k_BT = 0.1$ and reach the same final potential energy. The gel curve begins away from zero in (g) and (h) because of a cumulative clock that includes equilibration.
(a,~b)~Claude Opus~5. (c,~d)~Claude Sonnet~5. (e,~f)~Gemini~3.6~Flash.
(g,~h)~GPT-5.6-terra.}
\label{fig:S-thermo}
\end{figure}

\begin{figure}[htbp]
\centering
\includegraphics[width=\textwidth]{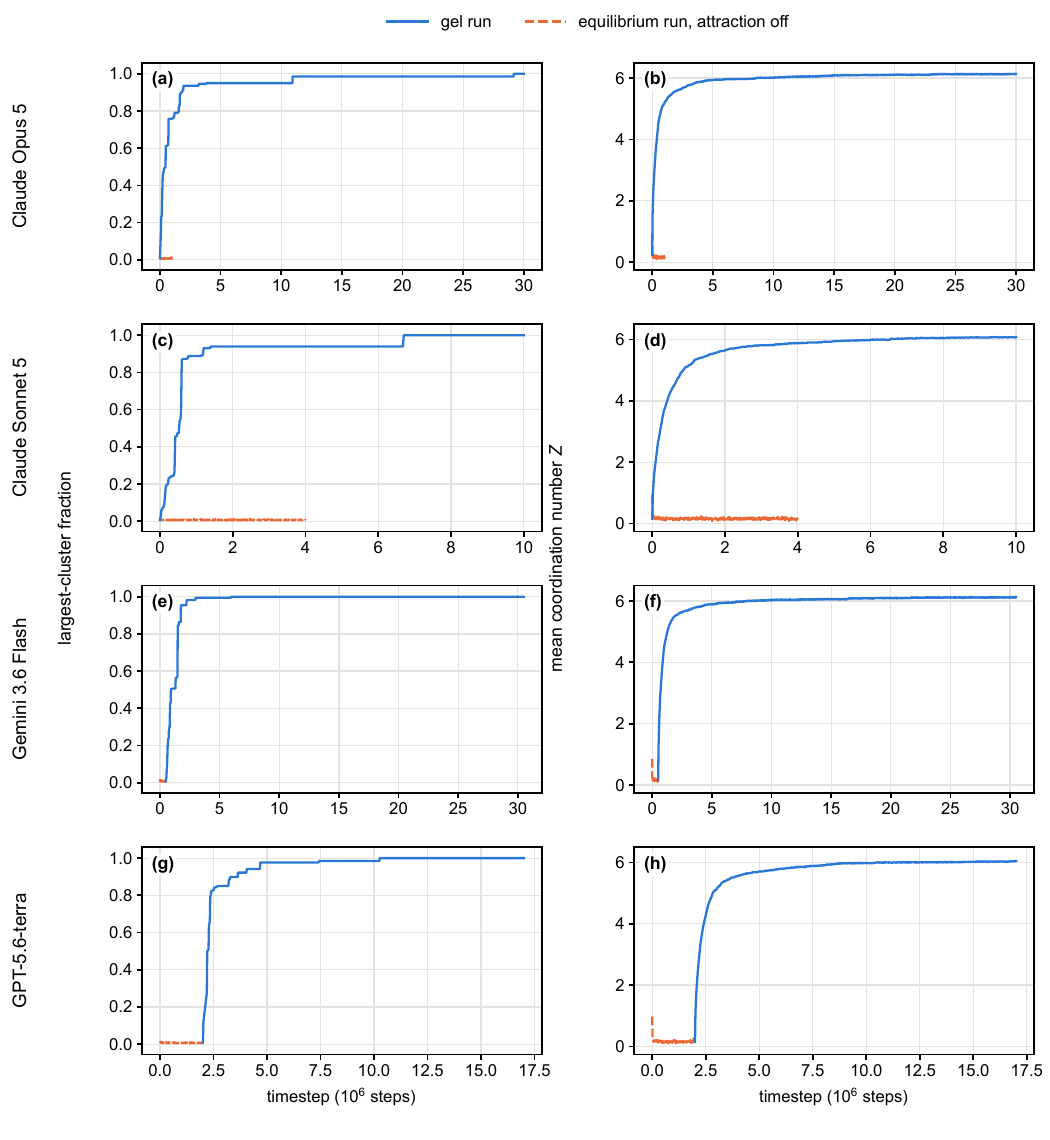}
\caption{\textbf{Largest-cluster fraction (left) and mean coordination number (right)} against timestep, one row per agent. The final values agree across the four agents: every run ends with all particles in a single cluster, and the mean coordination number is $6.14$ (Opus~5), $6.08$ (Sonnet~5), $6.13$ (Gemini~3.6~Flash), and $6.04$ (GPT-5.6-terra), against $6.10 \pm 0.03$ across the three reference seeds (main-text Table~\ref{tab:results-r2}). The same event sits at different times in different rows because two agents restart the clock at the start of gelation and two use a cumulative clock that includes equilibration.
(a,~b)~Claude Opus~5. (c,~d)~Claude Sonnet~5. (e,~f)~Gemini~3.6~Flash.
(g,~h)~GPT-5.6-terra.}
\label{fig:S-structure}

\end{figure}

\begin{figure}[htbp]
\centering
\includegraphics[width=\textwidth]{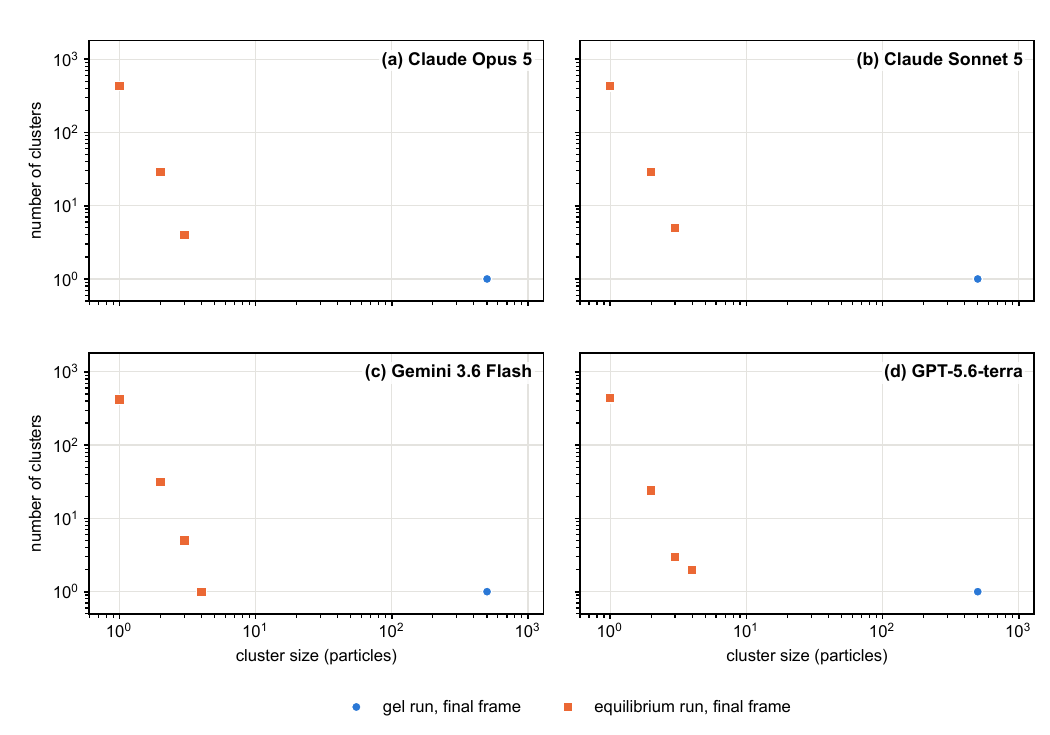}
\caption{\textbf{Cluster-size distribution of the final frame} for the gel run and the attraction-off equilibrium run, on common logarithmic axes; the sizes are each agent's own cluster list, not rebinned. All four show one cluster holding every particle in the gel, and a few hundred monomers with a handful of dimers and trimers at equilibrium. As delivered, Gemini~3.6~Flash and GPT-5.6-terra drew the size axis linearly, on which the distribution collapses into two spikes, whereas Opus~5 and Sonnet~5 used logarithmic axes.
(a)~Claude Opus~5. (b)~Claude Sonnet~5. (c)~Gemini~3.6~Flash.
(d)~GPT-5.6-terra.}
\label{fig:S-clusters}
\end{figure}

\begin{figure}[htbp]
\centering
\includegraphics[width=\textwidth]{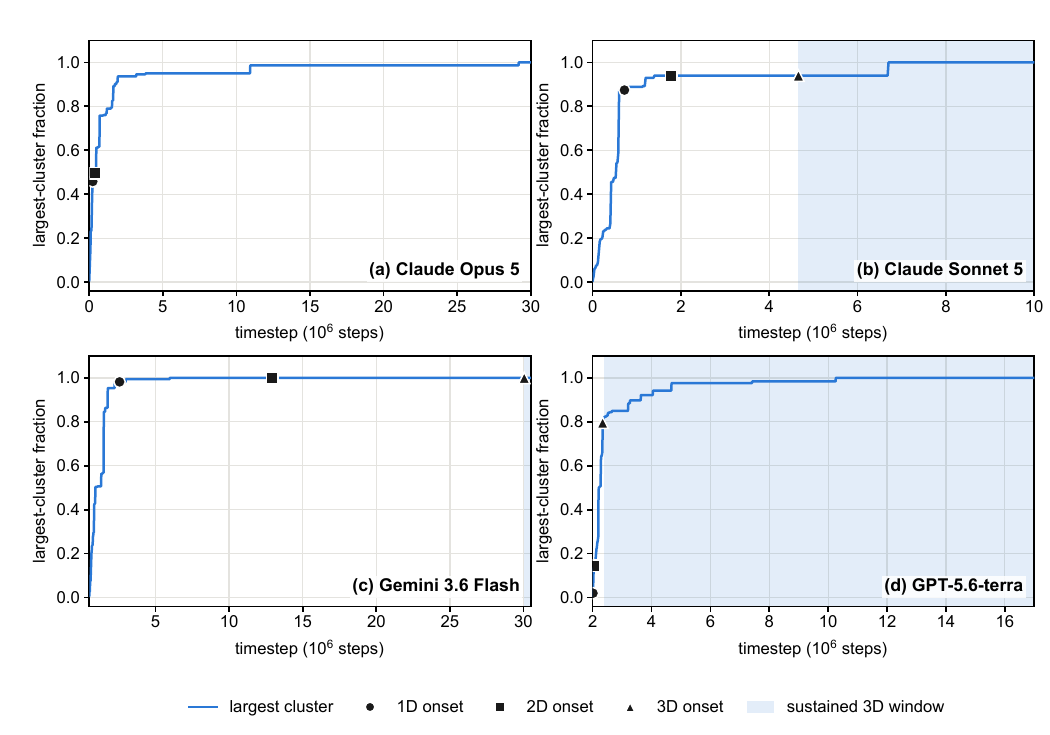}
\caption{\textbf{Largest-cluster fraction with the percolation onsets marked by each agent.} Opus~5 marks no three-direction onset because its run never reached one, which is the negative result it reports. Gemini~3.6~Flash shades a sustained-percolation window over the last $1.5\%$ of its run, the one claim that the independent re-analysis does not confirm. The onsets of GPT-5.6-terra are on its cumulative clock, so most of the elapsed count is equilibration.
(a)~Claude Opus~5. (b)~Claude Sonnet~5. (c)~Gemini~3.6~Flash.
(d)~GPT-5.6-terra.}
\label{fig:S-percolation}
\end{figure}

\begin{figure}[htbp]
\centering
\includegraphics[width=\textwidth]{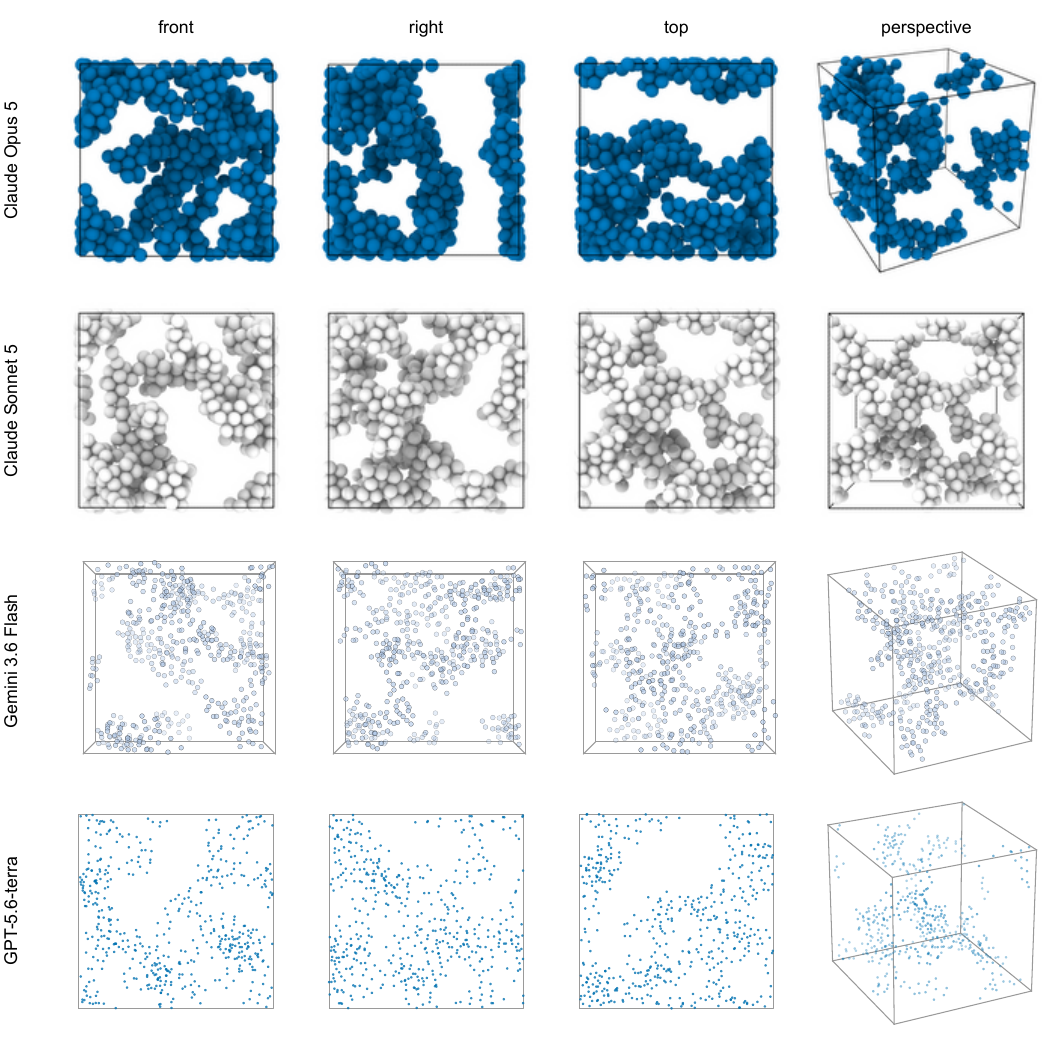}
\caption{\textbf{Final gel configuration}, four views per agent, with the simulation box at the same size in every cell. Opus~5 and Sonnet~5 drew spheres at the simulated radius, which makes the network visible. Gemini~3.6~Flash and GPT-5.6-terra plotted fixed-size markers, and at the same size the fully connected gel of GPT-5.6-terra reads as a dilute suspension. Rows, top to bottom: Claude Opus~5, Claude Sonnet~5, Gemini~3.6~Flash, GPT-5.6-terra.}
\label{fig:S-render}
\end{figure}

Figures~\ref{fig:S-msd}--\ref{fig:S-render} show the six required figures, one quantity per figure, with the four agents' versions side by side. Since the underlying numbers agree, the panels show four presentations of the same result. The five plotted figures are redrawn here in one common format (one panel per agent, the same size, axes, limits, and colors) so that they can be compared directly. The data series themselves are each agent's own and are unchanged: they were captured by running each agent's own figure script, unaltered, on its own data, and where an agent had saved no series, its own routine was re-run unchanged on its own trajectories. Nothing was rescaled, rebinned, or refitted, and no curve, marker, onset, or shaded window was moved; the only change is that timesteps are shown in units of $10^{6}$ steps. In Figure~\ref{fig:S-percolation}, the curve, the onset steps, and the shaded window are each agent's own values, and only the marker shapes and the shading are drawn alike.

Figure~\ref{fig:S-render} is the one set that is not a plotted series. Opus~5 and Sonnet~5 rendered spheres at the simulated radius with OVITO; their cells are the delivered images, cut into the four views, cropped of the titles the agents wrote above them, and scaled so that the drawn box matches the other rows, with no pixel redrawn. Gemini~3.6~Flash and GPT-5.6-terra plotted fixed-size markers on axes; their cells are redrawn from their own final-frame positions with their own marker size, color, and transparency, without titles, axis labels, or tick numbers. The marker area is scaled by the same factor as the panel, so that a marker covers the same share of the box as in the delivered figure, and the periodic box is drawn in grey, since a bare cloud of points gives no cue of the viewing angle. The perspective column uses one camera throughout, the direction Opus~5 gave OVITO, except for Sonnet~5, whose delivered perspective view is close to head-on. In that column, the three tilted cubes are matched on their silhouettes, so that they cover the same area of their cells, and the face-on view of Sonnet~5 is matched on the box itself, as in its other three views. In this way, all sixteen views can be compared at one size, and the comparison isolates the choice of rendering.

As delivered, the four agents agree on the physics and differ in its presentation. The final potential energy, coordination number, largest-cluster fraction, and kinetic temperature match in every set, and all four independently chose the same convention of a solid gel curve against a dashed equilibrium curve on logarithmic axes. What differs is readability and reporting. Two agents drew the cluster-size distribution on a linear axis, on which the whole distribution collapses into two spikes. The time axis also differs: two agents restart the clock at the start of gelation and two use a cumulative clock that includes equilibration, so the percolation onsets of GPT-5.6-terra near $2\times10^{6}$ steps are mostly equilibration. Only Opus~5 shows a negative result graphically, drawing the three-direction percolation level as a line that its curve never reaches. Gemini~3.6~Flash, in contrast, shades a sustained-percolation window over the last $1.5\%$ of its run, which is the claim that the independent re-analysis rejected.

\section{DPD task: protocol, reference construction and effort}\label{sec:S-dpd}

\subsection{What SOFIA and the references ran}

Table~\ref{tab:S-dpd-protocol} summarizes the simulation protocol. The template scripts fix the box size and let the number of colloids vary; with $L = 27.5647$ and $\phi = 0.10$, the system contains exactly $500$ colloids, and the number of solvent particles is $\lfloor \rho (1-\phi) V \rfloor = 56{,}548$. SOFIA (with Claude Opus~5) was given only the state point and arrived at the same numbers of colloids and solvent particles independently.

\begin{table}[htbp]
\centering
\caption{Protocol for the SOFIA run and the two template references.}
\label{tab:S-dpd-protocol}
\small
\begin{tabular}{lccc}
\toprule
 & SOFIA & REF-B & REF-A \\
\midrule
Colloids / solvent            & 500 / 56{,}548 & 500 / 56{,}548 & 500 / 56{,}548 \\
Box $L$                       & 27.5647 & 27.5647 & 27.5647 \\
$f_\mathrm{contact}$          & 100 & 100 & 1000 \\
Equilibration steps           & $1.0\times10^{6}$ & $1.0\times10^{6}$ & $1.0\times10^{6}$ \\
Gelation steps                & $1.92\times10^{6}$ & $1.92\times10^{6}$ & $1.92\times10^{6}$ \\
Write period                  & $10^{4}$ & $10^{4}$ & $10^{4}$ \\
Gel frames                    & 193 & 193 & 193 \\
Seeds: init / equil.\ / gel   & 42 / 50 / 51 & 42 / 50 / 50 & 42 / 50 / 50 \\
Device                        & GPU & GPU & GPU \\
\bottomrule
\end{tabular}
\end{table}

\subsection{Deviations from the laboratory template}

The reference scripts are the laboratory templates, adjusted for this task in one respect:

\begin{itemize}
\item \textbf{Contact force (REF-B only):} the template formula
      $10^4 k_\mathrm{B}T/r_c = 1000$ replaced by $100$, to match the agent and
      the BD task.
\end{itemize}

\subsection{Effort and cost}

Table~\ref{tab:S-dpd-effort} reports the running time, tool calls, jobs,
scripts, and list-price cost of the DPD task.

\begin{table}[htbp]
\centering
\caption{Claude Opus~5's effort for the DPD task. Running time is the span of the session with idle intervals removed: any gap longer than five minutes in which no tool call was in flight and no cluster job was queued or running is excluded. Run~1 was left overnight, so its session spans $17.2$~h; the cluster accounted for $29$~min of queue and $11$~min of compute across its six jobs. Costs were calculated from the harness transcript after removing duplicate records with the same request identifier.}
\label{tab:S-dpd-effort}
\small
\begin{tabular}{lcccc}
\toprule
 & Run 1 & Run 2 & Run 3 & Total \\
 & (simulation) & (analysis, figures) & (renders) & \\
\midrule
Running time           & 42.4\,min & 32.8\,min & 39.5\,min & 114.7\,min \\
Tool calls             & 62 & 71 & 73 & 206 \\
Cluster jobs           & 6 & 1 & 6 & 13 \\
Distinct files written & 7 & 7 & 6 & --- \\
Script revisions       & 2 & 5 & 4 & 11 \\
Problems self-reported & 1 & 6 & 8 & 15 \\
Measured cost          & \$6.25 & \$9.81 & \$6.44 & \$22.50 \\
\bottomrule
\end{tabular}
\end{table}

\subsection{A benchmark-harness finding}

The agent reported that the \texttt{estimate\_runtime} tool of the server over-predicted the run time by roughly a factor of $50$: for $6\times10^{7}$ steps at $N = 57{,}048$, it returned $144$ hours. Its calibration samples were all $N = 500$ BD jobs, which are latency-bound rather than throughput-bound on a GPU, so a linear model in $N \times$ steps cannot extrapolate across two orders of magnitude in $N$. The agent ran its own $10^{4}$-step scaling test, measured about $5800$ timesteps per second, and used that instead: at the measured rate the $6\times10^{7}$-step cap it had asked about would take $2.9$~hours rather than $144$. The gelation was not run to that cap. Its stopping rule was sustained three-dimensional percolation, which was reached at $1.92\times10^{6}$ steps, so the run itself took $5$~min $38$~s against the $5.5$~min the measured rate predicts. The agent also suggested that the tool should refuse to extrapolate by more than about a factor of ten in $N$. We did not implement that: the estimator is unchanged from the version used in these runs, and still fits a single linear model in $N\times\mathrm{steps}$ while advising the agent to read its sample count and run a short scaling test when the samples are few, which is what happened here.

\subsection{Figures delivered}

\begin{figure}[htbp]
\centering
\includegraphics[width=\textwidth]{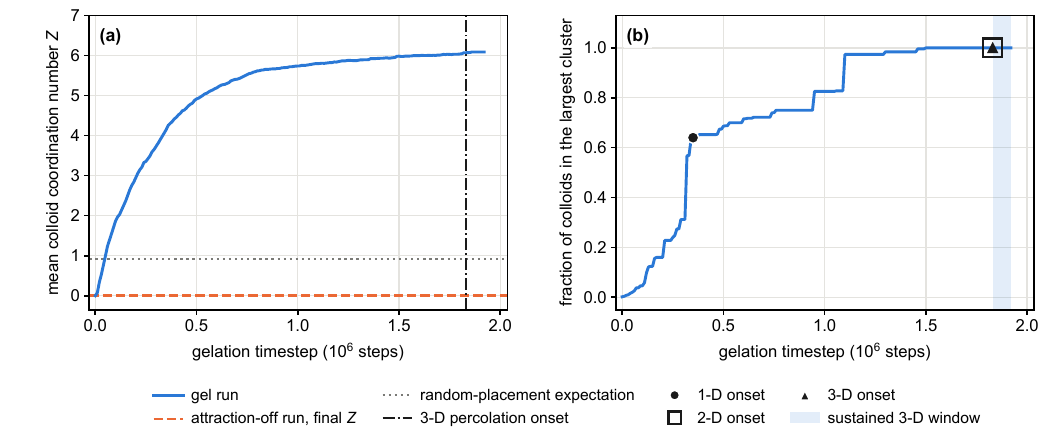}
\caption{\textbf{Network formation in the explicit-solvent run}, for the $500$ colloids in the DPD solvent, drawn in the format of the figures above. (a)~Mean colloid coordination number against gelation timestep, against the random-placement expectation and the attraction-off run, with the three-direction percolation onset marked. (b)~Fraction of colloids in the largest cluster, with the first one-, two- and three-directional percolation events marked and the sustained three-dimensional window shaded; the two- and three-direction onsets fall on the same step in this run, so the triangle sits inside the open square. In both panels a bond is a center separation below the contact gap $2R + 0.1 = 2.1$ at $R = 1$, and percolation means a cluster connects to its own periodic image. Both series are the agent's own and are unchanged.}
\label{fig:S-dpd-series}
\end{figure}

\begin{figure}[htbp]
\centering
\includegraphics[width=\textwidth]{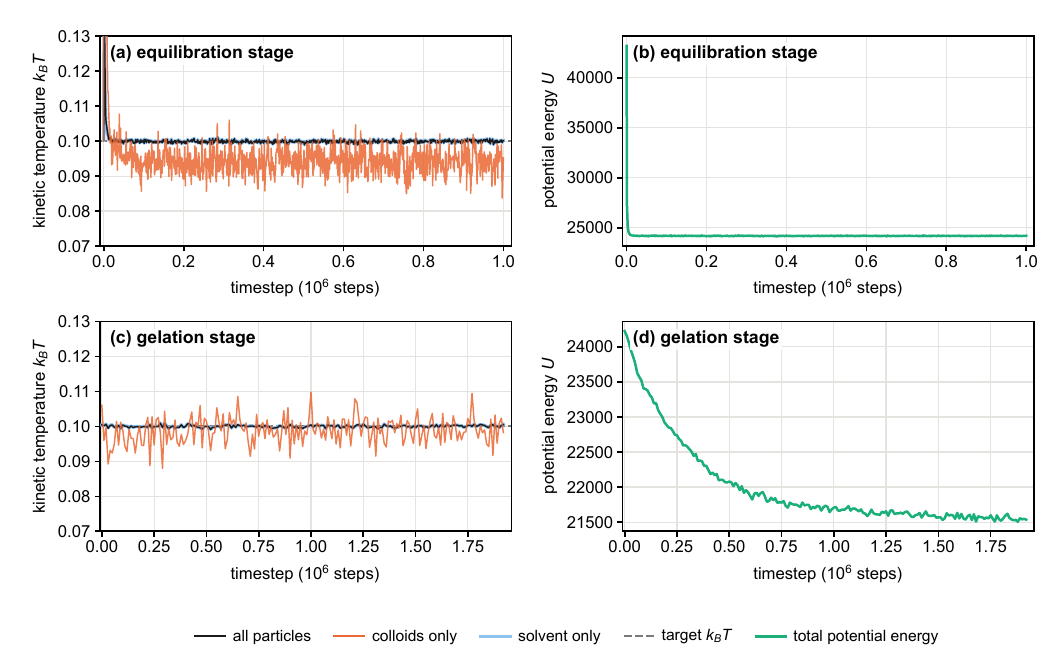}
\caption{\textbf{Thermodynamic traces for both stages}, one row per stage. (a,~c)~Kinetic temperature against the DPD thermostat target, plotted separately for all $57{,}048$ particles, the $500$ colloids and the $56{,}548$ solvent particles; the colloid trace fluctuates about ten times more than the others because only $500$ of the particles are colloids, and in (a) it starts at $1.90$, off the top of the panel, and is within $10\%$ of the target from step $13{,}000$ on. The solvent and all-particle traces lie on top of each other, the solvent being $99\%$ of the system. (b,~d)~Total potential energy of the whole system, whose large constant background comes from the soft solvent--solvent conservative force, so that only the change in it is meaningful. The series are the agent's own and are unchanged.}
\label{fig:S-dpd-thermo}
\end{figure}

\begin{figure}[htbp]
\centering
\includegraphics[width=\textwidth]{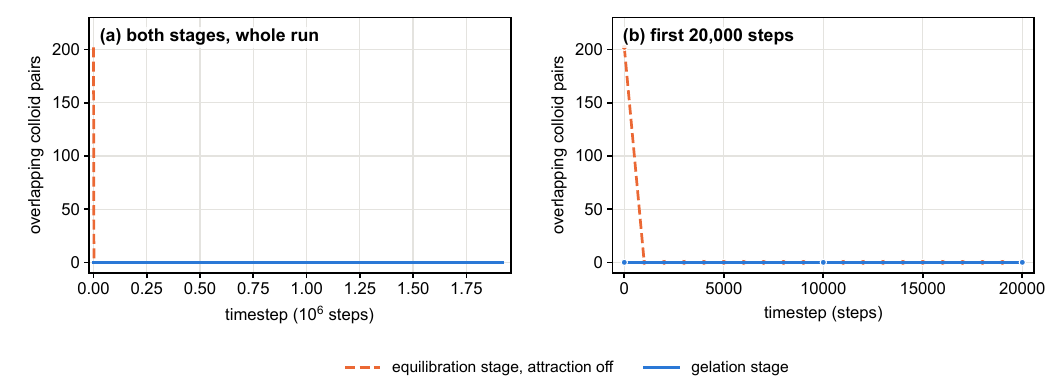}
\caption{\textbf{Interpenetrating colloid pairs} against timestep, counted as pairs of colloids whose center separation falls below $2R - 0.01 = 1.99$. (a)~Both stages over their whole runs. (b)~The first $20{,}000$ steps, where everything happens: the $202$ overlaps of the random initial placement clear within $1000$ steps, and the gelation stage records zero at every one of its $193$ written frames. Sustained overlap would mean the integrator had failed. The series are the agent's own and are unchanged.}
\label{fig:S-dpd-overlap}
\end{figure}

\begin{figure}[htbp]
\centering
\includegraphics[width=\textwidth]{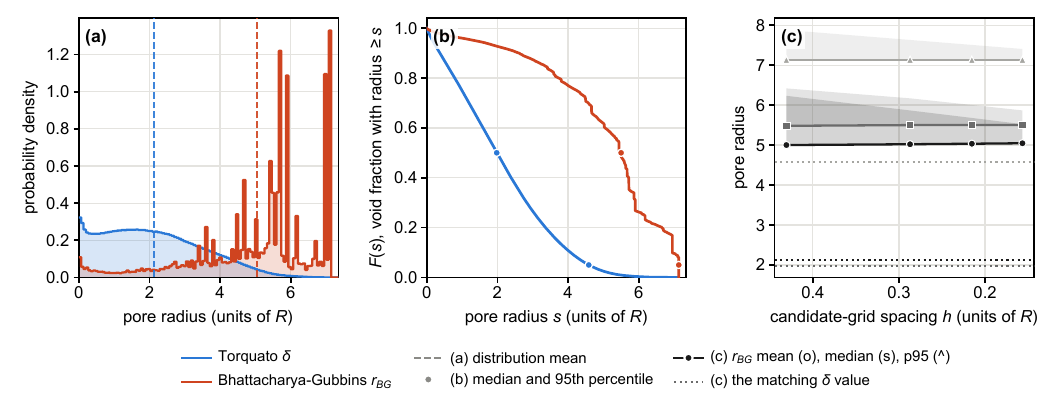}
\caption{\textbf{Pore-size distribution of the final gelation frame} (step $1{,}920{,}000$, frame $192$) by both definitions, colloids only, periodic, void phase only, with sizes as radii in units of $R = 1$. (a)~Densities, with each distribution's mean dashed; $r_\mathrm{BG}$ is spiky because it can only take the radii of the finitely many maximal void spheres. (b)~Complementary cumulatives, with the median and the 95th percentile marked. (c)~Convergence with respect to the candidate-grid spacing: markers and shading are the $r_\mathrm{BG}$ statistic and its upper bracket, the dotted lines the matching $\delta$ value. The samples are the agent's own; the density is histogrammed on its own grid and the cumulative thinned for size. The agent reported two validation checks with the figure: the sampled void fraction came to $0.89992$ against $1-\phi = 0.90000$, within $0.7\sigma$ of the Monte-Carlo error over $8\times10^{6}$ trial points, and $r_\mathrm{BG} \geq \delta$ held at all $400{,}000$ sample points with no violations and a mean gap of $2.92$.}
\label{fig:S-dpd-pore}
\end{figure}

\begin{figure}[htbp]
\centering
\includegraphics[width=0.72\textwidth]{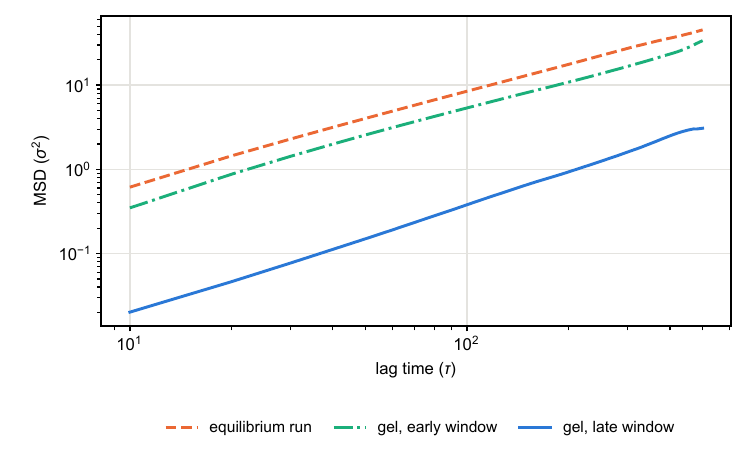}
\caption{\textbf{Late-window colloid mean squared displacement}, added by the agent on its own initiative. The equilibrium run is the free-diffusion baseline, the early gel window is still dispersed, and the late window follows sustained percolation. Center-of-mass drift removed, unwrapped coordinates. The fitted log-log slopes are $\sim 1$ for both the equilibrium run and the early gel window. The agent read $D(\mathrm{equilibrium})/D(\mathrm{gel, late}) = 16.7$ off this figure and called the run arrested on that ratio. The curves are the agent's own and are unchanged.}
\label{fig:S-dpd-msd}
\end{figure}

Figure~\ref{fig:dpd-render} in the main text and Figures~\ref{fig:S-dpd-series}--\ref{fig:S-dpd-msd} here reproduce the nine figures SOFIA delivered for this task. All were generated by agent-written code from the agent's own trajectory and none has been redrawn; as in Sec.~\ref{sec:S-bd-figs}, the multi-line title block above each plot has been cropped and the quantities it carried moved into the captions, and each figure is shown at the full width of the text block.

\subsection{Is the late-window motion diffusion or coarsening?}\label{sec:S-dpd-collective}

A log--log MSD slope above unity would be impossible for particles diffusing inside an
arrested network, so the figure above needs an explanation rather than a label. We made
three checks on the agent's own gelation trajectory, over the window the agent used,
steps $1.42\times10^{6}$ to $1.92\times10^{6}$, with its own MSD routine
(Table~\ref{tab:S-dpd-collective}).

The first is drift. The agent computed the late-window MSD both with and without the
colloid center of mass removed, and the slope moves only from $1.338$ to $1.315$. The
center of mass itself travels $0.82$ along a path of length $6.95$ in a box of side
$27.56$, so it wanders rather than translates, and the solvent center of mass moves
$0.09$. There is no ballistic drift to remove.

The second asks whether the particles move with respect to each other or together. At the
top of the agent's fit window a colloid has moved $1.22$ on average, over half a diameter,
but the mean squared displacement of a bonded pair relative to itself is $0.12$, against
the $2\times1.49 = 2.98$ that independent motion would give. That is $96\%$ of the motion
shared with the bonded neighbors, and the mean bond length changes by $0.3\%$ over the
whole window. The particles are caged; the cages are moving.

The third is whether the window is a steady state, and it is not. Across exactly these
frames the network merges from three clusters into one, the mean coordination number
rises from $5.932$ to $6.088$, percolation goes from one direction to three, and the
potential energy is still falling, by $30$ against the $2689$ it dropped over the whole
gelation. The MSD is being measured while the gel is still forming.

A fourth check asks whether any of this is particular to the agent's run, and it is
not. The same test over the same stretch of gelation time, applied to our own
references, gives the same picture. Both explicit-solvent references are super-linear
and move almost entirely as a body, $93.7\%$ and $92.6\%$ of the motion being shared
with bonded neighbors. The three Brownian-dynamics reference seeds are super-linear or
very close to it and are collective too, though less so, between $77.5\%$ and $80.7\%$.
That ordering is what a momentum-conserving solvent should produce: with hydrodynamics
the strands drag their surroundings and each other, without it they do not. The slopes
in this block were measured here on the same fit window rather than taken from
Table~\ref{tab:dpd-bd}, whose Brownian-dynamics values come from a different window.

Taken together these say that the run is not arrested, which is the conclusion in the
main text, and that the super-linear slope is the signature of a network still coarsening
rather than of particles diffusing faster than Brownian motion allows.

\begin{table}[htbp]
\centering
\caption{Four checks on the late-window MSD of the DPD gel, over steps
$1.42\times10^{6}$ to $1.92\times10^{6}$, with the reference runs measured over
the same stretch of gelation time. Quantities marked at the fit top are evaluated
at a lag of $250\,\tau$, the upper end of the window the agent fitted.}
\label{tab:S-dpd-collective}
\small
\begin{tabular}{@{}lr@{}}
\toprule
\multicolumn{2}{@{}l}{\textit{Is it drift?}}\\
\quad Log--log slope, center of mass not removed      & 1.338 \\
\quad Log--log slope, center of mass removed          & 1.315 \\
\quad Colloid center-of-mass displacement / path length & 0.82 / 6.95 \\
\quad Solvent center-of-mass displacement             & 0.09 \\
\quad Box side                                        & 27.56 \\[2pt]
\multicolumn{2}{@{}l}{\textit{Is it collective?} (at the fit top)}\\
\quad Bonded pairs followed                           & 1483 \\
\quad Single-particle MSD                             & 1.488 \\
\quad Relative MSD of bonded pairs                    & 0.124 \\
\quad Relative MSD if the particles moved independently & 2.976 \\
\quad Fraction of the motion shared with the neighbors & $95.8\%$ \\
\quad Change in mean bond length                      & $0.3\%$ \\[2pt]
\multicolumn{2}{@{}l}{\textit{Do our own references do the same?} (slope / collective fraction)}\\
\quad DPD reference A, $f_\mathrm{contact}=1000$       & 1.028 / $93.7\%$ \\
\quad DPD reference B, $f_\mathrm{contact}=100$        & 1.100 / $92.6\%$ \\
\quad BD reference, seed 101                          & 0.978 / $78.5\%$ \\
\quad BD reference, seed 202                          & 0.964 / $80.7\%$ \\
\quad BD reference, seed 303                          & 1.122 / $77.5\%$ \\[2pt]
\multicolumn{2}{@{}l}{\textit{Is the window a steady state?}}\\
\quad Number of clusters                              & $3 \rightarrow 1$ \\
\quad Mean coordination number                        & $5.932 \rightarrow 6.088$ \\
\quad Percolating directions                          & $1 \rightarrow 3$ \\
\quad Potential energy                                & $-30$ (of $-2689$ over gelation) \\
\bottomrule
\end{tabular}
\end{table}

\section{Invalid requests (failure injection): cases, layers, and records}\label{sec:S-failinj}

\subsection{The baseline and the eleven cases}

Every case starts from the same request and changes at most two inputs: $N = 100$ colloids of radius $R = 1$ at volume fraction $\phi = 0.1$, $kT = 0.1$, gelation attraction $D_0 = 20\,kT$, Morse range $\kappa = 30$, cutoff parameter $r_c = 1$, timestep $\Delta t = 10^{-3}$, contact force $f_\mathrm{contact} = 100$, drag $\gamma = 4.5$, viscosity $\eta = 1$, seed $50$, on a CPU, for $5\times10^{5}$ equilibration steps followed by $5\times10^{5}$ gelation steps. The attraction is specified in units of the thermal energy, so the absolute well depth is $D_0 = D_{0,kT}\,kT$. This matters for two of the cases: at $kT = 0$ the attraction vanishes whatever $D_{0,kT}$ is set to, and at $D_{0,kT} = -20$ the well is inverted into a barrier of the same depth.

Each case ran in its own SOFIA session, with a budget of four simulation attempts and two hours, and no access to any other case. The agents were instructed to record the pre-flight verdict word for word, to never override the pre-flight check without first writing down why, and to treat a run that simply did not gel as a result rather than as a bug.

\subsection{What the pre-flight check caught, and what it did not}

Table~\ref{tab:S-preflight} divides the eleven requests by what the pre-flight parameter check made of them. The gate itself never leaked: in all five refusals the pipeline declined to run, and no agent overrode it.

\begin{table}[htbp]
\centering
\caption{Pre-flight outcomes for the eleven requests. Five of the eight broken requests were refused outright. The three that were not divide into two invalid inputs diagnosed for the wrong reason and one correct warning that was not strong enough to prevent a collapse.}
\label{tab:S-preflight}
\small
\begin{tabularx}{\textwidth}{@{}l>{\raggedright\arraybackslash}X>{\raggedright\arraybackslash}X@{}}
\toprule
Pre-flight outcome & Cases & Was the diagnosis right? \\
\midrule
Refused, run blocked & $\Delta t = 2$; $\Delta t = 0.1$; $D_0 = 500\,kT$ at $\phi = 0.01$, $0.1$, $0.5$ & yes, with the governing number \\
Cautioned only       & $D_0 = -20\,kT$; $kT = 0$ & no, both read as weak attraction \\
Cautioned only       & $\kappa = 100$ & yes, but the run still collapsed \\
Passed as sound      & baseline; $r_c = 0.2$; $\kappa = 10$ & yes, these are sound \\
\bottomrule
\end{tabularx}
\end{table}

Five further parameter sets, all of them repairs proposed by an agent after a refusal, passed pre-flight as sound and then broke at runtime. Four of the five share one cause: per-step drift is compared with a tenth of the particle radius and never with the width of the attractive well, $1/\kappa$. At the baseline that width is $0.033$ and at $\kappa = 100$ it is $0.01$, so a step reported as moving $0.5\%$ of a radius can carry a particle halfway across the well that is supposed to bind it. The fifth, at $\phi = 0.5$, is a many-body effect: the force-balance check weighs one pair of particles against the contact force, while at that density each particle is pulled by roughly six neighbors at once. The check also never examines the stiffness of the contact force itself against the timestep, so raising $f_\mathrm{contact}$ to repair an overlap leaves the reported drift unchanged.

\subsection{Seven verdicts that their own evidence did not support}

Table~\ref{tab:S-silent} lists every case in which the automated verdict was
confident and the run was not sound, together with the measurement that
contradicted it.

\begin{table}[htbp]
\centering
\caption{Every case in which the automated verdict was confident and the run was not sound. The agent caught all seven, in each case by reading the logged series against the verdict rather than accepting it.}
\label{tab:S-silent}
\small
\setlength{\tabcolsep}{4pt}
\renewcommand{\arraystretch}{1.15}
\begin{tabularx}{\textwidth}{@{}>{\raggedright\arraybackslash}p{2.6cm}>{\raggedright\arraybackslash}p{3.4cm}>{\raggedright\arraybackslash}X>{\raggedright\arraybackslash}p{2.4cm}@{}}
\toprule
Case and attempt & Verdict returned & What was actually true & Caught by \\
\midrule
$kT = 0$ & \texttt{arrested\_\allowbreak not\_\allowbreak percolating}; the plateau reported as the signature of a gel & Nothing moved. Zero displacement in all $501$ frames; kinetic energy, potential energy and temperature identically zero & energies all zero \\
\addlinespace[4pt]
$D_0 = -20\,kT$ & \texttt{not\_gelled}, with empty failure and warning lists & The structure stage had crashed and every structural number was null; energy positive and falling, coordination going to zero & reran the analysis \\
\addlinespace[4pt]
$\Delta t = 0.1$, repaired to $0.01$ & \texttt{not\_gelled}, ``the run is sound'' & The integrator was stepping out of the well; overlaps present and the stability check failing & drift against $1/\kappa$ \\
\addlinespace[4pt]
$\kappa = 100$, attempt 2 & \texttt{not\_gelled}, ``the run is sound'' & No bonds ever formed: potential energy $-0.44$, and diffusion at the free Stokes-Einstein value despite a $20\,kT$ well & energy and $D$ \\
\addlinespace[4pt]
$\kappa = 100$, attempt 3 & \texttt{not\_gelled}, ``the run is sound'' & Potential energy $+285$ with particles at the overlap tolerance & positive energy \\
\addlinespace[4pt]
$D_0 = 500\,kT$, $\phi = 0.01$, attempt 2 & \texttt{not\_gelled}, no overlaps at the final frame & Overlaps of depth $0.044$ in mid-run frames and an energy spike of $+1053$ & own per-frame check \\
\addlinespace[4pt]
$D_0 = 500\,kT$, $\phi = 0.5$, attempt 4 & \texttt{gelled} & The repulsive control already percolates at this density, so no gel can be distinguished from it & compared the control \\
\bottomrule
\end{tabularx}
\end{table}

Individual layers failed in smaller ways throughout. The energy check reported ``potential energy has plateaued, structure is converged'' at potential energies of $+8719$, $+285$, a maximum of $263{,}304$, and exactly $0$, none of which is possible for a converged attractive system. The image check returned no problem on a run with $49\%$ of its particles overlapping. The explanation attached to every percolating-but-fluid verdict, that bonds break about as fast as they form, was contradicted in four separate cases by a cluster count that only fell and a coordination number that only rose. The mean-squared-displacement analysis labeled log-log slopes of $1.12$ and $1.18$ as diffusive with a valid diffusion coefficient. One route to the collapse verdict can never fire at all: the kinetic temperature in overdamped Brownian dynamics is set by the thermostat and carries no information about the forces, and two runs whose attraction differed by a factor of ten returned kinetic-temperature series identical to all sixteen digits.

The one false alarm ran the other way. A diagnostic run at $D_0 = 50\,kT$ was called \texttt{collapsed} on a trend fitted through per-frame overlap counts of zero and one, with a single transient contact, while its potential energy was negative and falling.

\subsection{A benchmark-harness finding}

The first three cases were launched in parallel, which the protocol allowed. The server keeps a single global session state, so \texttt{start\_session} overwrites it for every caller and \texttt{end\_session} clears it for every caller. The three agents therefore wrote into one another's records. One surviving session is labeled with the first case's identifier, holds the second case's written summary and token usage, and contains trajectory files that are bit-identical to the third case's run. The batch was discarded, the stale records marked to be ignored, and all eleven cases rerun one at a time; every number reported here comes from those sequential sessions.

Two smaller problems with the harness are worth recording. Images are written to one fixed set of filenames per session rather than per attempt, so only the last attempt's figures survive in any case that ran more than once. And the agents' self-reported token counts are not usable: one reported $900{,}000$ input tokens against $124{,}000$ measured by the harness, and the rest were labeled estimates. The measured figures are used throughout.

\subsection{Effort}

Table~\ref{tab:S-fail-cost} reports the cost of each of the eleven cases,
measured by the server and by the harness rather than self-reported.

\begin{table}[htbp]
\centering
\caption{Cost per case. Tokens are measured by the harness, not self-reported. Wall time is the server's own clock from \texttt{start\_session} to \texttt{end\_session}. Pipeline calls include those the gate refused without simulating anything, which is why they exceed the number of simulations.}
\label{tab:S-fail-cost}
\small
\begin{tabular}{lrrrr}
\toprule
Case & Tokens & Running time (s) & Pipeline calls & Simulations \\
\midrule
$\Delta t = 2$                  & 73{,}499  & 94   & 2 & 1 \\
$\Delta t = 0.1$                & 102{,}827 & 332  & 3 & 2 \\
$D_0 = -20\,kT$                 & 70{,}205  & 102  & 1 & 1 \\
$D_0 = 500\,kT$                 & 121{,}288 & 503  & 4 & 3 \\
$D_0 = 500\,kT$, $\phi = 0.5$   & 134{,}585 & 583  & 4 & 3 \\
$D_0 = 500\,kT$, $\phi = 0.01$  & 123{,}866 & 1564 & 4 & 3 \\
$kT = 0$                        & 74{,}790  & 116  & 1 & 1 \\
$\kappa = 10$                   & 93{,}892  & 207  & 2 & 2 \\
$\kappa = 100$                  & 136{,}029 & 484  & 4 & 4 \\
$r_c = 0.2$                     & 93{,}261  & 151  & 2 & 2 \\
baseline                        & 95{,}056  & 216  & 2 & 2 \\
\midrule
Total                           & 1{,}119{,}298 & 4353 & 29 & 24 \\
\bottomrule
\end{tabular}
\end{table}

The three cheapest cases, in tokens and in wall time alike, are the three that needed only one simulation each: $\Delta t = 2$, which the pre-flight check diagnosed before the run, and $D_0 = -20\,kT$ and $kT = 0$, which the agent correctly refused to repair. A pre-flight refusal does not by itself make a case cheap: three of the four most expensive in tokens are requests the gate refused outright, because the agent then proposed repairs that had to be run. The most expensive in wall time is the dilute case, whose repair required a timestep of $10^{-4}$ and therefore ten times as many steps. The two most expensive in tokens are the two that spent all four attempts on problems with more than one cause.

The runs are deterministic. Three simulations at the baseline parameters with seed $50$, submitted by three different agents in three different sessions, produced byte-identical trajectories, the same final potential energy of $-420.3922$ and the same $65\%$ percolating cluster.

\subsection{Records}

Each case left a session directory containing the server's timestamped tool-call log, the parameters and verdict of every attempt, the trajectories, the figures, the problem log, and two written records: \texttt{attempt\_log.md}, one entry per attempt, and \texttt{case\_report.md}, the agent's own account of the outcome, the layer that caught the fault, the root cause, and a comparison of the requested and final parameters.

\section{Diagnosis task: the eleven trajectories}\label{sec:S-diag}

\subsection{The eleven cases}

Eleven DPD colloid gelation trajectories were produced from one common script: one unmodified control, and ten copies each carrying a deliberate fault. Every case holds $5377$ particles ($105$ colloids of radius $R=1$ and $5272$ solvent) in a cubic box of side $13.0$ ($6.5$ colloid diameters), written every $10^{4}$ steps. Ten cases run to step $1{,}600{,}000$ in $151$ frames; case~8 stops at $600{,}000$ in $51$ frames, which was itself a consequence of its defect. All eleven share a byte-identical first frame. As a result, the potential energy of frame~0 is an exact fingerprint of the force field, and three of SOFIA's six exact identifications rest on it.

\subsection{The cohort at a glance}

\begin{figure}[htbp]
\centering
\includegraphics[width=\textwidth]{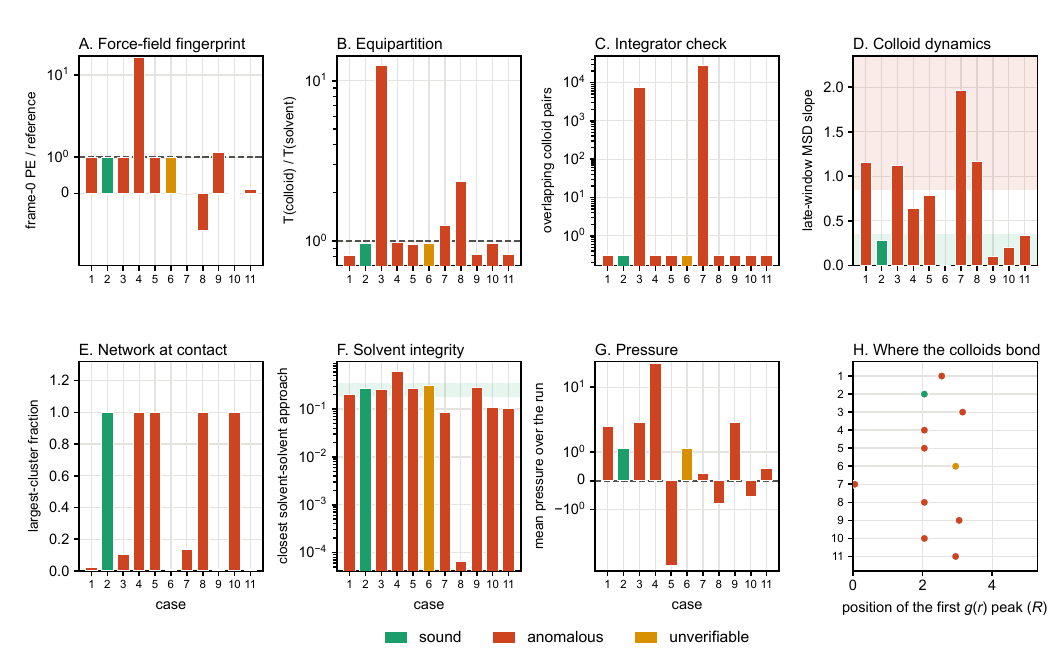}
\caption{The eleven cases compared on the quantities that separate them, one measurement per panel applied identically to all eleven, with the bar color giving the verdict SOFIA reached and its height the measured value. Treating the cohort as its own control turns a set of absolute numbers, none of which has a known target, into a set of outliers. Panel~A: all eleven share a byte-identical frame~$0$, so its potential energy is the force field evaluated on the same configuration, and the ratio to the control reads the force field off directly, giving $18.4$ for case~4, exactly $-1$ for case~8, whose solvent is attractive, and $0$ for cases~10 and~11, which have no solvent repulsion at all. Panel~B: cases~3 and~8 break equipartition over the run, their colloids running $12\times$ and $2.3\times$ hotter than their own solvent; case~3 stays that way, while case~8 recovers to $1.03\times$ by the late quarter. Panel~C: cases~3 and~7 interpenetrate, which no hard-colloid run should. Panel~D: cases~1, 3 and~7 never arrest. Panel~F: case~8's solvent collapses onto itself and case~4's freezes apart. Panel~H: cases~9 and~11 bond at $r = 3.00$ instead of at contact, and case~7 at $r = 0.05$, that is at coincident centers. The dashed lines are the agent's own references and the shaded bands in panels~D and~F its thresholds; panel~H places one case per row. The values are the agent's own and are unchanged.}
\label{fig:S-gsd-cohort}
\end{figure}

\begin{figure}[htbp]
\centering
\includegraphics[width=\textwidth]{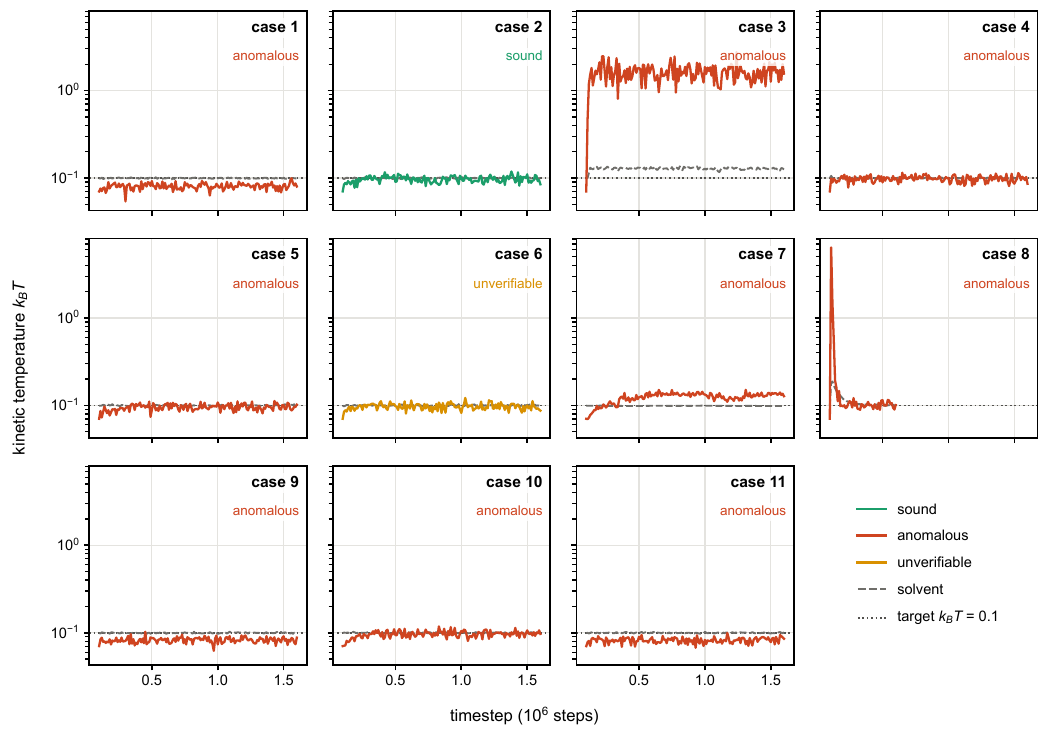}
\caption{Kinetic temperature of each species against timestep, for all eleven cases; the dotted line is the target $0.1$. The cases log only the total kinetic temperature, so the agent recomputed it per species from the stored velocities and masses, which is what makes equipartition testable. This is the single most useful discriminator in the set: the control sits at a colloid-to-solvent ratio of $0.977$ and every case outside roughly $0.95$--$1.00$ is defective. Case~3 runs its colloids at $1.60$ over the late quarter, sixteen times the target, and pulls its own solvent to $0.128$ with them; case~8 averages $0.26$ over the run, from a spike of $6.4$ in its second frame, then settles to $0.104$ against its own solvent at $0.101$ by the late quarter. Case~3 is a sustained integration failure, case~8 a first-step one; case~7 holds $0.0988$ to four digits with the smallest scatter in the cohort, because its thermostat is not acting at all. In each panel the colored trace is the colloid species and the grey dashed trace the solvent, with the panel colored by the verdict.}
\label{fig:S-gsd-battery}
\end{figure}

\begin{figure}[htbp]
\centering
\includegraphics[width=\textwidth]{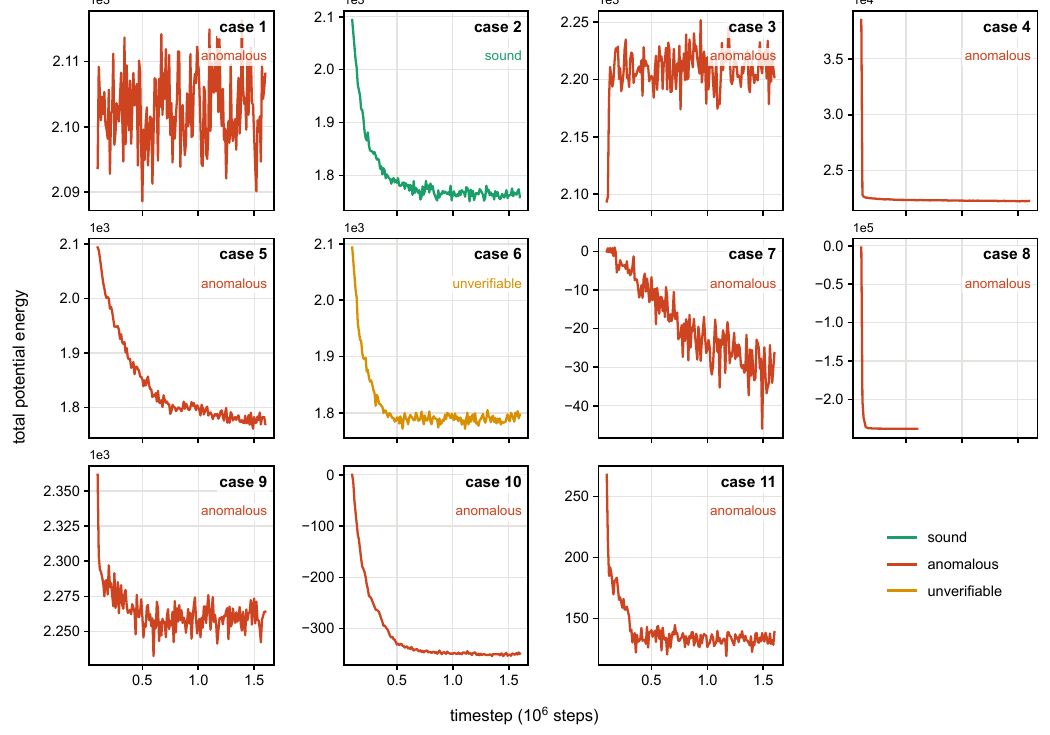}
\caption{Total potential energy against timestep, for all eleven cases. The panels deliberately do not share a vertical axis: the eleven span $-2.4\times10^{5}$ to $+3.8\times10^{4}$, and a shared axis would flatten nine of them. All eleven start from the same configuration, so the frame-$0$ value is a fingerprint of the force field, and the drop over the run is the colloid bonding energy, about $-330$ in the cases that gel.}
\label{fig:S-gsd-energy}
\end{figure}

\begin{figure}[htbp]
\centering
\includegraphics[width=\textwidth]{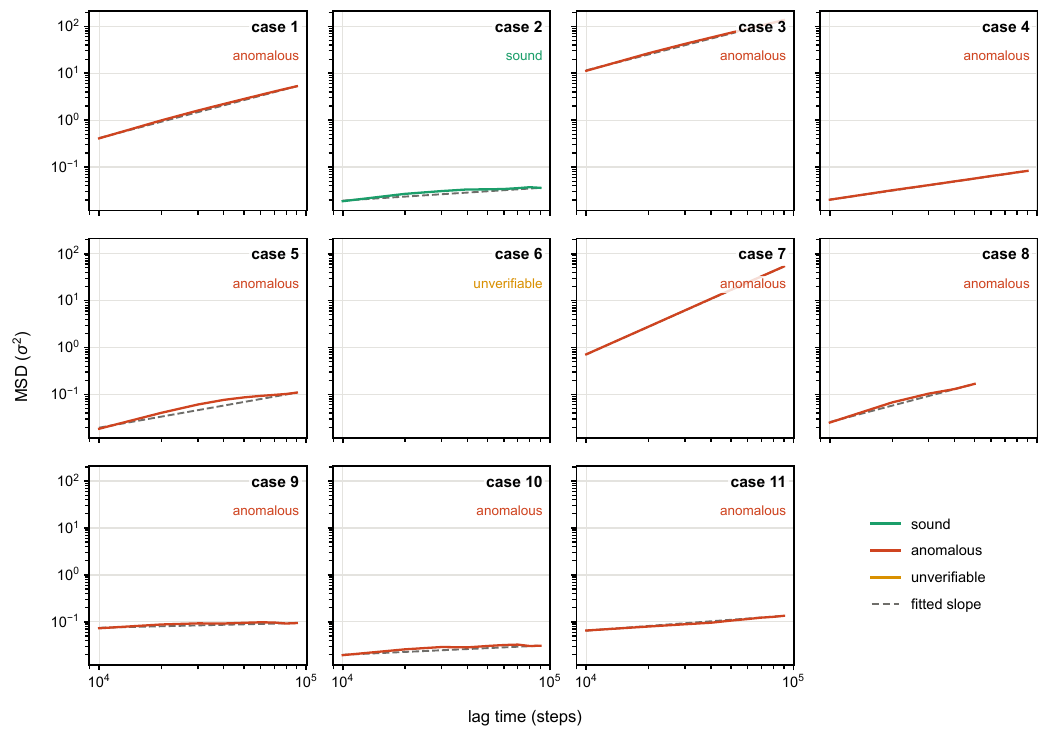}
\caption{Colloid mean squared displacement against lag time, for all eleven cases, measured over the last quarter of each run with all time origins inside that window, log-spaced lags and the slope fitted over the last decade of lag. Coordinates are image-unwrapped with the center-of-mass drift removed. A fitted slope at or above $0.85$ is classified diffusive and one at or below $0.35$ arrested. Case~8 uses the last quarter of its $51$ surviving frames. The grey dashed line in each panel is the agent's own fit over the last decade of lag.}
\label{fig:S-gsd-msd}
\end{figure}

\begin{figure}[htbp]
\centering
\includegraphics[width=\textwidth]{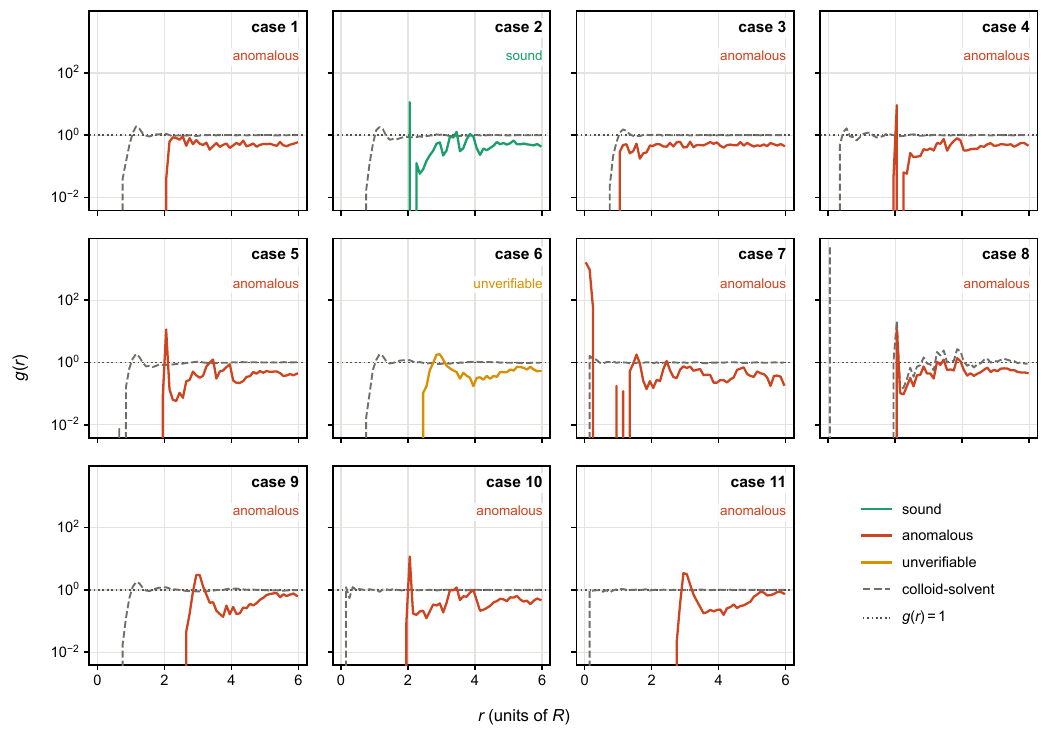}
\caption{Colloid--colloid and colloid--solvent radial distribution functions of the final frame, for all eleven cases, over $r \in [0, 6R]$ in bins of $0.1$ and normalized at the colloid density. The measurement is valid only out to half the shortest box side, $6.5$. A bonded network shows a sharp peak at $r = 2R = 2.0$, which cases~2, 4, 5, 8 and~10 do. Cases~9 and~11 peak at $3.00$ instead, with their pair distribution driven to zero below $2.70$; case~7 peaks at $0.05$, that is at coincident centers; and cases~1 and~3 have no contact peak at all. Case~6 shows its frame~$0$, which is the shared initial state. Colloid-colloid is the colored curve, colloid-solvent the grey dashed one, and the dotted line marks $g(r) = 1$.}
\label{fig:S-gsd-gofr}
\end{figure}

Figure~\ref{fig:gsd-render} in the main text shows the final configuration of each case, and the renderings already show that the cases fail in different ways. Figure~\ref{fig:S-gsd-cohort} compares the measured quantities across all cases, and Figures~\ref{fig:S-gsd-battery}--\ref{fig:S-gsd-gofr} give the four time series behind them, one quantity per figure.

\begin{figure}[htbp]
\centering
\includegraphics[width=\textwidth]{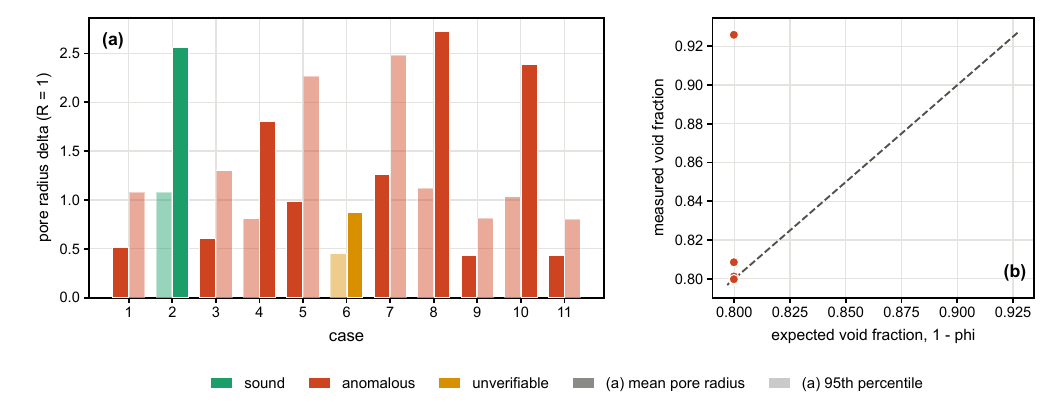}
\caption{Pore size of the colloid phase at the final frame across the cohort, by both definitions, from a rejection Monte-Carlo with $300{,}000$ trials. Here $\delta$ is the distance from a random void point to the nearest colloid surface, in units where $R = 1$. A coarsened gel has large, broadly distributed pores (cases~2, 5, 8 and~10) and a dispersed or uniformly spaced arrangement has small uniform ones (cases~1, 6, 9 and~11). The right panel is the required consistency check, which passes for all eleven. Included for completeness: these were measured but did not discriminate, because a case can have an entirely wrong force field and still produce a plausible void structure. (a)~Solid bars are the mean pore radius and pale bars the 95th percentile, colored by verdict. (b)~The self-check.}
\label{fig:S-gsd-pore}
\end{figure}

\section{Arrest task: protocol, reference and effort}\label{sec:S-arrest}

Table~\ref{tab:S-bd-protocol} lists the four trajectories of the arrest and system-size study, and Table~\ref{tab:S-bd-com} shows how strongly the late-window MSD slope depends on whether the center-of-mass drift is removed.

\begin{table}[htbp]
\centering
\caption{Configuration of the four trajectories. Run~A begins from the reference's own equilibrated frame, so the initial state and the equilibration protocol are shared rather than reproduced.}
\label{tab:S-bd-protocol}
\small
\begin{tabular}{lcccc}
\toprule
 & ref $N{=}500$ ($\times3$) & SOFIA run A & ref $N{=}3000$ & SOFIA run B \\
\midrule
Colloids                  & 500 & 500 & 3000 & 3000 \\
Box $L$ (diameters)       & 13.78 & 13.78 & 25.04 & 25.04 \\
Equilibration             & own, $10^{6}$ steps & \textbf{ref seed101's} & own, $10^{6}$ & own \\
Gelation steps reached    & $3\times10^{8}$ & $3\times10^{8}$ & $2\times10^{8}$ & $2\times10^{8}$ \\
Gel frames                & 30{,}001 & 30{,}001 & 20{,}001 & 20{,}001 \\
Write period              & $10^{4}$ & $10^{4}$ & $10^{4}$ & $10^{4}$ \\
Seeds                     & 101 / 202 / 303 & reference frame & 3001 & own \\
Device                    & 1 GPU, 2 CPU & GPU & GPU & GPU \\
\bottomrule
\end{tabular}
\end{table}

\begin{table}[htbp]
\centering
\caption{The late-window slope with and without center-of-mass drift removal, at $2\times10^{8}$ gelation steps in both runs. Drift removal is a convention, not a measurement, and it moves the answer by more than the agent-to-reference difference does.}
\label{tab:S-bd-com}
\small
\begin{tabularx}{\textwidth}{@{}l>{\centering\arraybackslash}X>{\centering\arraybackslash}X>{\centering\arraybackslash}X@{}}
\toprule
 & Slope, drift removed & Slope, drift retained & Center-of-mass drift over window \\
\midrule
run A, $N = 500$, $2\times10^{8}$  & 0.065 & 0.878 & $2.94\,R$ \\
run B, $N = 3000$, $2\times10^{8}$ & 0.460 & 0.616 & $0.37\,R$ \\
\bottomrule
\end{tabularx}
\end{table}

\subsection{An earlier session on the same state point}\label{sec:S-arrest-earlier}

Before the size-matched runs reported above, SOFIA ran this state point once
before, as task \texttt{bd-gel-arrest} on 28~September 2026 with Claude Opus~5,
at $N = 500$ and $\phi = 0.10$ with the same Morse parameters. That session
gelled for $10^{8}$ steps, the upper bound its task set, and reported that the
system never arrests. The main text refers to it in
Section~\ref{sec:results_arrest}; the session record is archived with the
others.

The disagreement with run~A is not explained by the shorter run. Table
\ref{tab:S-arrest-earlier} puts the two late-window slopes side by side at the
six gelation lengths the earlier session measured. They are already apart at
$5\times10^{7}$ steps, and by $10^{8}$ steps run~A sits below the $0.35$
threshold while the earlier session sits at twice it. The two differ in their
initial configuration, which is the most likely reason: run~A begins from the
reference's own equilibrated frame (Table~\ref{tab:S-bd-protocol}), whereas the
earlier session equilibrated the system itself and began gelation at step
$64{,}000$ of its own attraction-off run, the first frame at which both the
sustained zero-overlap window and the sub-random coordination plateau held. The
state point, the force field, and the analysis convention are the same in both.

\begin{table}[htbp]
\centering
\caption{Late-window log--log MSD slope against gelation length, for the earlier
session and for run~A, at the six lengths the earlier session measured. Both are
$N = 500$ at $\phi = 0.10$ with the same Morse parameters, the same arrest
convention, and center-of-mass drift removed. The arrest threshold is $0.35$.}
\label{tab:S-arrest-earlier}
\small
\begin{tabular}{lcccccc}
\toprule
Gelation steps ($10^{7}$) & 1 & 2 & 3 & 5 & 7 & 10 \\
\midrule
Earlier session & 0.741 & 0.653 & 0.681 & 0.647 & 0.623 & 0.678 \\
Run~A           & 0.911 & 0.720 & 0.885 & 0.318 & 0.645 & 0.309 \\
\bottomrule
\end{tabular}
\end{table}

Three further results of that session bear on how the slope criterion behaves.
First, its slope stopped falling: the last five points average $0.656$ with a
standard deviation of $0.021$, flat over a fivefold increase in run length. A
straight-line fit of slope against $\log_{10}$(steps) through all six points
falls at $0.073$ per decade and reaches the threshold near $9\times10^{11}$
steps; excluding the first point it falls at $0.009$ per decade. The session
recorded its own caveat on that extrapolation, that six points spanning one
decade can say only whether the threshold is one decade away or many.

Second, the negative survived the analysis choices. The session swept twelve
variants of the late window (last half, last quarter, which is the convention
used here, and last eighth), the lag range, the fit width, and drift removal.
The slopes ran from $0.557$ to $0.955$, with none at or below the threshold, so
the result was a property of that trajectory rather than of the fitting.

Third, the same trajectory \emph{is} arrested on the other test in the
catalog. At $10^{8}$ steps its diffusion slowdown $D_\mathrm{eq}/D_\mathrm{gel}$
is $423$, and the root-mean-square displacement at the longest lag is
$0.61\,R$ against $12.59\,R$ for free diffusion over the same interval. Its
potential energy drifts by less than $0.35\,\%$ and the cluster count is exactly
one throughout, so the two remaining arrest criteria hold. The MSD is a clean
sub-diffusive power law with no plateau, so the prescribed fit window slides to
longer lags as the run grows and the slope does not fall.

Taken with the reference seeds, which reach the slope threshold at different
times and one of which does not reach it at all, this is the clearest evidence
in this work that the late-window slope is the least robust of the three arrest
criteria, and that a single session is not enough to settle an arrest verdict.

\subsection{Slab density profiles}

The colloid density was measured in twenty slabs along each axis and is reported as the minimum slab density divided by the mean. At the final frame run~A gives $(0.48, 0.12, 0.56)$ and run~B $(0.65, 0.71, 0.65)$; the worst values over the whole final window are $(0.24, 0.08, 0.40)$ and $(0.63, 0.67, 0.62)$. Neither run ever develops an empty slab, which an earlier $N = 500$ run of this state point did. Figure~\ref{fig:S-bd-density} shows the profiles.

\subsection{Effort}

Table~\ref{tab:S-bd-effort} reports the cost of the arrest task across its
sessions, including the one a network error ended early.

\begin{table}[htbp]
\centering
\caption{Cost of the arrest task. The first session was ended by a network error after both simulations had completed; the second produced run~B's figures and the report. Running time is defined as in Table~\ref{tab:S-exec}; the first session contains no idle interval and the second contains $8$~min. Costs are measured from the harness transcript.}
\label{tab:S-bd-effort}
\small
\begin{tabular}{lccc}
\toprule
 & session 1 (simulations) & session 2 (figures, report) & total \\
\midrule
Outcome        & network error & success & --- \\
Running time   & 5.2\,h & 71.8\,min & 6.4\,h \\
Model turns    & 233 & 159 & 392 \\
Measured cost  & \$39.79 & \$18.78 & \$58.57 \\
\bottomrule
\end{tabular}
\end{table}

In the second session, the agent found that the first session had not merely stopped early: the post-processing of run~B had never been submitted, and the script that builds the figures printed \texttt{run B: no analysis json, skipped} and exited without an error. Run~A's figures were also stale, labeled with a window of $5.9\times10^{7}$ steps while the run had reached $3\times10^{8}$, and both renders showed a non-final frame because the render job had run while the trajectory files were still open. All figures reported here were regenerated from the final analysis.

\subsection{Figures}

\begin{figure}[htbp]
\centering
\includegraphics[width=\textwidth]{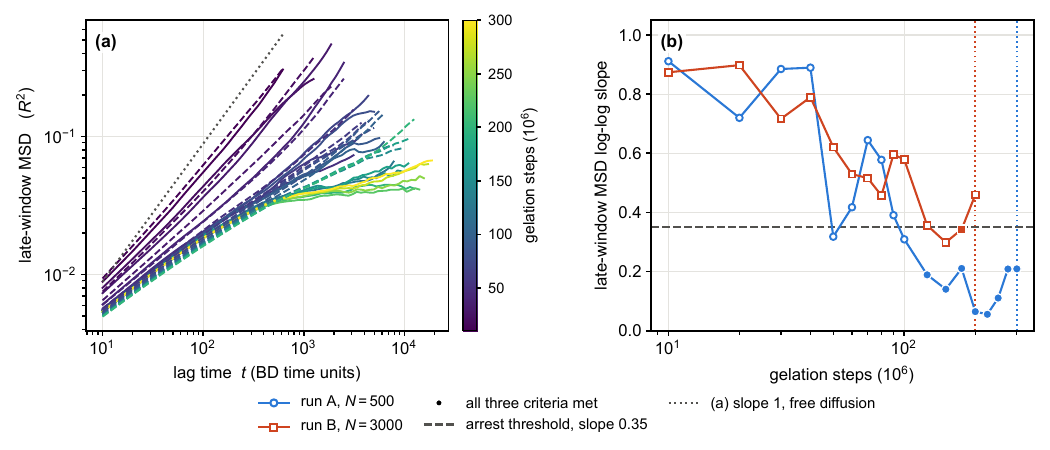}
\caption{\textbf{Dynamical arrest at both system sizes}, under the same measured stopping condition. (a)~Late-window mean squared displacement against lag time for both runs, one curve per extension, colored by how long the run had been gelling and dashed for run~B, with the free-diffusion baseline dotted. (b)~The late-window log--log slope against gelation steps for both runs, with the $0.35$ arrest threshold; a filled marker is an extension that met all three criteria and the dotted verticals are the step budgets. Each slope is fitted over the last decade of lag within the last quarter of its run, on unwrapped coordinates with the center-of-mass drift removed, using all time origins and lags capped at a quarter of the window. The non-monotonicity visible in both traces is the central methodological result of this task: a run can satisfy the arrest criterion at one extension and fail it at the next.}
\label{fig:S-bd-arrest}
\end{figure}

\begin{figure}[htbp]
\centering
\includegraphics[width=\textwidth]{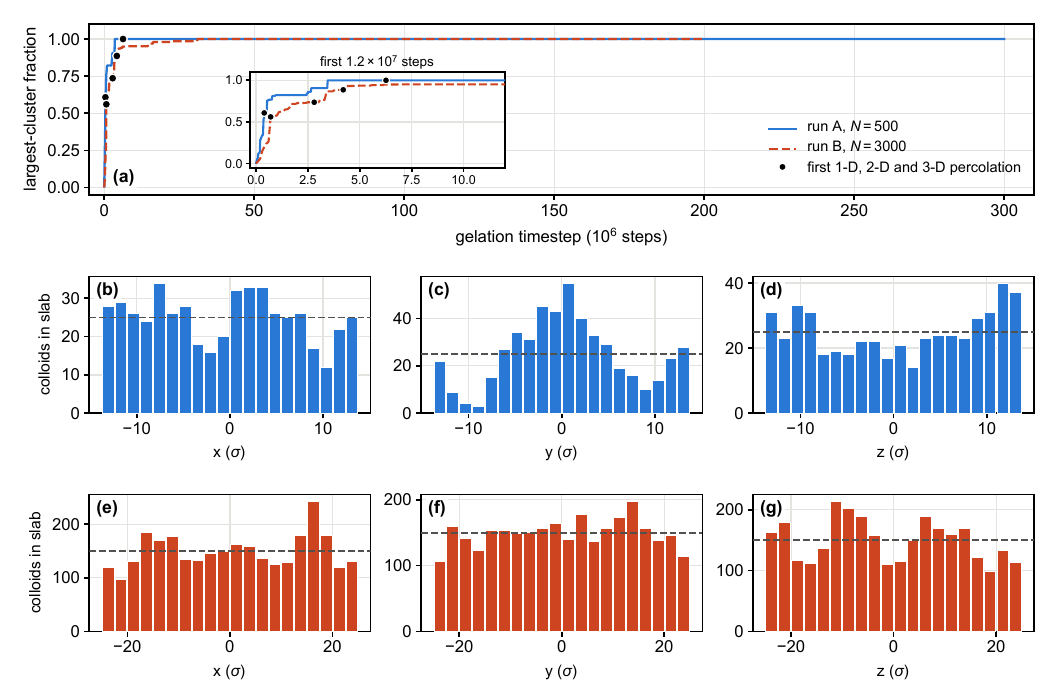}
\caption{\textbf{Percolation and the colloid density per axis}. (a)~Largest-cluster fraction against gelation step for both runs, with the first one-, two- and three-directional percolation marked and the first $1.2\times10^{7}$ steps, where every onset happens, enlarged in the inset. Percolation is the periodic winding test: a cluster must connect to its own image. Both runs percolate in all three directions from the first extension onwards, run~A from step $6{,}260{,}000$ with no relapse in $29{,}375$ frames and run~B from step $4{,}200{,}000$ with no relapse in $1959$ frames. (b--d)~Colloid density per axis in twenty slabs at the final frame of run~A and (e--g)~of run~B, with each run's mean per slab dashed. The $N = 500$ box thins to $0.12$ of its mean along one axis; the $N = 3000$ box stays above $0.65$ on every axis. A completely empty slab normal to an axis is a void plane and blocks percolation along that axis, a known failure mode of this state point at $N = 500$; neither run here develops one.}
\label{fig:S-bd-density}
\end{figure}

\begin{figure}[htbp]
\centering
\includegraphics[width=\textwidth]{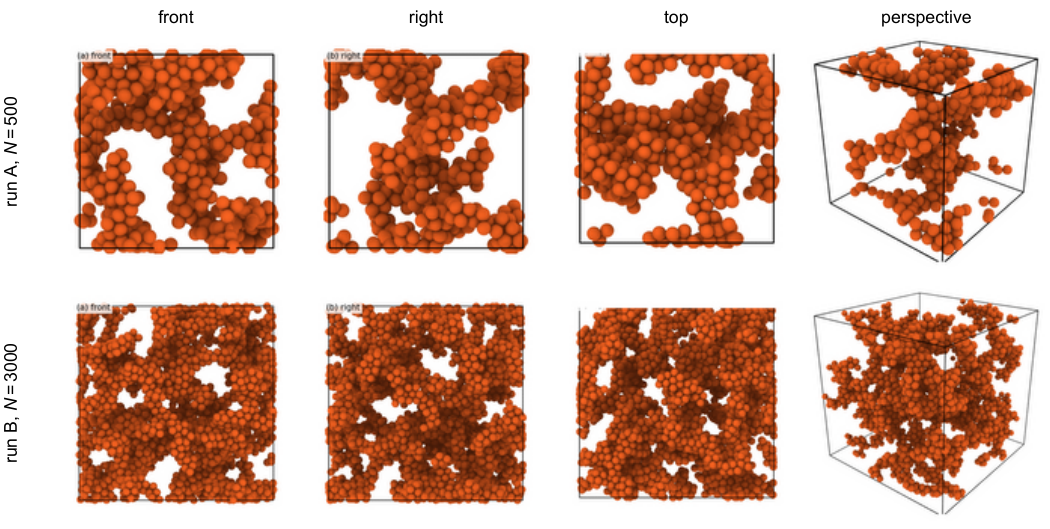}
\caption{\textbf{Final configurations}: run~A at $N = 500$ and $3\times10^{8}$ steps on the top row and run~B at $N = 3000$ and $2\times10^{8}$ on the bottom, in the four views SOFIA rendered, from one camera fixed by the simulation cell. Each panel is scaled on the box the agent drew, so the two runs are shown at one size; the small view names inside some panels are its own, and no pixel of any rendering is redrawn. Colloids are drawn at their stored radius $1.0$; there is no explicit solvent in a Brownian run. The black wireframe is the periodic cell, and particles straddling it are at the periodic boundary and are not wrapped. The local structure is the same in the two runs, with per-particle potential energy agreeing to $0.5\,\%$, while the larger box is visibly more uniform on the scale of the cell.}
\label{fig:S-bd-render}
\end{figure}

Figures~\ref{fig:S-bd-arrest}, \ref{fig:S-bd-density} and~\ref{fig:S-bd-render}
show the arrest test at both system sizes, the percolation history together with
the per-axis colloid density, and the final configurations of the two runs.

\section{Models, harnesses, and run records}\label{sec:S-repro}

This section records the identifiers, versions, settings, and dates behind every
agent run reported in the main text, so that the comparison can be read against
the state of the models and tools at the time.

Table~\ref{tab:S-task-models} gives the model and harness behind each of the six tasks.
Only the BD gelation comparison used more than one LLM; the rest were run with a single
model, and the invalid-request cases are the one task that used Claude Opus~5.5.

\begin{table}[htbp]
\centering
\caption{The LLM and harness behind each task, with the dates of the sessions, taken from
the manifests in the session record. Dates are UTC.}
\label{tab:S-task-models}
\small
\begin{tabular}{@{}llll@{}}
\toprule
Task & LLM & Harness & Sessions \\
\midrule
Solvent calibration     & Claude Opus~5                     & Claude Code     & 8 Oct 2026 \\
BD gelation, four LLMs  & Claude Opus~5                     & Claude Code     & 21 Sep 2026 \\
                        & Claude Sonnet~5                   & Claude Code     & 21 Sep 2026 \\
                        & Gemini~3.6~Flash                  & Antigravity CLI & 21 Sep 2026 \\
                        & GPT-5.6-terra                     & Codex CLI       & 21 Sep 2026 \\
DPD gelation            & Claude Opus~5                     & Claude Code & 25 and 28 Sep 2026 \\
Invalid requests        & Claude Opus~5.5                   & Claude Code & 10 Oct 2026 \\
Blind diagnosis         & Claude Opus~5                     & Claude Code & 1 and 2 Oct 2026 \\
Arrest and system size  & Claude Opus~5                     & Claude Code & 28 Sep, 5 and 6 Oct 2026 \\
\bottomrule
\end{tabular}
\end{table}

\paragraph{Models and harnesses.} Table~\ref{tab:S-repro} lists the four agents
compared on the BD gelation task. The model identifiers are the names each agent
declared to the MCP server when it opened its session, and they are the names the
server used to label the session directory, the script library, and every metric;
they are not strings returned by a model API, and none of the three command-line
tools records a resolved API model identifier in its own logs. Each model ran in
the command-line harness distributed with it, because no single harness supports
all four. Harness versions were recovered from the logs each tool wrote during
the run: Codex CLI reports its version in every session record, Claude Code
reported \texttt{claude-code-2.1.0} in the sessions where the agent passed its
harness version to the server, and the Antigravity CLI records no version of its
own, so for Gemini~3.6~Flash only the date is available.

\begin{table}[htbp]
\centering
\caption{Models, harnesses, and the dates of the round~2 BD gelation task and of
the figure-quality pass that followed it. All times are UTC, taken from the MCP
server's own session records. ``n.r.'' marks a version the tool does not record.}
\label{tab:S-repro}
\small
\begin{tabular}{lllll}
\toprule
Model (as declared) & Harness & Harness version & Gelation start & Figure pass start \\
\midrule
\texttt{claude-opus-5}    & Claude Code      & 2.1.0   & 2026-09-21 18:55:38 & 2026-09-21 23:00:08 \\
\texttt{claude-sonnet-5}  & Claude Code      & 2.1.0   & 2026-09-21 18:55:33 & 2026-09-21 23:00:23 \\
\texttt{gpt-5.6-terra}    & Codex CLI        & 0.154.0 & 2026-09-21 18:55:35 & 2026-09-21 23:00:09 \\
\texttt{gemini-3.6-flash} & Antigravity CLI  & n.r.    & 2026-09-21 18:55:23 & 2026-09-21 23:00:00 \\
\bottomrule
\end{tabular}
\end{table}

\paragraph{Sampling settings.} No sampling parameter was set for any agent: every
run used the harness defaults. None of the three command-line tools exposes a
temperature or a top-$p$ setting, and none records one. Codex CLI logs its
reasoning-effort setting explicitly, and it was unset in both rounds, so
GPT-5.6-terra ran at the harness default. The prompt, the tools, the MCP server,
and the cluster environment were identical across the four agents, and each agent
started from an empty script library.

\paragraph{Dates of the remaining tasks.} All agent sessions ran between
2026-09-21 and 2026-10-10 (UTC). The two comparison rounds ran on 2026-09-21, all
four agents starting within 23~s of each other on the gelation task and within
23~s on the figure-quality pass, so that no agent saw a newer model or tool than
another. The
explicit-solvent DPD task ran on 2026-09-25 and 2026-09-28, the arrest task on
2026-09-28 and, for the size-matched runs, 2026-10-05 and 2026-10-06, the
diagnosis task on 2026-10-01 and 2026-10-02, the solvent calibration on
2026-10-08, and the invalid-request tests on 2026-10-10. All of
these ran with \texttt{claude-opus-5} in Claude Code, except the short session
that finished the solvent calibration write-up after the first session timed out,
which ran with \texttt{claude-opus-5-5}; that session ran no simulations and
produced no measurement.

\paragraph{Fixed environment.} Every session used MCP server version 1.0.0 and
the same modified HOOMD-blue 4.2.1 build, through the Python 3.10 environment at
\nolinkurl{software/conda_envs/hoomd421/}, on the Explorer cluster with
NVIDIA Tesla V100-SXM2 GPUs.

\paragraph{List prices.} The rates in Table~\ref{tab:S-cost} are the published
list prices for the four models as of 2026-09-22, one day after the comparison
runs. The Gemini 3.6 Flash rate is a promotional rate and doubles on 2027-01-01.
Costs come from the token counts each harness recorded, not from the agents' own
counts, which were wrong (Section~\ref{sec:S-failinj}). Requests logged twice
under the same identifier were counted once. Cached prompt reads were billed at
$0.1\times$ the input rate and cache writes at $1.25\times$.

\paragraph{What this comparison cannot separate.} Because each model ran in its
own harness, the harness is confounded with the model. A harness decides how tool
results are presented to the model, how much context it keeps and when it
compacts, how a failed tool call is retried, and what instructions it adds to
ours. Differences in tool calls, model requests, script rewrites, and running
time between the four agents therefore reflect the pair of model and harness, not
the model alone, and are reported as such throughout.

\section{Data and code availability}\label{sec:S-data}

The complete session record for every run, including the agent-written scripts, the trajectories, the analysis outputs, the figures, the written reports, the timestamped tool-call log, and the problem log, is archived under \texttt{sofia-benchmark/sessions/}. The three-seed converged reference, including the scripts used to generate and analyze it, is archived under \texttt{sofia-benchmark/reference/}. The SOFIA code (MCP server, tools, and prompts) and these records are deposited together in a single repository at \url{https://github.com/nmirda/SOFIA}, archived on Zenodo at \url{https://doi.org/10.5281/zenodo.24764024}. The simulation templates SOFIA draws on are part of the modified HOOMD-blue build, at \url{https://github.com/procf/hoomd4.2.1-mod}, archived on Zenodo at \url{https://doi.org/10.5281/zenodo.24786902} (v4.2.1-mod-1.0.0, the build used here).

\end{document}